\documentclass{aa}
\usepackage{booktabs} 
\usepackage{amsmath} 
\usepackage{graphicx}
\usepackage{amssymb}
\usepackage{amsmath}
\usepackage{float}
\usepackage{txfonts}
\usepackage{gensymb}
\usepackage{hyperref}
\usepackage{subfig}
\usepackage{threeparttable}
\usepackage{multicol}
\usepackage{multirow}
\usepackage{longtable}
\usepackage{rotating}
\usepackage{tabularx}
\usepackage{float}
\usepackage{afterpage}
\usepackage{placeins}
\usepackage[normalem]{ulem}
\usepackage[figuresright]{rotating}
\usepackage[dvipsnames]{xcolor}
\usepackage[switch]{lineno}
\usepackage{graphicx}
\usepackage{txfonts}

\begin{document}
\authorrunning{Cai et al 2026}

\titlerunning{Overlapping twins}

\title{Overlapping twins: Mapping the stellar overlap and probing the kinematics of $h$ and $\chi$ Persei}

\author{Yufei Cai \inst{1}, Qingshun Hu  \inst{1, 2}, Yu Dai \inst{1}, Yuting Li \inst{1}, Mingfeng Qin \inst{3}, Yangping Luo \inst{1}, and Yuqi Sun \inst{1}}
	
\institute{School of Physics and Astronomy, China West Normal University, No. 1 Shida Road, Nanchong 637002, People's Republic of China, (\email{qingshun0801@163.com}\label{inst1}) \and Laboratoire d'Astrophysique de Bordeaux, Univ. Bordeaux, CNRS, B18N, all\'ee Geoffroy Saint-Hilaire, 33615 Pessac, France \label{inst2} \and School of Physics, Nankai University, Tianjin 300071, People's Republic of China \label{inst3}}

\date{Received 2 August, 2026; Accepted 21 December, 2026}

\abstract
   {The iconic binary cluster NGC~869 ($h$~Persei) and NGC~884 ($\chi$~Persei) is an archetypal system in the Milky Way. Yet traditional membership schemes assign each star exclusively to one cluster, imposing artificial spatial boundaries that prevent the discovery of any shared stellar population and preclude a unified dynamical treatment of the pair.}
   {We present the comprehensive multi-dimensional study of this system without enforcing spatial segregation, aiming to map its overlapping stellar population, probe the internal expansion and rotation states of both clusters, and characterize their dynamical properties.}
   {We applied \texttt{HDBSCAN} clustering in the proper-motion plane combined with parallax constraints to \textit{Gaia}~DR3 astrometry to identify the overlapping population, corrected proper motions for projection effects using \textit{LAMOST} and \textit{APOGEE} radial velocities to obtain expansion and rotation diagnostics, and compared the spatial structure, kinematic fields, mass segregation, and binary-star distributions of both clusters to constrain their dynamical evolution.}
   {We identified 1166 members for NGC~869, 627 for NGC~884, and for the first time, 333 high-probability common members forming a projected overlapping region. Both clusters are coeval ($14\pm1$ and $12\pm1$~Myr) with solar metallicity, but have developed divergent dynamical states. NGC~869 exhibits a quadrupolar azimuthal anisotropy, a diffuse outer halo requiring a two-component density model, no significant velocity gradient, and a rotation pattern dominated by the quadrupolar. NGC~884 preserves tangential anisotropy for almost all radius but the rotation signature is weak. NGC~869 also shows a higher binary fraction of 63.72\% $\pm$ 1.32\%, compared with 51.52\% $\pm$ 1.97\% for NGC~884, and more evident mass segregation.}
   {NGC~869 and NGC~884 are overlapping clusters in divergent evolution. They formed from the same parent cloud with a shared stellar population, and their differing dynamical evolution may arise from differences in initial density. Such behavior may represent a general feature of binary cluster systems.}
    

\maketitle

\section{Introduction}\label{sec:intro}

Binary and multiple cluster systems, configurations in which two or more star clusters are found in close spatial and kinematic proximity, offer a unique window into the early stages of clustered star formation and the subsequent dynamical sculpting of young stellar populations \citep{Liu2025}. Theoretical studies have shown that such physical binary clusters can indeed form through several mechanisms, including cloud-cloud collisions \citep{Fujimoto1997, Bekki2004}, co-formation via hierarchical fragmentation of a common giant molecular cloud \citep{Lada2003}, sequential or triggered star formation \citep{Elmegreen1977, delaFuente2009}. Their existence challenges the traditional view of isolated cluster formation, suggesting instead that star birth often proceeds in spatially extended, hierarchically structured environments where multiple condensations can emerge from a single giant molecular cloud complex \citep[GMC;][]{Elmegreen2008,Bressert2010,Parker2014}. Distinguishing between genuine physically bound binary clusters and chance alignments requires detailed knowledge of their ages, distances, kinematics, and internal chemical properties \citep{DeSilva2015, Piatti2022, Angelo2022, Song2022, Hu+2025, Hu+2026}.

Among the dozen or so candidate binary cluster systems identified in the Milky Way, the pair NGC~869 ($h$~Persei) and NGC~884 ($\chi$~Persei) in the Perseus OB1 association occupies a position of paramount importance. Located at a distance of approximately 2.2--2.5~kpc \citep[e.g.,][]{Li2019, Dias2021, Hunt2024}, this pair has been the subject of numerous dedicated studies and is widely regarded as the archetypal double cluster on the Galactic disk \citep{Keller2001, Slesnick2002, Bragg2005, Li2019, Zhong2019, Tasdemir2026}. Early photometric investigations established that both clusters are remarkably young, with age estimates converging to $\sim$12--15~Myr and share similar heliocentric distances and line-of-sight reddening ($E\mathrm{(B-V)} \approx 0.51$--$0.56$~mag) \citep{Keller2001,Slesnick2002, Currie2010}; matching bulk parameters for this pair are also listed in large Galactic open cluster (OC) catalogs \citep{Gozha2012, Kharchenko+2013, Cantat2020, Dias2021, Hunt2024}. High-resolution spectroscopic studies further revealed comparable levels of chemical enrichment, with metallicities predominantly subsolar \citep[$\rm Z \approx 0.007$--$0.012$;][]{Zhong2020, Dias2021, Tasdemir2026} and a minority reaching near-solar values \citep{Cavallo2024, Li2025}. Cluster masses were estimated at several thousand solar masses, and luminosity functions and mass functions were found to be consistent with an initial mass function \citep{Salpeter1955, Kroupa2001, Chabrier2003}. Studies of the spatial distribution of member stars uncovered evidence of mass segregation in both clusters, with massive stars preferentially concentrated toward the centers \citep[e.g.,][]{Slesnick2002}. After that, \citet{Currie2010} confirmed the presence of mass segregation in both clusters but further found that the effect is stronger in $h$ Persei than in $\chi$ Persei. \citet{Tasdemir2026} corroborated this viewpoint and presumed that mass segregation may originate from both primordial and evolutionary effects. In contrast, \citet{Bragg2005} detected strong segregation only in $h$ Persei, reporting no detectable signal in $\chi$ Persei. Collectively, these studies have painted a compelling portrait of two near-coeval, chemically similar, physically related clusters that most likely formed within the same parent molecular cloud complex.

Despite extensive previous investigations, several fundamental open questions remain regarding the dynamical interplay between NGC~869 and NGC~884. First and most critically, as far as we are aware, the spatial overlap between the two clusters remains missing. Traditional membership classification schemes assign each star to either cluster according to its proximity to predefined cluster centers, whereby the two clusters are artificially treated as spatially disjoint entities in routine catalog processing \citep{Kharchenko2005, Cantat2018, Hunt2023, Tasdemir2026}. Such a rigid partition imposes an artificial boundary between the two clusters. Nevertheless, with an angular separation corresponding to a physical distance of only $\sim$19~pc projected separation and $\sim$40~pc at the cluster distance of 2.5~kpc \citep[<50~pc;][]{Song2022}, their tidal radii are likely to overlap substantially. As far as we know, while many prior works have assumed the two clusters to be fully separated, few have entertained the possibility of a shared stellar population associated with this pair. Additionally, the physical properties and evolutionary differences remain poorly constrained. Secondly, despite their young age, the signatures of primordial dynamical imprint are still not well established. Analogous faint kinematic signals have been reported in other rich OCs \citep{Soubiran2018,Kuhn2019}, motivating a dedicated kinematic analysis of expansion, contraction or rotation within each cluster. \citet{Tasdemir2026} dynamically modeled this pair and predicted a closest encounter in 11~Myr, supporting an unbound configuration. Their analysis focused on orbital evolution and did not include these kinematic tests. Early proper-motion surveys suffered from insufficient astrometric precision and small member samples to resolve spatially resolved velocity fields, while sparse radial velocity datasets precluded the detection of coherent kinematic structures. As a result, key dynamical properties are still unconstrained. Whether gas expulsion in the early evolutionary phase triggered ongoing cluster expansion, the magnitude of bulk rotational angular momentum, and whether kinematic anisotropy encodes divergent formation histories for the two clusters. Thirdly, although mass segregation within individual clusters has been widely quantified using diverse statistical diagnostics \citep{Subr2008, Currie2010, Olczak2011, Jadhav2021}, few efforts have systematically compared the degree of mass segregation either between the two clusters or between binary and single-star populations. Whether these coeval clusters share similar internal kinematics and how an overlapping component may have affected their evolution still warrant further investigation.

In this work, we exploit \textit{Gaia}~DR3 astrometry and photometry to conduct a comprehensive multi-dimensional study of the NGC~869 and NGC~884 binary cluster system. Our primary objectives are threefold: (\textit{i})~to re-determine cluster memberships using \texttt{HDBSCAN} \citep{Campello2013, Hunt2023} that does not enforce spatial segregation, thereby enabling the discovery and characterization of any overlapping stellar population; (\textit{ii})~to perform detailed kinematic diagnostics, including expansion or contraction signatures, rotation, and azimuthal anisotropy, for both clusters; and (\textit{iii})~to conduct a systematic comparison of internal structure, mass segregation, and binary-star distributions between the two clusters.

The paper is organized as follows. Section~\ref{sec:data} describes the data retrieval and initial sample selection from the \textit{Gaia}~DR3 archive, and then details the membership determination using \texttt{HDBSCAN}. Section~\ref{sec:comparison} shows the comparison of member stars between this work and the previous literature. Section~\ref{sec:members} verifies the identification and analyzes the star populations of common member. Section~\ref{sec:params} presents the fundamental cluster parameters derived from color-magnitude diagram (CMD). Section~\ref{sec:structure} examines the spatial structure and radial density profiles. Section~\ref{sec:kinematics} reports the kinematic diagnostics, including expansion, rotation, and anisotropy. Section~\ref{sec:anisotropy} displays the azimuthal variations and anisotropy in the radial and tangential velocity field. Section~\ref{sec:segregation} investigates mass segregation and binary-star distributions in both clusters. Section~\ref{sec:discussion} discusses the possible formation channels of common members and divergent dynamical evolution of the $h$ and $\chi$~Persei system. Section~\ref{sec:conclusions} summarizes our main conclusions.

\begin{figure*}[htbp]
    \centering
    \begin{minipage}{0.45\textwidth}
        \centering
        \includegraphics[angle=0,width=\textwidth]{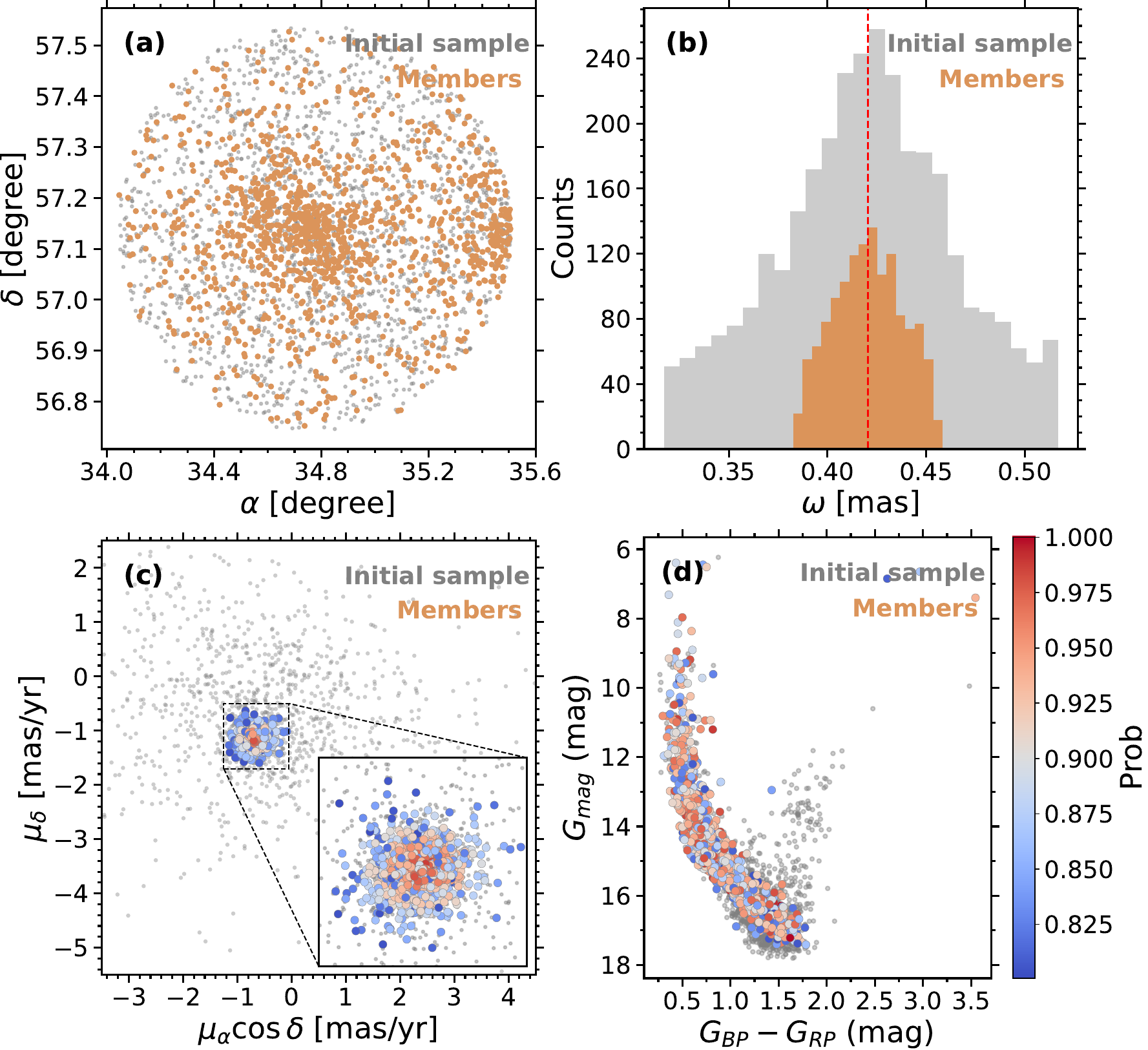}
    \end{minipage}
    \begin{minipage}{0.45\textwidth}
        \centering
        \includegraphics[angle=0,width=\textwidth]{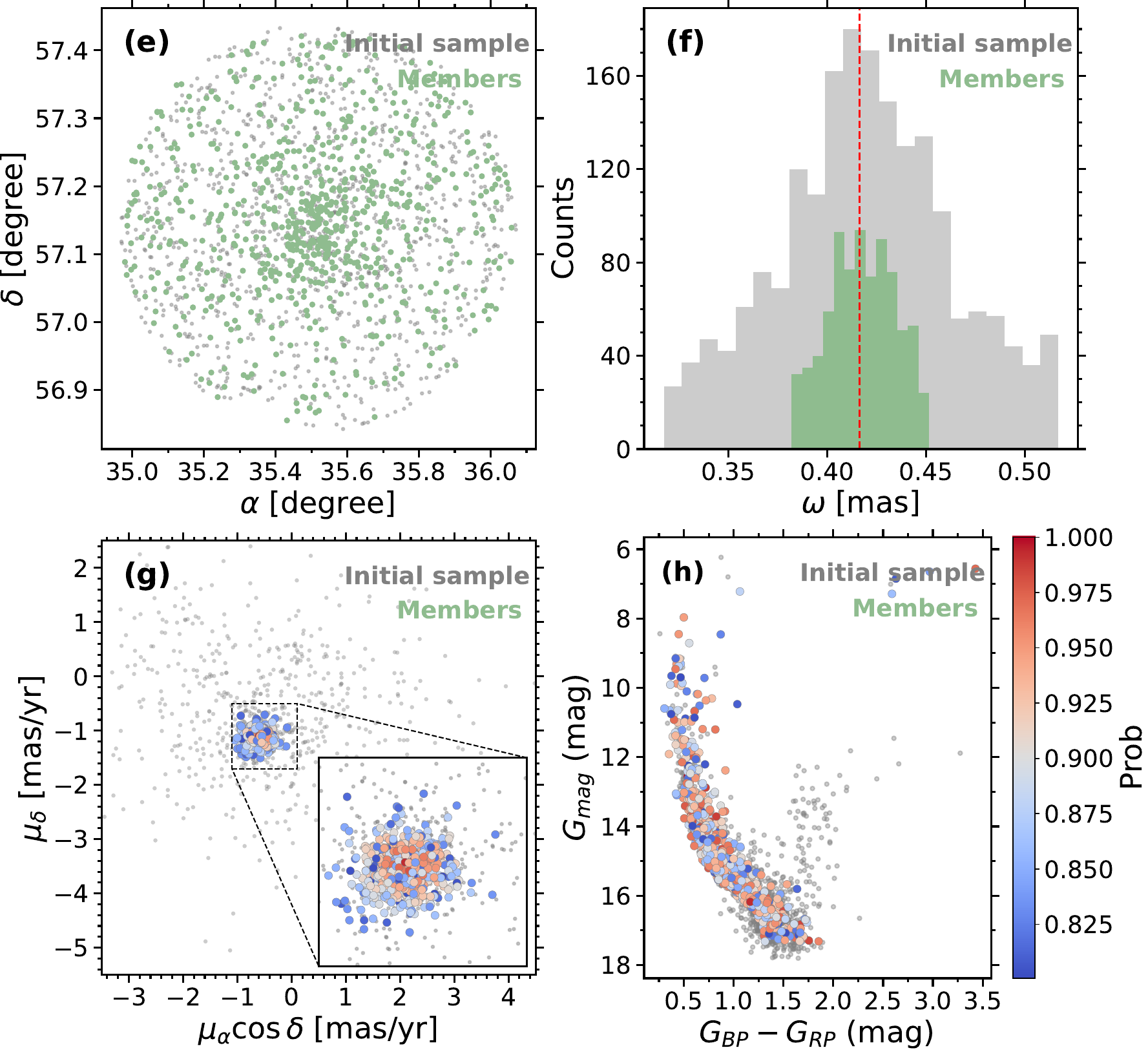}
    \end{minipage}
    \caption{Multi-dimensional parameter space for NGC~869 (orange, panels (a)-(d)) and NGC~884 (green, panels (e)-(h)) stellar members. Colored points represent candidate members while gray points denote initial samples. Panels (a) and (e): the spatial distribution in two-dimensional spherical coordinate system; Panels (b) and (f): parallax histogram; the red dash line marks the peak value of candidates; Panels (c) and (g): proper-motion distribution and corresponding errors, with magnified insets for candidates; Panels (d) and (h): color-magnitude diagram (CMD). Color bars encode membership probability of candidates.}
    \label{fig:cluster_candidate_stars}
\end{figure*}

\section{Data and member selection}\label{sec:data}

We retrieved five-dimensional astrometric and photometric data from the \textit{Gaia}~DR3 catalog\footnote{\url{https://gea.esac.esa.int/archive/}}. The astrometric quantities include right ascension ($\alpha$), declination ($\delta$), parallax ($\varpi$), and proper motions ($\mu_{\alpha*}$, $\mu_\delta$), together with their associated uncertainties ($\sigma_\alpha, \sigma_\delta, \sigma_\varpi, \sigma_{\mu_{\alpha*}}, \sigma_{\mu_{\delta}}$), which are adopted for membership classification and kinematic analysis. The three-band photometry ($G$, $G_\mathrm{BP}$, $G_\mathrm{RP}$) serves both to validate candidate members via the CMD and to derive the clusters' fundamental parameters through isochrone fitting.

\subsection{Initial sample selection and quality cuts}\label{sec:initial}

The query fields adopted in this work were centered on the cluster coordinates from \citet[][hereafter HR24]{Hunt2024}. $(\alpha,\delta)=(34.77^{\circ},+57.14^{\circ})$ for NGC~869 and $(35.52^{\circ},+57.14^{\circ})$ for NGC~884, with a search radius of $5\times r_{50}$ for each cluster, where $r_{50}=0.075^{\circ}$ and $0.060^{\circ}$ are the HR24 half-member radii of NGC~869 and NGC~884, respectively. These fields cover both cluster cores and halos and partially overlap, so stars in the inter-cluster bridge region are retrieved in both queries. Meanwhile, we restricted the sample to $G\leq21$~mag to mitigate incompleteness at faint magnitudes, and confined the parallax to $0.30\leq\varpi\leq0.50$~mas. The parallax bounds are informed by \citet[][hereafter CG20]{Cantat2020}, who report a mean cluster parallax of $\varpi\approx0.40$~mas with a dispersion of $\sim$0.13~mas among their member stars. Following this data retrieval strategy, we downloaded and obtained 8206 and 4778 stars as raw samples for NGC~869 and NGC~884, respectively. We then applied the \textit{Gaia} parallax zero-point correction ($\varpi_\mathrm{corr}$ = $-$0.017 mas) to the raw samples according to \citet{Lindegren2021}, which represents the median value for our sample.

To ensure reliable astrometry, we applied the following standard quality cuts:
\begin{enumerate}
    \item $|\alpha-\alpha_\mathrm{med}| < 3\sigma_{\alpha_\mathrm{raw}}$ and $|\delta-\delta_\mathrm{med}| < 3\sigma_{\delta_\mathrm{raw}}$, where $\sigma_{\alpha_\mathrm{raw}}$ and $\sigma_{\delta_\mathrm{raw}}$, separately, are standard deviations of the \texttt{R.A.} ($\alpha$) and \texttt{Dec.} ($\delta$) spatial distributions in the raw samples, and their median positions ($\alpha_\mathrm{med}$, $\delta_\mathrm{med}$) are derived from the same samples;
    \item $\varpi/\sigma_\varpi > 5$;
    \item $\mathrm{phot\_bp\_mean\_flux\_over\_error} > 10$;
    \item $\mathrm{phot\_rp\_mean\_flux\_over\_error} > 10$;
    \item $\mathrm{RUWE} < 1.4$.
\end{enumerate}
After using these cuts, we obtained 3188 and 1917 stars for NGC~869 and NGC~884, respectively, which constitute the initial samples with gray shown in Fig.~\ref{fig:cluster_candidate_stars}.

\begin{figure}[htbp]
    \centering
    \includegraphics[angle=0,width=86mm]{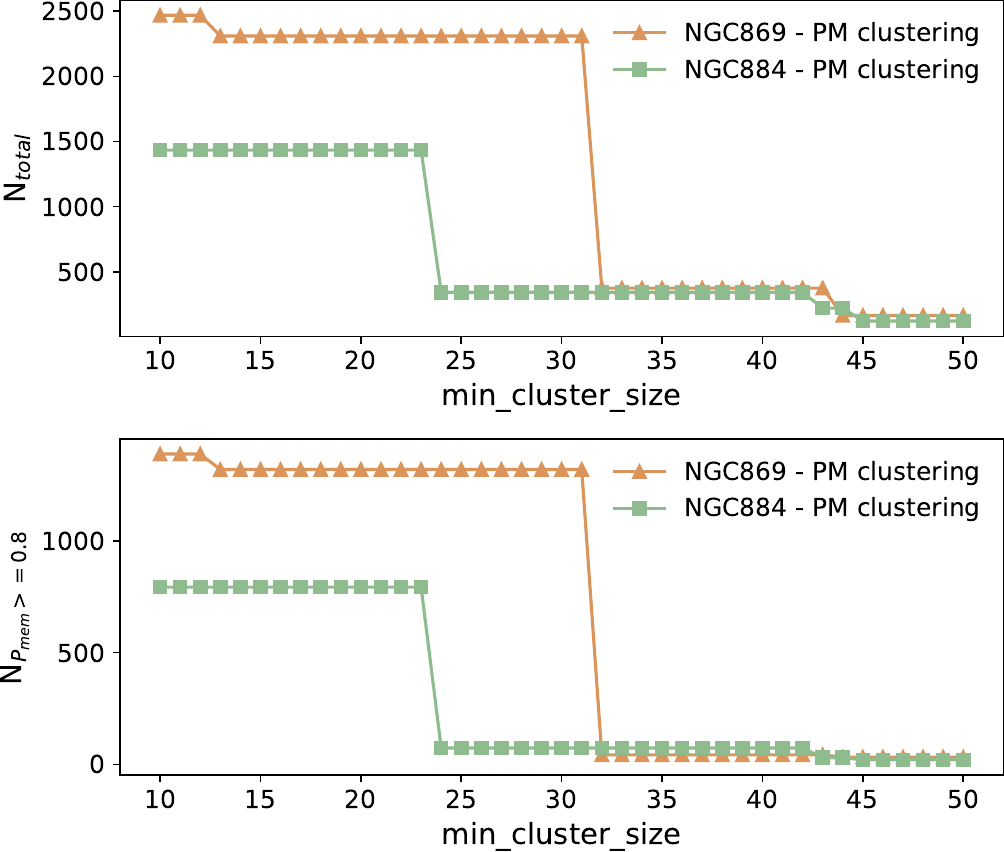}
    \caption{\texttt{HDBSCAN} clustering results on proper motion components for NGC~869 (orange) and NGC~884 (green). Total (top) and high-probability $p_{\mathrm{mem}}~\ge~0.8$ (bottom) member counts as a function of \texttt{min\_cluster\_size} (\texttt{mcs}).}
    \label{fig:HDBSCAN_clustering}
\end{figure}

\subsection{Membership determination via HDBSCAN}\label{sec:memberships}

\begin{figure*}[htbp]
    \centering
    \begin{minipage}{0.47\textwidth}
        \includegraphics[angle=0,width=\textwidth]{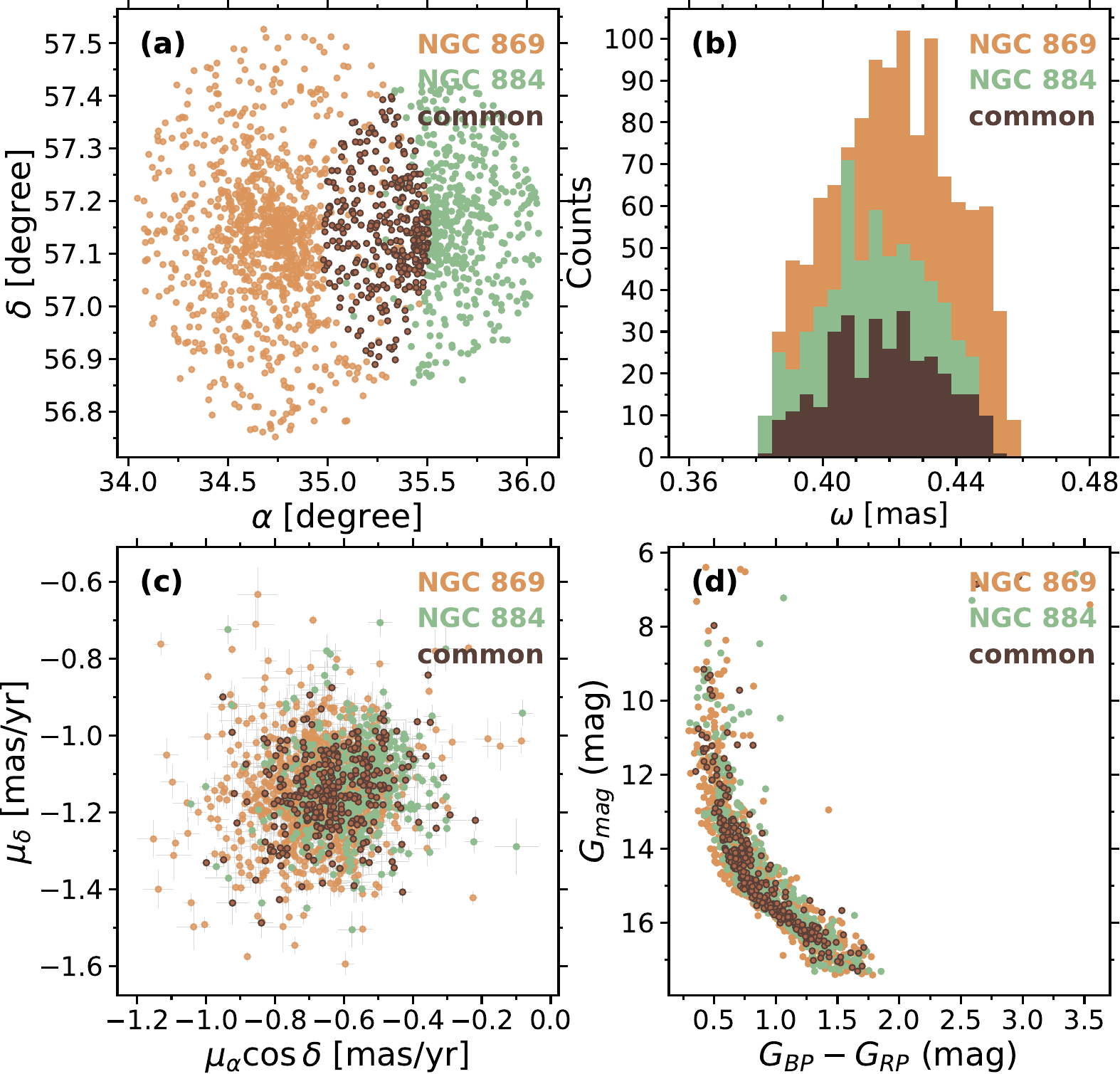}
    \end{minipage}
    \begin{minipage}{0.47\textwidth}
        \centering
        \includegraphics[angle=0,width=\textwidth]{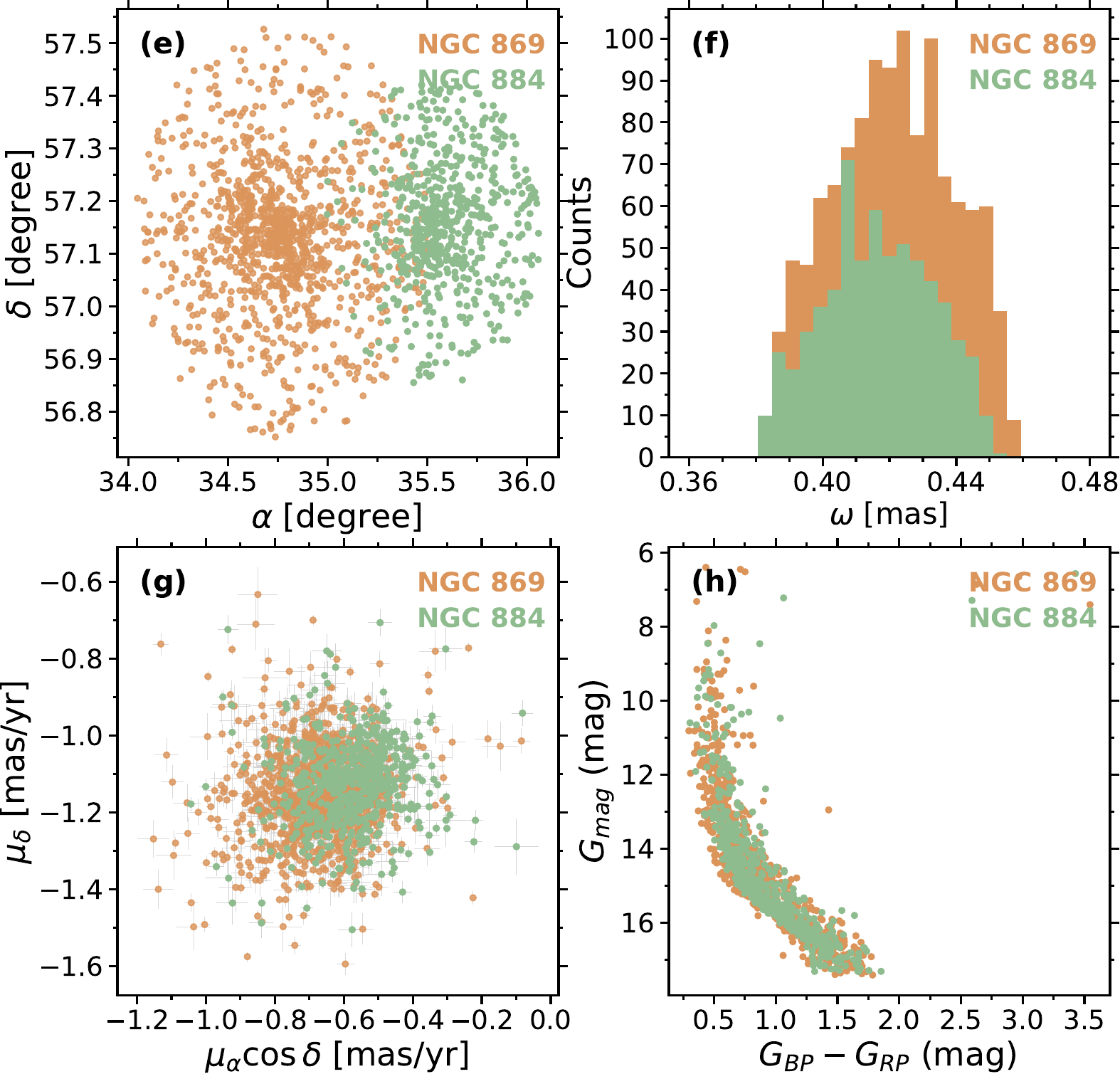}
  \end{minipage}
  \caption{Comparison of cluster members and common members in multi-dimensional parameter space. Panels (a)-(d) show candidate members, with orange, green and brown points representing NGC~869, NGC~884 and common members, respectively. Panels (e)-(h) shows redefined final members of the two OCs. All panels from left to right and top to bottom: spatial distribution in spherical coordinates ((a) and (e)), parallax histogram ((b) and (f)), proper-motion distribution with error bars ((c) and (g)), and CMD ((d) and (h)).}
  \label{fig:cluster_members_common}
\end{figure*}

Based on the primary selection of raw samples, we implement \texttt{HDBSCAN} \citep{Campello2013} exclusively using the proper-motion space ($\mu_{\alpha*}, \mu_\delta$). This choice is deliberate, because at a distance of approximately 2.5~kpc, the median parallax uncertainties ($\sim$0.087~mas) are significantly larger than the proper-motion uncertainties ($\sim$0.02--0.04~mas~yr$^{-1}$), making parallax unsuitable as a primary clustering feature.

\texttt{HDBSCAN} is run independently for each cluster on its respective initial sample. The pipeline outputs 2340 candidates for NGC~869 and 1448 for NGC~884, each with a membership probability $p_\mathrm{PM}$ from the proper-motion clustering.

While proper-motion clustering isolates the kinematic overdensity, it does not account for spatial compactness along the line-of-sight dimension, a key aspect of the clusters' three-dimensional nature. We therefore combined the proper-motion membership probability with an independent parallax constraint. Assigning equal weights (0.5 each) to the two dimensions, with no theoretical justification to prioritize either, the refined membership probability ($p_{\mathrm{mem}}$) is computed as
\begin{equation}
    p_\mathrm{mem} = 0.5 \times p_\mathrm{PM} + 0.5 \times p_{\varpi},
\end{equation}
where $p_{\varpi}$ is the parallax membership probability, computed as
\begin{equation}
    {p_{\varpi} = \exp\left[-\frac{(\varpi_i - \varpi_{\mathrm{peak}})^2}{2\sigma_{\varpi_{\mathrm{peak}}}^2}\right]},
\end{equation}
with $\varpi_i$ being the parallax of the $i$-th star, $\varpi_{\mathrm{peak}}$ and $\sigma_{\varpi_{\mathrm{peak}}}$ the KDE peak and standard deviation of the parallax distribution computed from the PM-selected members. This combination improves the purity of selected members compared to using proper motions alone, since parallax provides an independent distance constraint to reject foreground or background contaminants.

In addition, we note that the run of \texttt{HDBSCAN} requires two key parameters, \texttt{min\_samples} (hereafter \texttt{ms}) and \texttt{min\_cluster\_size} (hereafter \texttt{mcs}). We thus tested \texttt{ms} $\in\{10,12,15,18,20,25\}$, while sweeping \texttt{mcs} from 10 to 50. Figure~\ref{fig:HDBSCAN_clustering} presents the resulting cluster counts for \texttt{ms} = 15. The number of proper-motion candidates remains stable and sufficient for both clusters within \texttt{mcs} $\in[13,23]$. We also tested other \texttt{ms} (except for \texttt{ms} = 15), finding the high plateau of the selected member count is narrow and unstable; for larger values of \texttt{mcs}, the number of high-probability members drops sharply. Therefore, we finally adopted \texttt{ms} = 15 as one of fiducial parameters. Besides, \texttt{mcs} = 15 is taken as the second one because it is on a stable, high plateau in Fig.~\ref{fig:HDBSCAN_clustering}. By setting a membership probability threshold of $p_\mathrm{mem}\geq0.8$, we retained 1328 stars for NGC~869 and 798 for NGC~884, as shown by the colored dots in Fig.~\ref{fig:cluster_candidate_stars}. With these high-probability members, we verified that the same trend and adequate cluster membership counts are recovered as shown in the bottom panel of Fig.~\ref{fig:HDBSCAN_clustering}.

We next superimposed the two member lists to identify stars that receive high-probability membership for both clusters simultaneously. A total of 333 common member stars (brown dots) were detected, as shown in Fig.~\ref{fig:cluster_members_common}. They are highly concentrated in parallax and proper-motion spaces and exhibit a well-defined, centrally concentrated main sequence in the CMD, as displayed in the panels (d) and (h) of Fig.~\ref{fig:cluster_members_common}, suggesting that they are genuine cluster members rather than field contaminants.

To assign these 333 shared stars uniquely to either NGC~869 or NGC~884 for subsequent cluster-wise analyzes, we used a composite score,
\begin{equation}
    S = 0.7 \times p_\mathrm{mem} + 0.3 \times p_\mathrm{spa},
\end{equation}
where $p_\mathrm{spa}$ is the average of the normalized distances to the cluster centers in spatial and proper-motion spaces. We tested multiple weight combinations, and this ratio provides the optimal multi-dimensional separation in Fig.~\ref{fig:cluster_members_common}. Each star is assigned to the cluster for which it obtains the higher composite score. It should be noted that these stars retain their designation as common members and are analyzed as a separate overlapping population in Sect.~\ref{sec:members}, in addition to being incorporated into their assigned clusters for the kinematic and structural analyzes presented in Sects.~\ref{sec:params}--\ref{sec:segregation}.

\begin{figure*}[htbp]
   \centering
   \includegraphics[angle=0,width=86mm]{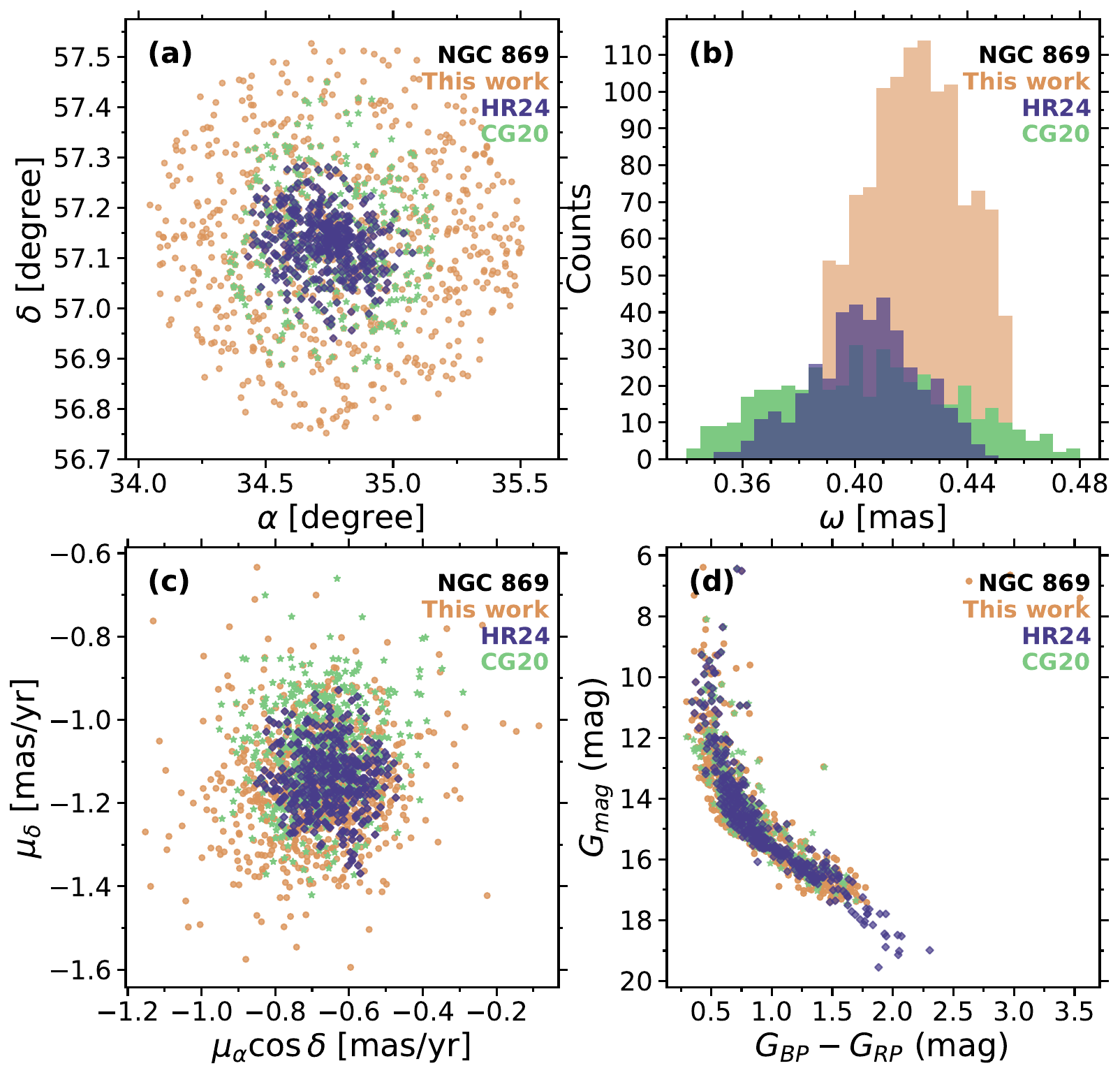}
   \includegraphics[angle=0,width=86mm]{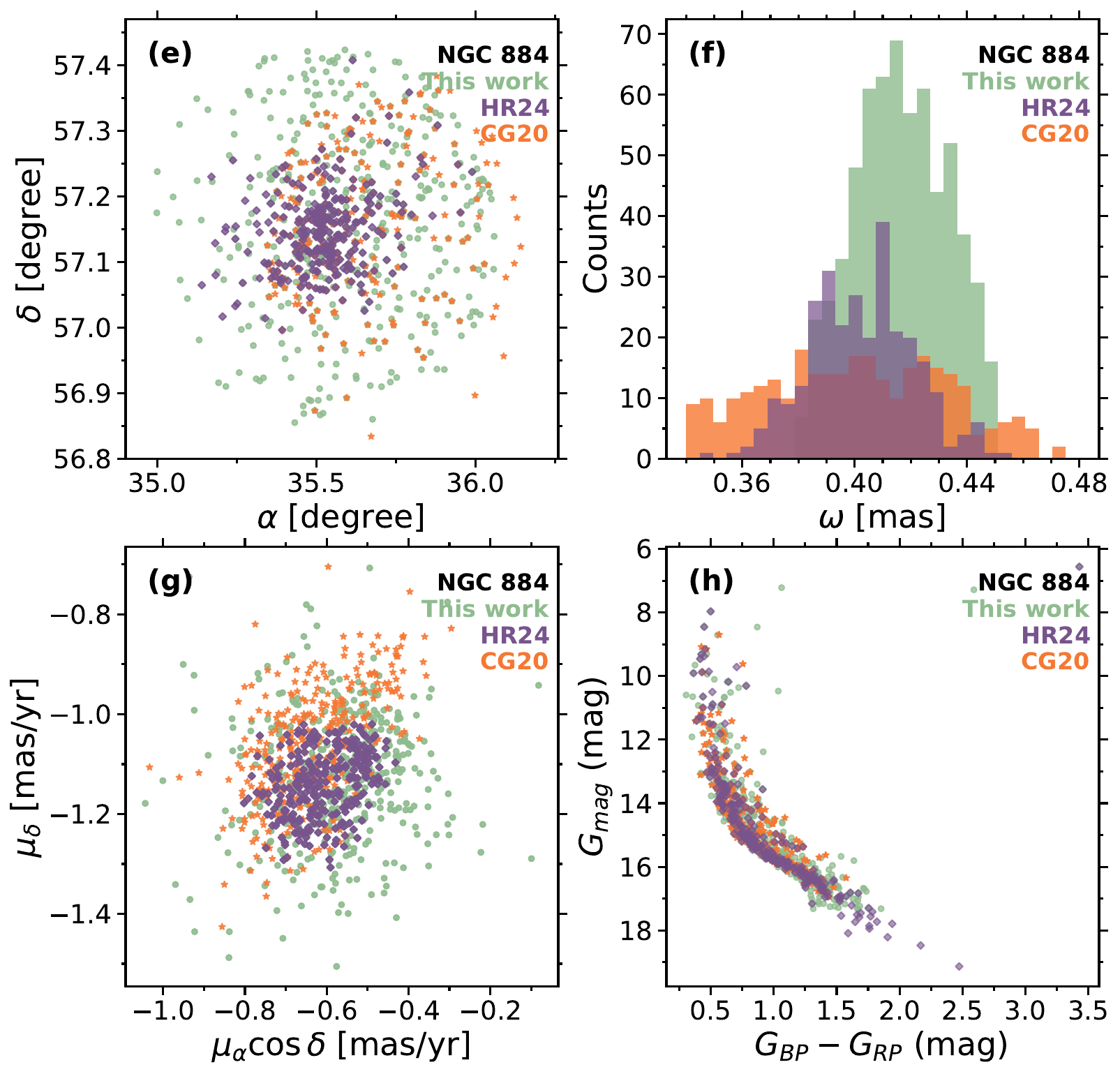}
   \caption{The member comparison of the NGC~869 (panels (a)-(d)) and NGC~884 (panels (e)-(h)) in multi-dimensional parameters spaces with the work of CG20 and HR24. Panel layouts are identical to those in Fig.~\ref{fig:cluster_members_common}.}
    \label{fig:comparison_with_HRCG}
    \end{figure*}

To test the validity of initial spatial selection, we performed \texttt{HDBSCAN} in a large region that covered both clusters with \texttt{R.A.} from 33.8 to 36.3~deg and \texttt{Dec.} from 56.5 to 57.8~deg. We applied \texttt{HDBSCAN} (\texttt{mcs} = \texttt{ms} = 15) using only proper motion as Test-a and using proper motion + spatial as Test-b. Two criteria both identified a single connected structure (contain 8545 sources for Test-a and 3593 for Test-b) rather than separate them. Additionally, they recovered most of the 333 common members mentioned above (333 for Test-a and 326 for Test-b). For Test-a, we conducted robustness tests using \texttt{mcs} = 10, 12, 15, 18, 20, and 25, while \texttt{ms} from 10, 12, 15, 18, 20, and 25, respectively. A single structure was identified and all 333 sources were recovered in all tests. Thus, the initial spatial selection is necessary considering that their similar spatial distribution and proper motion are difficult for \texttt{HDBSCAN} to distinguish. In addition, to demonstrate that using only proper motion is optimum for member selecting, we further tested individual \texttt{HDBSCAN} (\texttt{mcs} = \texttt{ms} = 15) for each cluster using proper motion + spatial. The joint selection returns fewer high-probability members with ($p_\mathrm{mem}\ge0.8$) than proper motion selection, with 191 for NGC~869 and 197 for NGC~884. This drop occurs because spatial space dominates the normalized distance metric. Proper motion occupies a much smaller dynamic range after rescaling, so the combined clustering becomes too restrictive and removes genuine cluster members. This thus supports our choice of proper motion only selection.

The final membership lists we determined comprise 1166 stars for NGC~869 and 627 for NGC~884, with the 333 common members distributed between them according to the composite score. The multi-dimensional distributions of the final member samples are shown in Fig.~\ref{fig:cluster_members_common} (panels (e)-(h)).

\section{Comparison with literature}\label{sec:comparison}

We compared our member stars of NGC~869 and NGC~884 with those of CG20 and HR24. Figure~\ref{fig:comparison_with_HRCG} presents the multi-dimensional comparison. CG20 and HR24 recovered fewer member stars in both clusters, particularly in the outer regions. Their samples terminate more abruptly at small radii, whereas our selection method continues to identify astrometrically coherent members at larger radii. The parallax distributions, displayed in panels (b) and (f), reveal that their samples have significantly broader parallax dispersions, with wings extending to $\varpi < 0.36$~mas and $\varpi > 0.46$~mas that are absent from our sample.

This discrepancy in parallax distributions is likely a direct consequence of our membership selection criteria, which explicitly impose a parallax probability constraint. As a result, stars at slightly different distances, such as foreground or background field stars, are effectively excluded from our catalog. Consistent with this expectation, our independent contamination test yields a conservative upper limit on field star contamination of $\lesssim10\%$ for both clusters (more details can be found in Appendix~\ref{sec:contamination_estimate}). The extended parallax wings in CG20 and HR24 are likely caused by field star contamination. In contrast, our sample shows a tighter parallax concentration round $\rm \varpi \approx 0.42$ mas.

Furthermore, we can see from the proper-motion space (panels (c) and (g)) that all three samples share the same cluster center at $\rm (\mu_{\alpha^*}, \mu_\delta) \approx (-0.6, -1.1)$~mas~yr$^{-1}$. The HR24 sample has the most compact proper-motion distribution, while CG20 shows more extended stars due to different selection criteria. Our work adopted looser kinematic membership cuts, which allows us to recover more stars with marginal proper motions in the cluster outer regions.

In addition, we quantify the recovery fraction of literature members as a function of magnitude and radius, which can be found in Appendix~\ref{appendix: Recovery fraction}. First, considering the membership lists of CG20 and HR24 without the corresponding $G$ mag, we cross-match their lists ($p_\mathrm{mem} \ge 0.8$) with \textit{Gaia} DR3 data. For CG20, we obtain 277 stars of NGC~869 and 167 stars of NGC~884, while for HR24, 403 of NGC~869 and 287 of NGC~884. As shown in Fig.~\ref{fig:recovery rate}, the magnitude dependence reveals a clear drop in recovery for faint stars. Consequently, we only claim relative completeness for $G\lesssim$ 17~mag, while HR24 include sources beyond 18~mag, the incompleteness at the faint end in our sample is primarily caused by the limited number of literature stars with $G$ mag and their differing selection criteria. Regarding the radial dependence, the recovery fractions of NGC~869 remain high for both catalogs, whereas NGC~884 yields lower values, particularly for $r_\mathrm{{proj}}>10$~pc. This discrepancy at larger radii likely reflects the differing selection criteria and intrinsic spatial distributions of the literature catalogs, as illustrated in panel (e) in Fig.~\ref{fig:comparison_with_HRCG}. We note that our loose kinematic cuts introduce modest astrometric scatter visible in the CMDs at $G \gtrsim 16$mag, panels (d) and (h) in Fig.~\ref{fig:comparison_with_HRCG}. While the relaxed proper-motion thresholds recover faint outer cluster stars alongside minor field contaminants and widen the faint main sequence, the core main sequence remains well-defined in our expanded sample.

In summary, our catalog yields substantially larger member counts (1166 for NGC~869 and 627 for NGC~884) than the HR24 and CG20 catalogs, which are both restricted to $p_\mathrm{mem}\ge$ 0.8. Cross-matching against HR24, we recovered 358 out of 404 NGC~869 members (88.6\%) and 211 out of 288 NGC~884 members (73.3\%). Against CG20, we recovered 238 out of 307 NGC~869 members (77.5\%) and 128 out of 188 NGC~884 members (68.1\%). These recovery fractions indicate that the majority of previously established members are recovered in our catalog.

Notably, most of the 333 common members we identified in the overlap region are absent from both literature lists, not because they are spurious, but because their spatial-boundary methods exclude stars that lie between the two adopted cluster centers. Specifically, among the 333 common stars, only 107 are included in CG20 (36 as NGC~869 and 71 as NGC~884), and only 108 in HR24 (6 as NGC~869 and 102 as NGC~884). The multi-dimensional coherence of these common members in parallax, proper-motion, and CMD validates them as genuine cluster members.

\begin{figure}[htbp]
   \centering
   \includegraphics[angle=0,width=80mm]{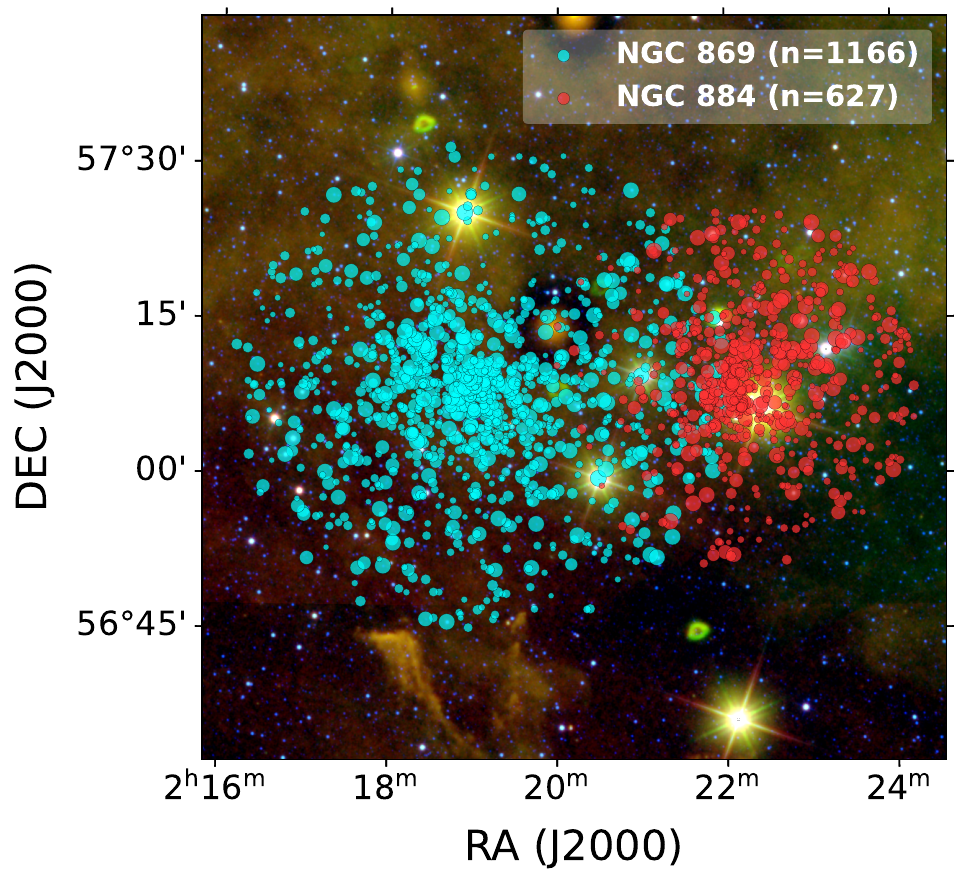}
   \caption{False-color composite of the binary cluster overlaid on \textit{WISE} infrared images, rendered using three infrared bands (3.4$\mu$m, 12$\mu$m, and 22$\mu$m). The $1.2^{\circ} \times 1.2^{\circ}$ field centered at \texttt{R.A.} = $35.05^{\circ}$, \texttt{Dec.} = $57.14^{\circ}$ covers both clusters, with J2000 equatorial coordinate marked. Cyan and red dots denote members of NGC~869 and NGC~884, with marker sizes scaled to stellar mass derived from isochrone fitting.}
   \label{fig:WISE_infrared_image}
\end{figure}

\section{Results}\label{sec:results}

With the membership catalogs established in Sects.~\ref{sec:data} and \ref{sec:comparison}, we now present a systematic analysis of NGC~869 and NGC~884.

\subsection{The overlapping population}\label{sec:members}

The most distinctive outcome of our boundary-free membership selection is the identification of 333 common member stars that simultaneously satisfy the kinematic membership criteria of both NGC~869 and NGC~884. These stars lie in the region where the membership probability distribution overlap. We performed a \texttt{Monte Carlo} null-hypothesis test to assess whether they form a physically distinct shared stellar envelope. The observed count of 333 common candidates falls within the range expected under the null model (for the details, refer to Appendix~\ref{appendix: common stars}), indicating that this population is consistent with the overlapping interface of the two clusters.

We retrieved \textit{ALLWISE} images from the \texttt{NASA/IPAC} Infrared Science Archive\footnote{\url{https://irsa.ipac.caltech.edu/frontpage/}}, covering a $1.2^{\circ} \times 1.2^{\circ}$ field centered at ($\alpha$, $\delta$) = ($35.05^{\circ}, 57.14^{\circ}$). The archival \textit{ALLWISE} infrared satellite data \citep{Wright2010,Mainzer2011} at 3.4, 12 and 22 $\mu$m are combined to generate a false-color composite map, with the member distributions of NGC~869 and NGC~884 overlaid on the large-scale interstellar dust background, as displayed in Fig.~\ref{fig:WISE_infrared_image}. We can see from the spatial structure of this cluster pair that NGC~869 is located in the west (cyan dots) and NGC 884 in the east (red dots), exhibiting distinct spatial segregation together with a distinct overlapping stellar zone between them. Notably, the two clusters occupy disparate interstellar environments. NGC~869 is embedded in a prominent bright diffuse structure associated with substantial interstellar dust, while NGC~884 is located in a relatively darker field with suppressed overall background emission, despite a higher relative dust contribution to its faint ambient radiation.

\subsection{Fundamental parameters and chemical properties}\label{sec:params}

With clean membership catalogs, we determined the fundamental parameters of NGC~869 and NGC~884 through isochrone fitting of their CMDs. Because the clusters span spatially varying dust fields, as mentioned in Sect.~\ref{sec:members}, addressing differential reddening is a prerequisite for reliable parameter inference.

\begin{figure}[htbp]
    \centering
    \includegraphics[angle=0,width=44mm]{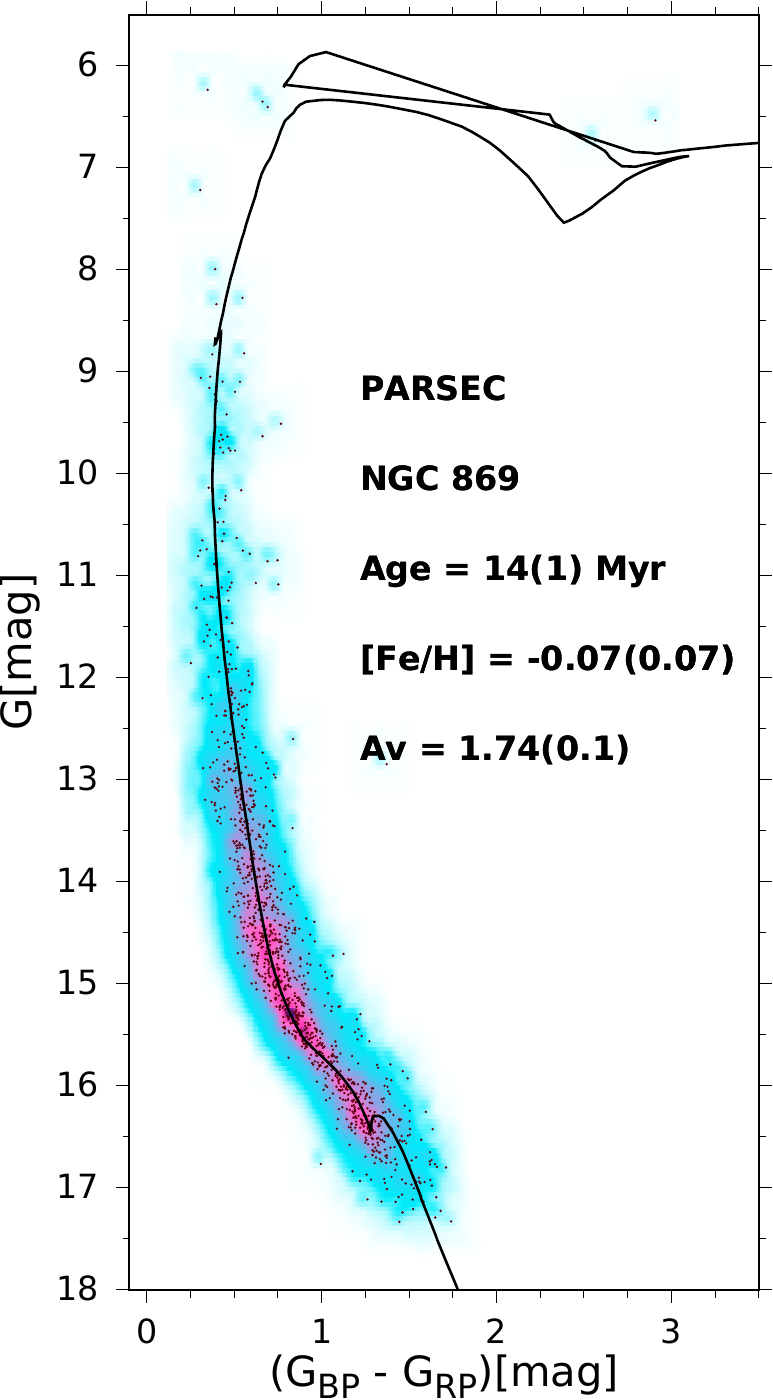}
    \includegraphics[angle=0,width=44mm]{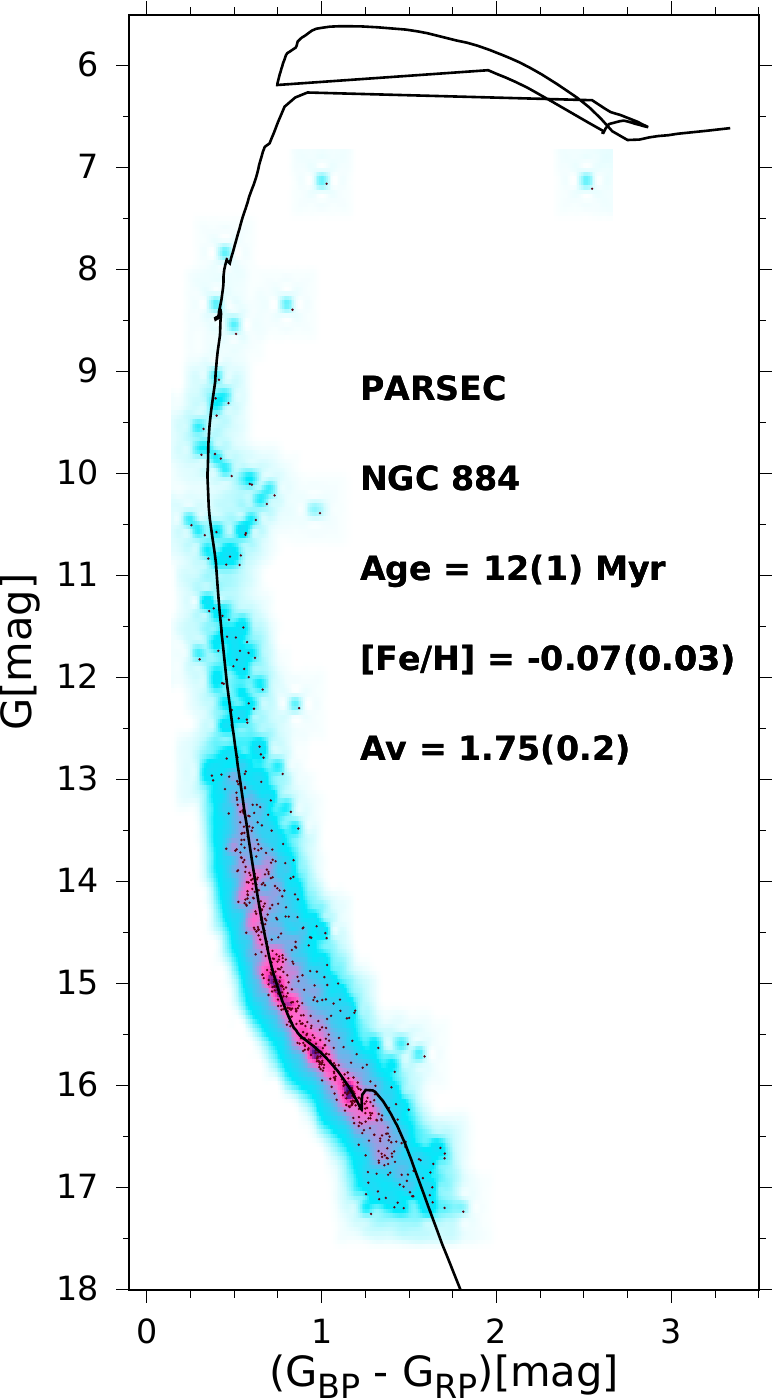}
    \caption{CMDs with best-fitting isochrone for NGC~869 (left) and NGC~884 (right) using the \texttt{fitCMD} of \citet{Bonatto2019}. Red dots, black line, and cyan Hess diagram represent members, the best-fitting isochrone, and stellar density distribution, separately.}
    \label{fig:cmd_fitting}
\end{figure}

We corrected for spatially varying extinction using the quadrant-based recursive method of \citet{Bonatto2020}. The field of view is divided into four quadrants; for each grid cell, the local reddening offset $\delta E\mathrm{(B-V)}$ is determined by minimizing the residual between the cell's Hess diagram and the cluster average, shifting along the reddening vector via simulated annealing. Each member star is then assigned its locally optimized extinction correction.

With the reddening-corrected CMDs, we then applied \texttt{fitCMD} \citep{Bonatto2019} to derive the clusters' ages, metallicities, and extinctions. The theoretical isochrones adopted by the \texttt{fitCMD} are the \texttt{PARSEC~v1.2S+COLIBRI~PR16} models \citep{Bressan+2012, Marigo+2017}. The algorithm pre-computes IMF-based isochrone templates, constructs simulated Hess diagrams by scaling and shifting these templates according to cluster mass, age, metallicity, extinction, and distance modulus, and iteratively minimizes the weighted residual against the observed CMD until convergence. We performed this fitting independently for both clusters.

The best-fitting parameters are summarized in Table~\ref{table:literature} and displayed in Fig.~\ref{fig:cmd_fitting}. The color excess is $E\mathrm{(B-V)}=0.56^{+0.03}_{-0.02}$ for NGC~869 and $E\mathrm{(B-V)}=0.56^{+0.07}_{-0.02}$ for NGC~884. The best-fitting ages are $14\pm1$~Myr for NGC~869 and $12\pm1$~Myr for NGC~884, with metallicities of ${\rm [Fe/H]}=-0.07^{+0.07}_{-0.02}$ and ${\rm [Fe/H]}=-0.07^{+0.03}_{-0.03}$, respectively. Within the uncertainties, both clusters are consistent with coeval formation and approximately solar metallicity, supporting a shared origin within the same giant molecular cloud complex.

A comparison with previous studies is also presented in Table~\ref{table:literature}. Our derived extinctions are broadly consistent with many published cluster measurements within formal uncertainties \citep[e.g.,][]{Keller2001, Slesnick2002, Zhong2020, Cantat2020, Dias2021, Hunt2024}. The ages are consistent with the previous literature but younger than recent research. We obtained a higher metallicity relative to most literature estimates. Our values are consistent with \citet{Zhong2020, Dias2021, Zhang2024, Cavallo2024, Yang2025} for NGC~869 and \citet{Dias2021, Cavallo2024} for NGC~884 within their respective uncertainties. Collectively, age and extinction exhibit widespread consistency with published data, while metallicity displays partial agreement with a limited subset of existing studies. Some studies \citep[e.g.,][]{Kharchenko+2013, Li2025, Tasdemir2026} find older ages or lower metallicities. These discrepancies may arise from different member selection criteria or isochrone sets. Specifically, NGC~869 is older than NGC~884 by approximately 2~Myr. Possible explanations include sequential star formation within the same molecular cloud, the presence of exotic stars (e.g., blue stragglers, unresolved binaries) that broaden the CMD, and the well-known degeneracy among extinction, age, and metallicity. Nevertheless, similar extinctions, ages, and metallicities suggest close temporal proximity in their formation, favoring a coeval formation scenario consistent with recent work \citep{Tasdemir2026}.

\begin{figure}[htbp]
   \centering
   \includegraphics[angle=0,width=76mm]{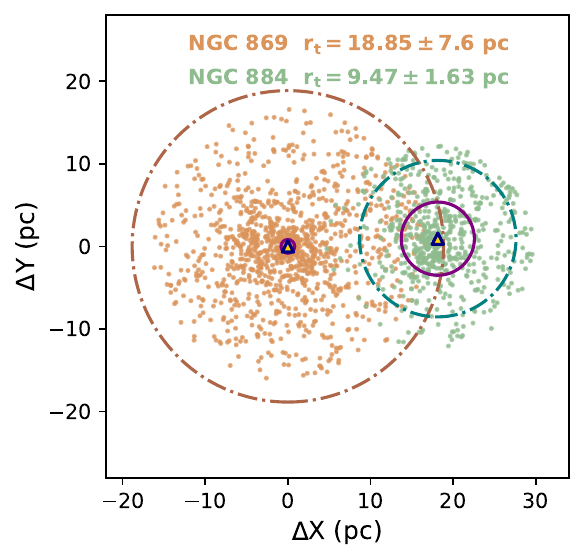}
   \caption{Projected spatial distribution of NGC~869 (orange) and NGC~884 (green) members on the projected spatial distribution. Yellow triangles mark the centers of both clusters, with the origin placed at NGC~869’s center and the NGC~884 counterpart positioned at ($\Delta \mathrm{X}$, $\Delta \mathrm{Y}$) = (18.1, 0.9) pc. Purple solid circles denote core radii with brown and teal dashed circles being the best-fitting tidal radii for NGC~869 and NGC~884, separately.}
\label{fig:projected_distribution}
\end{figure}

\subsection{Spatial structure and radial density profiles}\label{sec:structure}

\begin{figure*}[htbp]
   \centering
   \includegraphics[angle=0,width=140mm]{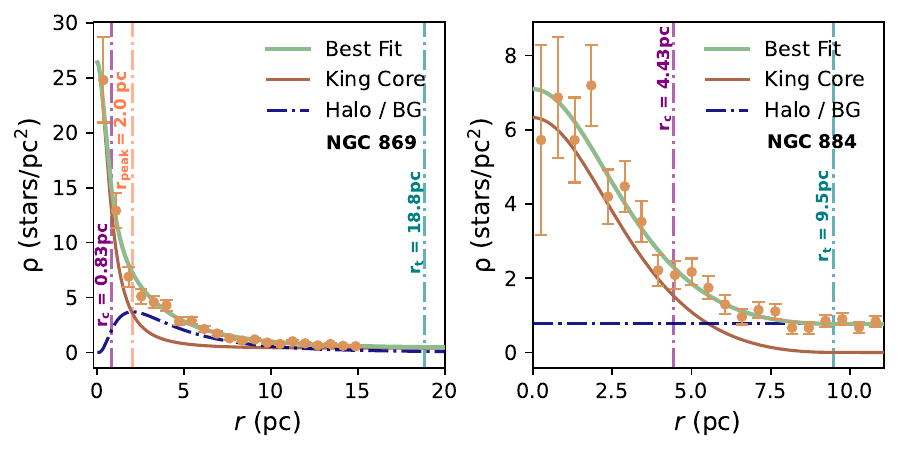}
   \caption{Radial density profiles (RDPs) of NGC~869 (left) and NGC~884 (right). Orange points with error bars show the observed density. The green curve is the best-fit two-component model (\texttt{King} core and halo) for NGC~869 and single \texttt{King} model for NGC~884. Brown curves and blue dashed lines denote the \texttt{King} core and background density, respectively. Vertical dashed lines mark the core radius (purple), halo peak radius (coral), and tidal radius (teal).}
   \label{fig:king_model_fit}
\end{figure*}

To characterize the spatial structure of the binary cluster, we first projected the member stars onto the plane of the sky. For each cluster, we determined the central coordinates $(l_0, b_0)$ and distance $d$ from its respective member stars. $l_0$ and $b_0$ are taken as the median galactic longitude and latitude of the members, and $d$ is computed as the inverse of the median parallax. We then converted each member star's galactic coordinates $(l, b)$ to Cartesian offsets $(\Delta x, \Delta y)$ relative to its cluster center via
\begin{align}
    \Delta x & = d \cdot \sin(l - l_0) \cdot \cos b, \nonumber\\
    \Delta y & = d \cdot (\cos b_0 \cdot \sin b - \sin b_0 \cdot \cos b \cdot \cos(l - l_0)).
\label{eq:projection}
\end{align}
The three parameters ($l_0$, $b_0$, and $d$) we adopted are listed in Table.~\ref{table:parameters}. The resulting projected distributions are presented in Fig.~\ref{fig:projected_distribution}, from which we can construct the radial density profiles (RDPs) for both clusters.

We employed the \texttt{King} model \citep{King+1962} to fit the RDPs of these two OCs,
\begin{equation}
    \rho(r) =\rho_0 \left[ \frac{1}{\sqrt{1+(r/r_\mathrm{c})^2}} - \frac{1}{\sqrt{1+(r_\mathrm{t}/r_\mathrm{c})^2}} \right]^2,
\label{eq:king}
\end{equation}
where $\rho(r)$ is the projected stellar surface density at radius $r$, $\rho_0$ is the central density, $r_\mathrm{c}$ is the core radius characterizing the inner density plateau, and $r_\mathrm{t}$ is the tidal radius where the density drops to zero. For NGC~884, the single \texttt{King} model yields a satisfactory fit with well-constrained parameters, with a core radius of $r_\mathrm{c} = 4.43 \pm 1.25$~pc and a tidal radius of $r_\mathrm{t} = 9.47 \pm 1.63$~pc. For NGC~869, however, the same model produces a poorly constrained tidal radius whose uncertainty exceeds the parameter estimate itself. This failure indicates that a single density component is insufficient to capture the structural complexity of NGC~869, a limitation likely exacerbated by its larger member sample and the partial projected overlap with NGC~884, which blur the outer boundary.

We therefore adopted a two-component model for NGC~869, consisting of a \texttt{King} core plus a \texttt{logarithmic Gaussian halo}, defined firstly by \citet{Zhong2022},
\begin{align}
    \Sigma(r) &= f_{\rm King}(r) + g_{\rm Gauss}(r), \nonumber\\
    f_{\rm King}(r) & = k\left[ \frac{1}{\sqrt{1+(r/r_\mathrm{c})^2}} - \frac{1}{\sqrt{1+(r_\mathrm{t}/r_\mathrm{c})^2}}\right]^2, \nonumber\\
    g_{\rm Gauss}(r) &\propto \exp\left[ - \frac{(\ln r-\mu)^2}{2\sigma^2}\right],
\label{eq:two_component}
\end{align}
where $\Sigma(r)$ is the total projected surface density, $f_{\rm King}(r)$ describes the concentrated core component with normalization $k$, core radius $r_\mathrm{c}$, and tidal radius $r_\mathrm{t}$, and $g_{\rm Gauss}(r)$ describes the extended halo component as a \texttt{log-Gaussian} with peak position $\mu$ and scale $\sigma$. To avoid unphysical extrapolation, we imposed an upper limit of 30~pc on the tidal radius during fitting. 
The two-component model yields a good description, with a compact core with $r_\mathrm{c} = 0.83^{+0.31}_{-0.22}$~pc, a halo peak at $r_\mathrm{peak} = 2.0^{+1.4}_{-1.6}$~pc, and a tidal radius of $r_\mathrm{t} = 18.85^{+7.60}_{-7.24}$~pc. The best-fit RDPs are displayed in Fig.~\ref{fig:king_model_fit}, and the corresponding tidal radii are overplotted on the projected spatial distributions in Fig.~\ref{fig:projected_distribution}.

As a test, we also applied the two-component model to NGC~884. But it converges to a physically unrealistic solution in which the \texttt{log-Gaussian} peak (${r_\mathrm{peak}}$ = 0.67 pc) lies well inside the \texttt{King} core radius ($r_\mathrm{c}$ = 3.02 pc). Such a configuration would indicate that the model is fitting the core itself with two overlapping components, which is degenerate with the single \texttt{King} description. We therefore retain the single \texttt{King} model for NGC~884.

The contrasting structural behaviors are readily understood from the projected maps in Fig.~\ref{fig:projected_distribution}. NGC~884 exhibits a regular, centrally concentrated profile with a density turnover at $\sim$10~pc, while NGC~869, on the contrary, shows a density core and an extended halo without a distinct density truncation within the observational coverage ($\sim$19~pc).

Given this apparent structural dichotomy between NGC~869 and NGC~884, we test whether this difference is sensitive to our treatment of ambiguous common members, as shown in Appendix~\ref{appendix: TC and SK}. We consider different treatments that exclude common stars entirely, assign common members based on weighted probabilities, separate common stars from spatial positions, and adopt different probability thresholds for membership assignment. \texttt{King} models often yield poor or non-convergent fits for these alternative membership samples. For NGC~884, fits fail or are poor for case A and B, while case C shows large residuals. For NGC~869, the fit fails for case C, and case A, B perform worse than our fiducial fit. Among the subset of cases delivering valid fits, the qualitative structural contrast persists. Different cases do not erase this dichotomy. Observationally, debris stellar groups surrounding this binary cluster system have been reported by \citet{Zhong2019}, suggesting the presence of extra cluster candidate stars in the surrounding field.

\begin{figure}[htbp]
    \centering
    \includegraphics[angle=0,width=76mm]{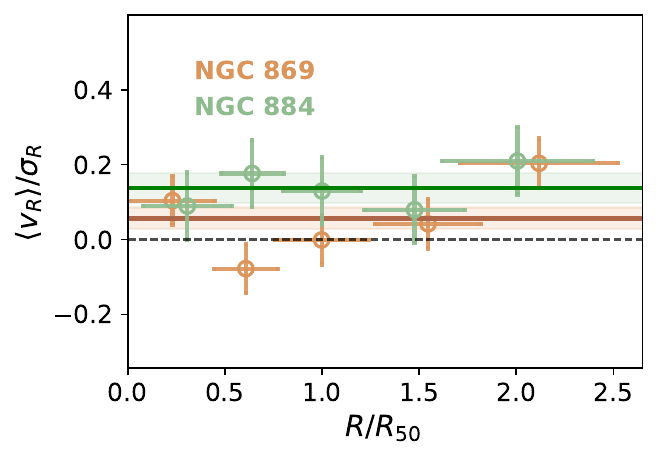}
    \includegraphics[angle=0,width=76mm]{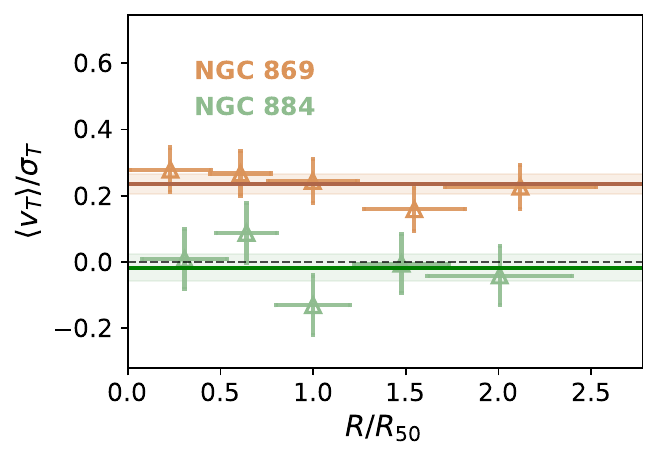}
    \caption{Radial component velocity ratio (top) and tangential component velocity ratio (bottom) on the physical ($\Delta x, \Delta y$) plane of NGC~869 (orange) and NGC~884 (green). Radial distances are normalized to each cluster's half-number radius $R_{50}$. Colored solid lines show mean velocity ratios, while circles and triangles for binned radial and tangential ratios with error bars, respectively. The black dash line marks the zero baseline $V_R/\sigma_R$ = 0 or $V_T/\sigma_T$ = 0, the theoretical expectation for an isotropic, non-rotating system in dynamical equilibrium.}
    \label{fig:component_exp}
\end{figure}

\begin{figure*}[htbp]
   \centering
   \includegraphics[angle=0,width=186mm]{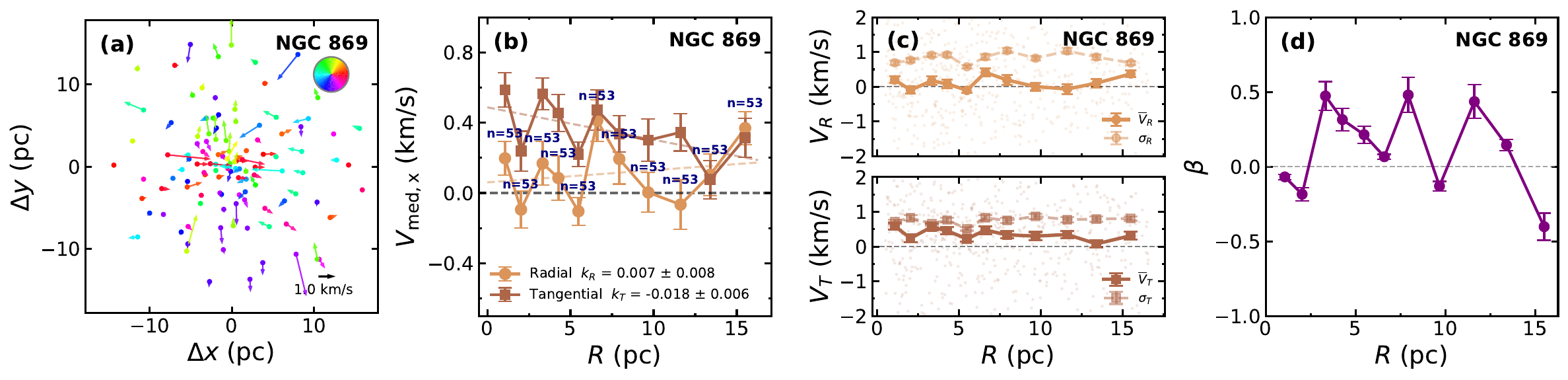}
   \caption{Projected kinematic distributions and velocity parameter profiles of the NGC~869 core sample. Panel (a): Projected residual velocity field distribution of core stars. Discrete arrows represent stellar motion, with arrow directions denoting motion vectors, lengths proportional to velocity magnitude and colors encoding velocity orientations. The scale bar in the lower right represents 1~km/s. Panel (b): Linear fitting profiles of radial and tangential velocities. Orange and brown markers represent binned median velocities, with error bars indicating median standard errors (SEMAD, defined as $\mathrm {MAD}/\sqrt{n}$); blue texts label the stellar count per equal-number bin. Best-fit slopes and uncertainties for both velocity components are annotated. The black dash line denotes $V_{\mathrm{med,x}} = 0$ . Panel (c): Median and dispersion profiles of radial and tangential velocities. Orange and brown solid lines and symbols represent median velocities, while dashed lines indicate the corresponding velocity dispersions. All error bars correspond to SEMAD uncertainties. Gray background points show individual stellar velocity measurements. The horizontal gray dashed line is zero velocity baseline. Panel (d): Distribution of anisotropic parameter $\beta$. The gray dashed line marks the isotropy boundary $\beta = 0$.}
   \label{fig:NGC869_exp_detail}
\end{figure*}

\begin{figure*}[htbp]
   \centering
   \includegraphics[angle=0,width=186mm]{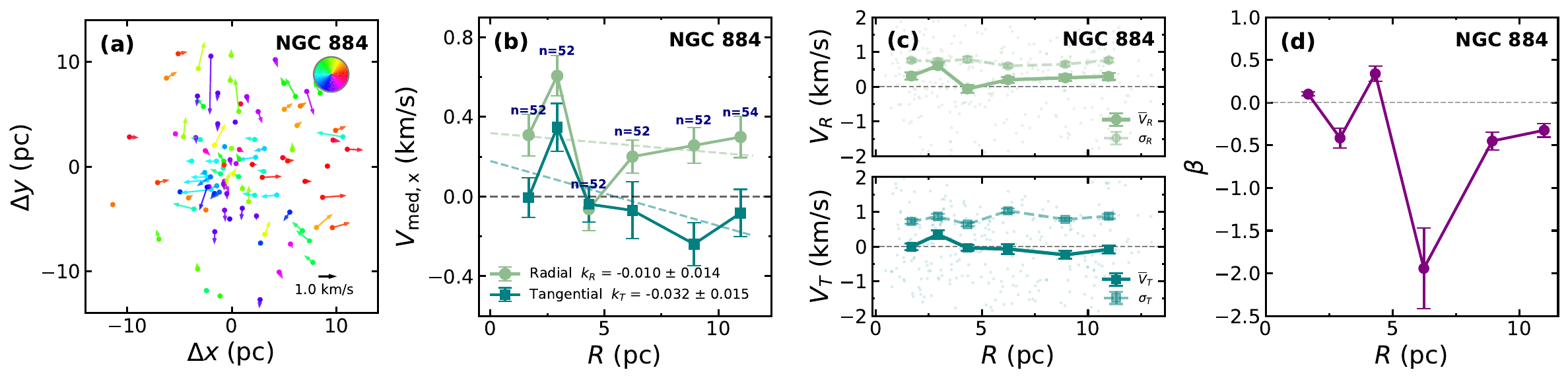}
   \caption{Same as Fig~\ref{fig:NGC869_exp_detail}, but for NGC~884, with different colors.}
   \label{fig:NGC884_exp_detail}
\end{figure*}

\subsection{Kinematic states: expansion and rotation}\label{sec:kinematics}

Having established the spatial structure and RDPs of both clusters in Sect.~\ref{sec:structure}, we now turn to their internal kinematic states, focusing on two key diagnostics of radial expansion (or contraction) and bulk rotation. These are assessed through the radial and tangential components of the proper motions projected onto the plane of the sky. Before any kinematic interpretation, however, projection effects must be accounted for. Since all cluster members share essentially the similar space-velocity vector, its perspective projection varies systematically across the cluster face, while differences in the distances of individual stars further rescale the observed proper motions \citep{van_Leeuwen2009}. If left uncorrected, these purely geometric patterns would be misinterpreted as genuine expansion (or contraction) and bulk rotation.

To perform the projection correction, reliable systemic radial velocities ($\mathrm{RVs}$) are required. We cross-matched the \textit{LAMOST}~DR12\footnote{\url{https://www.lamost.org/dr12/}} \citep{Cui+2012, Wang+2020} and \textit{APOGEE}~DR17\footnote{\url{https://www.sdss4.org/dr17/irspec/spectro_data/}} \citep{Majewski+2017, Blanton+2017,Abdurro2022, Schonhut+2023} catalogs, utilizing both the low-resolution (LRS) and medium-resolution (MRS) \textit{LAMOST} spectra to achieve relatively high precision. We first removed obvious outliers from the combined sample. Given the heterogeneous quality of the $\mathrm{RVs}$ measurements from different instruments, we then applied strict quality cuts tailored to each data set. For \textit{LAMOST}~MRS data, \texttt{rv\_br\_flag = 0}, \texttt{bad\_b = 0}, \texttt{bad\_r = 0}, \texttt{SNR $\geq$ 10}, and \texttt{rv\_br1\_err $\leq$ 5}~km/s; for \textit{LAMOST}~LRS data, \texttt{snrr $\geq$ 10}, \texttt{snrg $\geq$ 10}, and \texttt{rv\_err $\leq$ 5}~km/s; for \textit{APOGEE} data, \texttt{SNR $\geq$ 10} and \texttt{VERR $\leq$ 5}~km/s. After applying these selection criteria, we obtained 157 stars with relatively reliable $\mathrm{RV}$s for NGC~869 (119 from MRS, 25 from LRS, and 13 from \textit{APOGEE}) and 61 stars for NGC~884 (38 from MRS, 17 from LRS, and 6 from \textit{APOGEE}). Subsequently, we fitted a \texttt{Gaussian} function to the $\mathrm{RV}$ distribution of the members of each cluster, adopting the mean of the best-fitting \texttt{Gaussian} as the systemic $\mathrm{RV}$ and its standard deviation as the velocity dispersion, yielding $\mathrm{RV} = -41.04^{+0.81}_{-0.79}$~km\,s$^{-1}$, $\sigma_{\mathrm{RV}} = 9.85^{+0.62}_{-0.56}$~km\,s$^{-1}$ for NGC~869 and $\mathrm{RV} = -42.69^{+1.54}_{-1.58}$~km\,s$^{-1}$, $\sigma_{\mathrm{RV}} = 11.65^{+1.24}_{-1.02}$~km\,s$^{-1}$ for NGC~884.

With the systemic $\mathrm{RVs}$ in hand, we then corrected the proper motions for projection effects following the formalism from \citet{Jadhav2024}, which is based on the perspective-effect framework originally developed by \citet{van_Leeuwen2009}. The perspective-induced apparent motions are computed as
\begin{align}
    \mu_{\alpha*,i} &\approx \frac{\varpi_i}{\varpi_0}\left[\mu_{\alpha*,0} - \Delta\alpha_i \cos\delta_0 \frac{\mathrm{RV}_0 \varpi_0}{\kappa} + \Delta\alpha_i \sin\delta_0 \mu_{\delta,0}\right], \nonumber \\
    \mu_{\delta,i} &\approx \frac{\varpi_i}{\varpi_0}\left[\mu_{\delta,0} - \Delta\delta_i \frac{\mathrm{RV}_0 \varpi_0}{\kappa} - \Delta\alpha_i \sin\delta_0 \mu_{\alpha*,0}\right],
\label{eq:correction}
\end{align}
where $\mathrm{RV}_0$ is the systemic $\mathrm{RV}$, $\varpi_0$ is the median parallax of members, $\varpi_i$ is the individual parallax of star $i$, $\delta_0$ is the cluster declination, $(\mu_{\alpha*,0}, \mu_{\delta,0})$ is the cluster proper motion, $(\Delta\alpha_i, \Delta\delta_i)$ is the angular offset of star $i$ from the cluster center in radians, with $\Delta \alpha_i \equiv (\alpha_i - \alpha_0) \cos \delta_i$, $\Delta \delta_i \equiv \delta_i - \delta_0$, and $\rm \kappa = 4.74047$ is the conversion constant. These adopted central positions, proper motions, and parallax correspond to the values listed in Table~\ref{table:parameters}. The corrected kinematic quantities are then obtained by subtracting these perspective terms from the observed values via
\begin{align}
    \mu_{\alpha*,\mathrm{corr}} &\approx \mu_{\alpha*} - \mu_{\alpha*,i}, \nonumber \\
    \mu_{\delta, \mathrm{corr}} &\approx \mu_{\delta} - \mu_{\delta,i}.
\label{eq:corrected}
\end{align}

After obtaining the corrected proper motions by Eq.~\ref{eq:corrected}, we computed the projected radial and tangential velocity components on the plane of the sky, as well as their uncertainties by the following equations \citep{de_Bruijne1999}:
\begin{align}
    v_R &= \mu_{\alpha*, \mathrm{corr}} \cdot \frac{\Delta\alpha \cos\delta}{d} + \mu_{\delta, \mathrm{corr}} \cdot \frac{\Delta\delta}{d}; \nonumber \\
    v_T &= -\mu_{\alpha*, \mathrm{corr}} \cdot \frac{\Delta\delta}{d} + \mu_{\delta, \mathrm{corr}} \cdot \frac{\Delta\alpha \cos\delta}{d}; \nonumber \\
    \langle v_{\mathrm{X}} \rangle &= \frac{1}{N} \sum_{i=1}^{N} v_{\mathrm{X}}, \quad(\mathrm{X} = \mathrm{R}, \mathrm{T});
    \nonumber \\
    \sigma_{\mathrm{X}} &= \sqrt{\frac{1}{N} \sum_{i=1}^{N} (v_{\mathrm{X},i} - \langle v_\mathrm{X} \rangle)^2}, \quad (\mathrm{X} = \mathrm{R}, \mathrm{T}),
\label{eq:project-corr}
\end{align}
where $d$ is the cluster distance, and $\Delta\alpha \equiv\alpha-\alpha_0$ and $\Delta\delta \equiv \delta - \delta_0$ are the angular offsets from the cluster center in radians.

\subsubsection{Full-sample expansion and rotation diagnostics}

Following \citet{Della2025}, we adopted the ratio $\langle v_R \rangle/\sigma_R$ as a diagnostic of the cluster's expansion or contraction state, where positive and negative values indicate expansion and contraction, respectively. For both NGC~869 and NGC~884, the integrated ratios are positive but small, lying in the range 0--0.2, as shown in the top panel of Fig.~\ref{fig:component_exp}. Given their modest formal significance, we regarded them as tentative evidence for mild expansion rather than a firm detection. The profiles of $\langle v_R \rangle/\sigma_R$ rise from the cluster center to the outskirts, indicating that any expansion is more prominent in the outer regions while the cores remain largely unaffected.

Similarly, we computed $\langle v_T \rangle/\sigma_T$ as an indicator of bulk rotation, with values departing from zero in either direction signaling net rotation. From the bottom panel of Fig.~\ref{fig:component_exp}, we can see that NGC~869 has $\langle v_T \rangle/\sigma_T \approx 0.2$, suggesting a weak rotational signal, whereas the ratio for NGC~884 is consistent with zero. We caution that a vanishing global ratio does not by itself exclude rotation, because a radius-dependent signal is diluted in a full-sample average; we return to this point in Sect.~\ref{sec:coresample}.

\subsubsection{Core sample selection and kinematic profiles}\label{sec:coresample}

The diagnostics above are computed in 2D projection and are therefore potentially diluted by the superposition of stars along the line of sight. Members at the near and far extremes of the cluster depth project onto the same central region of the sky, blurring any radially dependent signal. To mitigate this, we restricted the detailed analysis to a core sample selected via a parallax cut of $\pm$1~MAD (median absolute deviation) around the median parallax of the members. This procedure isolates the member stars most tightly concentrated along the line of sight, excluding foreground and background members that would otherwise overlap onto the projected core.

We next applied equal number binning for core stars to demonstrate internal expansion and contraction trends. Figures~\ref{fig:NGC869_exp_detail} and \ref{fig:NGC884_exp_detail} show the spatial distribution and dynamical properties of the parallax-clipped core sample. The astrometric uncertainties related to the projection correction and velocity decomposition are propagated via \texttt{MCMC} with 500 iterations per member star, with Eqs.~\ref{eq:projection},~\ref{eq:correction},~\ref{eq:corrected}, and~\ref{eq:project-corr}. The median and MAD of the 500 realizations are adopted as the final estimate and uncertainty.

For NGC~869, the panel (a) of Fig.~\ref{fig:NGC869_exp_detail} shows the residual velocity vector field for the core sample on the physical ($\Delta x, \Delta y$) plane, with positions projected via Eq.~\ref{eq:projection} (with \texttt{R.A.} and \texttt{Dec.} replacing $l$ and $b$). Based on the residual velocity and position distribution in panel (a), we derived the kinematic features that were obscured in the full-sample analysis, as shown in the panel (b) of Fig.~\ref{fig:NGC869_exp_detail}. The median velocity of the radial component ($V_{\mathrm{med, R}}$) rises slightly with projected radius from the cluster center, yielding $k_R = 0.007 \pm 0.008$~km~s$^{-1}$~pc$^{-1}$. This value is consistent with zero. Besides, the radial velocity exhibits transitions from positive to negative for entire range of $R$. Tangential velocity in panel (b) remains positive across all radial bins. Though its values appear lower at about 2~pc, 5~pc and 13~pc, with higher values in the intervening bins, the scatters are comparable to the measurements uncertainties and does not provide an evidence of differential rotation. Totally, it shows a shallow negative gradient $k_T = -0.018 \pm 0.006$~km~s$^{-1}$~pc$^{-1}$. Given the relatively large fitting uncertainties, the overall radial and tangential signal remain inconclusive. The data are consistent with a near-isotropic velocity field, as also seen in panel (c) where the radial velocity median rises slowly with radius, mirroring the gradients in panel (b).

We then perform robustness tests to examine the stability of the velocity gradient under varied bin numbers and different thresholds for core-sample selection, as detailed in Appendix~\ref{appendix: kinematics gradient}. Full numerical outputs can be seen in Table.~\ref{table:slope_bin} and \ref{table:slope_clip}. They also report null-hypothesis test $p$-value from two independent realizations, a permutation test and a synthetic \texttt{Gaussian}-random velocity-field test. For NGC~869, all $p$-values larger than 0.05 mean that radial and tangential velocity gradients are consistent with zero.

In addition, we also investigated the anisotropy of this object and adopted the anisotropy parameter defined as
\begin{equation}
    \beta = 1 - \frac{\sigma_T^2}{\sigma_R^2},
    \label{eq:beta}
\end{equation}
where $\sigma_T$ and $\sigma_R$ are the tangential and radial component velocity dispersions, respectively. Positive $\beta$ signifies radial anisotropy, where the radial component velocity dispersion exceeds the tangential component ($\sigma_R > \sigma_T$). Negative $\beta$ indicates tangential anisotropy, and $\beta = 0$ corresponds to isotropy. From panel~(d) of Fig.~\ref{fig:NGC869_exp_detail}, we found that the anisotropy parameter $\beta$ is positive over most of the core region ($R$<12~pc) and becomes negative beyond 12~pc. The transition is not smooth, as the inner $\beta$ is not strictly monotonic.

For NGC~884, we found no significant trend in panel (a) of Fig.~\ref{fig:NGC884_exp_detail}. The radial velocity slope is $k_R=-0.010\pm0.014$\,km\,s$^{-1}$\,pc$^{-1}$ in the panel (b), which is  statistically insignificant. The binned radial velocities remain positive throughout the inner region ($R$~<~3~pc), decrease sharply at $\sim$~5~pc, and then rise again in the outer regions ($R$~>~5~pc). Although none of the individual bins provides significant evidence for expansion, the radial velocities are positive in most bins. The radial velocity profile of NGC~884 is less variable than that of NGC~869, but neither cluster shows a conclusive expansion signal. The tangential profile shows a negative gradient ($k_T = -0.032 \pm 0.015$\,km\,s$^{-1}$\,pc$^{-1}$), which is only marginally significant. The teal symbols keep positive only for member stars within $\sim$3--5~pc, but the sign changes are comparable to the measurement uncertainties which do not support kinematic signal. We also note that the robustness tests for NGC~884 show no significant signals similarly, which indicate that the core sample exhibits no significant expansion or contraction. Moreover, both radial and tangential component velocity dispersions in panel (c) of Fig.~\ref{fig:NGC884_exp_detail} rise moderately from the core to the outskirts. In panel (d), $\beta$ is predominantly negative across most radii, with a brief positive excursion at $R\sim$1~pc and $R\sim$3--5~pc, corresponding to tangentially anisotropy kinematics in the outer regions ($R$ > 5~pc).

\begin{figure*}[htbp]
   \centering
   \includegraphics[angle=0,width=90mm]{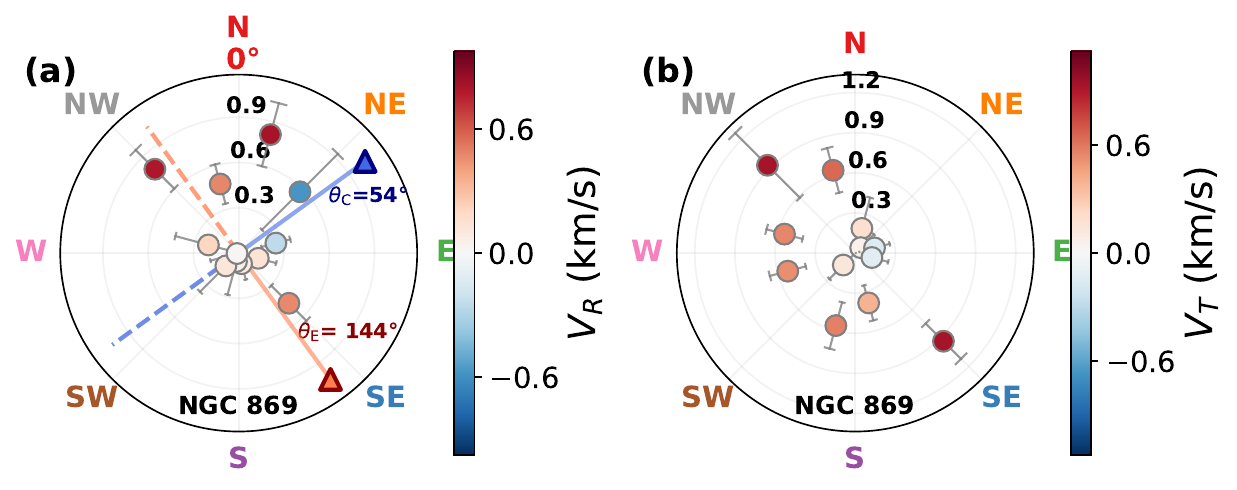}
   \includegraphics[angle=0,width=90mm]{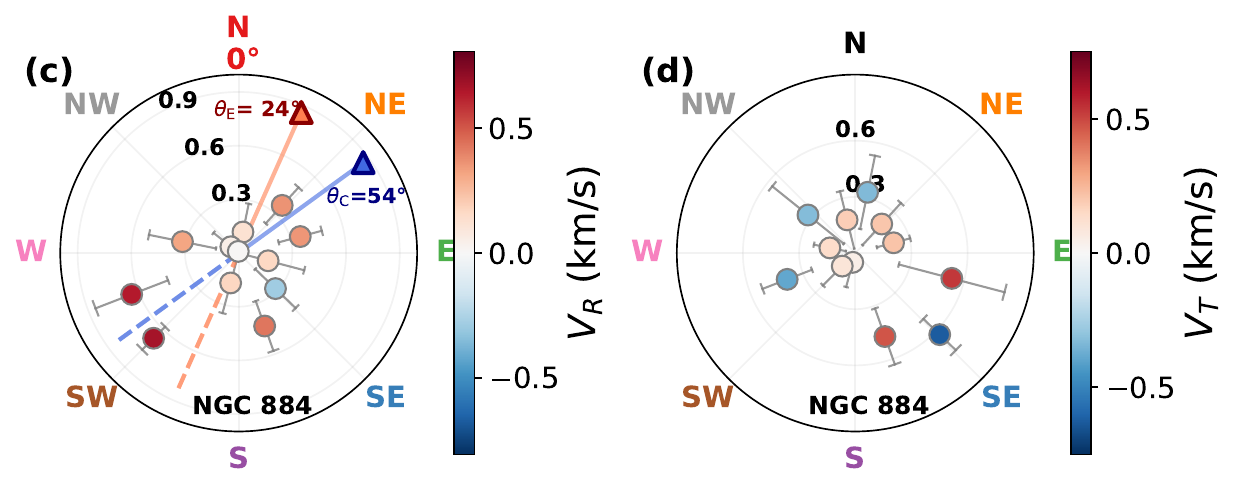}
   \caption{Polar distributions of the radial component velocity $V_R$ ((a) and (c)) and tangential component velocity $V_T$ ((b) and (d)) for NGC~869 and NGC~884. Point colors scale with velocity magnitude via the color bars and gray error bars represent the SEMAD uncertainties; coral and blue symbols mark the directions of maximum expansion and contraction respectively. Radial maps ((a) and (c)) display azimuthal variations in expansion and contraction, while tangential maps ((b) and (d)) capture the rotational signatures of each cluster.}
   \label{fig:polar_dtail}
\end{figure*}

\begin{figure*}[htbp]
   \centering
   \includegraphics[angle=0,width=90mm]{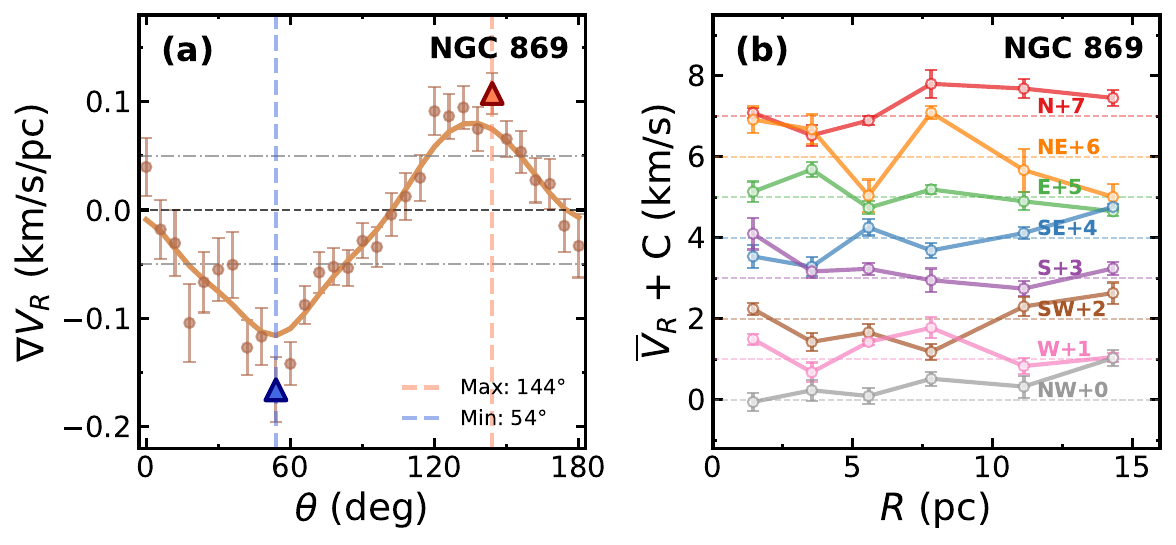}
   \includegraphics[angle=0,width=90mm]{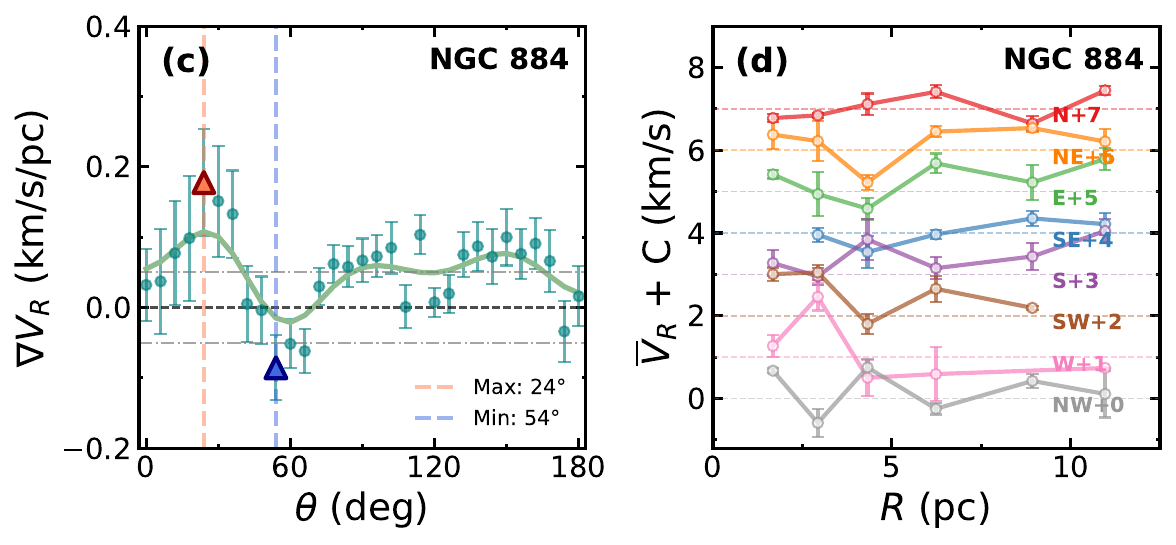}
   \caption{Expansion gradient against azimuthal angle and eight-sector radial velocity profiles for NGC~869 and NGC~884. Panel (a): Radial expansion gradient $\nabla V_R$ as a function of azimuthal angle $\theta$ for NGC~869. Vertical coral and blue dashed lines mark the directions of maximum expansion and largest contraction, respectively. The horizontal black and gray dashed lines indicate zero gradient and the $\pm0.05$ km~s$^{-1}$~pc$^{-1}$ thresholds, respectively. Panel (b): Radial velocity profiles of NGC~869 in eight azimuthal sectors, with offset vertically by 1 km~s$^{-1}$; error bars represent the SEMAD uncertainties. Panel (c): Same as panel (a), but for NGC~884. Panel (d): Same as panel (b), but for NGC~884.}
   \label{fig:azimuthal_detail}
\end{figure*}

\subsection{Azimuthal anisotropy of the expansion}
\label{sec:anisotropy}

The azimuthally averaged diagnostics in Sect.~\ref{sec:kinematics} quantify the degree to which each cluster expands or rotates, but not whether these motions have a preferred direction. Moreover, the weak azimuthally averaged signals in Sect.~\ref{sec:kinematics} could be the small residuals of much larger directional flows that cancel in the mean. Decomposing the residual velocities of the core sample by position angle is therefore the natural next step, allowing us to further analyze the kinematic trends, for later consideration of possible scenarios in Sect.~\ref{sec:discussion}. Throughout this subsection, position angles $\theta$ are measured from north ($\theta = 0^{\circ}$) increasing clockwise through east.

As a first, we mapped the residual velocities in polar coordinates centered on each cluster as displayed in Fig.~\ref{fig:polar_dtail}. The core-sample members are divided into 12 azimuthal groups of equal width $30^{\circ}$, starting from north and proceeding clockwise. For each azimuthal bin, we computed the median velocity over the 500 \texttt{Monte~Carlo} iterations of Sect.~\ref{sec:kinematics}. Each point is plotted at the median $(\theta, |V_R|)$ of the members in its cell and colored by the median velocity of the cell, the points are binned values, not individual stars, and the gray bars indicate the corresponding SEMAD (Standard Error of the Median Absolute Deviation) uncertainties, calculated as $\mathrm{MAD}/\sqrt{n}$.

For NGC~869, the radial component in panel (a) of Fig.~\ref{fig:polar_dtail} is predominantly positive along the \texttt{SE}--\texttt{NW} axis and negative around \texttt{NE}--\texttt{SW}, whereas the tangential component in panel (b) is small almost everywhere, with mildly enhanced positive values at opposite ends of the same axis, i.e. a single, weak sense of counterclockwise rotation. For NGC~884, the radial component in the panel (c) exhibits a positive values across nearly all azimuths. Meanwhile, the tangential component in panel (d) displays random fluctuations between positive (counterclockwise) and negative (clockwise) over most azimuths. Although negative values dominate along \texttt{SE}--\texttt{NW} direction, the overall pattern lacks a coherent, large-scale symmetry. This erratic sign variation likely reflects an unorganized velocity field. The coral and blue dashed axes in panels (a) and (c) mark the preferred directions measured quantitatively below.

To quantify the directional dependence of the expansion, we measured the local expansion gradient as a function of $\theta$, as shown in the panels (a) and (c) of Fig.~\ref{fig:azimuthal_detail}. A sector window of fixed width $30^{\circ}$ is slid across the range $0^{\circ} \leq \theta \leq 180^{\circ}$ in steps of $6^{\circ}$, again clockwise from north; restricting $\theta$ to $180^{\circ}$ assumes that the pattern is approximately symmetric under $\theta \rightarrow  \theta + 180^{\circ}$, which holds exactly for a two-axis (quadrupolar) geometry. To ensure this pattern is not an artifact of the binning scheme, we performed a robustness test across various azimuthal window widths (20--50$^{\circ}$) and step sizes (2--6$^{\circ}$). Test results are detailed in Appendix~\ref{appendix: rotation}. Within each window we fitted a straight line to $V_R$ as a function of projected radius $R$ (such as Fig.~\ref{fig:Appendix-lslope} presented in appendix), and the slope,
\begin{equation}
    \nabla V_R \equiv \frac{{\rm d}V_R}{{\rm d}R} \quad [{\rm km\,s^{-1}\,pc^{-1}}],
    \label{eq:expansionrate}
\end{equation}
defines the local expansion gradient along that direction. $\nabla V_R > 0$ means that the radial component velocity of members increases with radius (outflow strengthens or inflow weakens outward), $\nabla V_R < 0$ means that the radial component velocity decreases with radius (outflow weakens or inflow strengthens outward), and $\nabla V_R \simeq 0$ corresponds to no systematic variation of the radial component velocity with radius. Each window is resampled 500 times within the observational uncertainties. As shown in Fig.~\ref{fig:Appendix-lslope}, the plotted points are the medians of the 500 slopes, with the error bars being their SEMAD and the points being connected by a smooth curve to guide the eye.

For NGC~869, we can see from the panel (a) of Fig.~\ref{fig:azimuthal_detail} that the expansion gradient varies smoothly and sinusoidally with position angle, reaching its maximum near $\theta \approx 144^{\circ}$ (\texttt{SE}), and its minimum near $\theta \approx 54^{\circ}$ (\texttt{NE}). The two extrema are separated by $\sim 90^{\circ}$, which is characteristic of a quadrupolar distortion, with the cluster stretched along the \texttt{SE}--\texttt{NW} axis and compressed along the perpendicular \texttt{NE}--\texttt{SW} axis. The robustness test in Table.~\ref{table:angle test} consistently recovered the extrema angles within $\sim132^{\circ}$--144$^{\circ}$ and $\sim36^{\circ}$--60$^{\circ}$. In addition, we used bootstrap resampling (500 iterations) to quantify the statistical uncertainties of these preferred directions. The analysis suggests their high stability, yielding $\theta_\mathrm{max}$ = 126.4$^{\circ}\pm$12.0$^{\circ}$ and $\theta_\mathrm{min}$ = 46.0$^{\circ}\pm$6.0$^{\circ}$. To further examine whether such gradient signals could arise merely from random noise, we performed a permutation null hypothesis test by shuffling radial velocities while keeping stellar positions fixed. Test details can be found in Appendix~\ref{appendix: velocity gradient}. The resulting null distributions for both clusters and comparisons with the observed gradients are shown in Fig.~\ref{fig:kinematic axes}. For NGC~869, the contraction axis is significant with $p$ = 0.009, while the expansion axis is no significant with $p$ = 0.176.

A decomposition $\nabla V_R(\theta) = C + B \cos (\theta-\theta_\mathrm{D}) + A \cos [2(\theta - \theta_\mathrm{E})]$ reveals a dominant quadrupole term, with an amplitude $ A = 0.121\pm0.0121$~km\,s$^{-1}$\,pc$^{-1}$ ($p$ < 0.001) and preferred direction $\theta_\mathrm{E} = 142.4\pm5.7^{\circ}$, as shown in Appendix~\ref{appendix: quadrupolar test}. A weak and non-significant dipole component ($p$ = 0.156) is present with $B = 0.0478\pm0.0473$~km\,s$^{-1}$\,pc$^{-1}$, which corresponds to the global radial gradient $k_R$ discussed in Sect.~\ref{sec:kinematics}. The constant term $C = -0.0411\pm0.0360$~km\,s$^{-1}$\,pc$^{-1}$ is negligible. The quadrupolar amplitude is much larger than the dipolar one, suggesting that the azimuthal kinematic structure is dominated by a quadrupolar distortion. As indicated by the gray dashed lines in panel (a), which mark the thresholds $\nabla V_R = \pm 0.05$~km\,s$^{-1}$\,pc$^{-1}$, we can distinguish significant gradients from those consistent with zero. The transition zone between the positive and negative regions supports a coherent quadrupolar deformation rather than a superposition of uncorrelated motions. Thus, the azimuthally averaged mild expansion is only the small residual of much larger, oppositely directed flows along the two axes. The velocity field of NGC~869 suggests that both isotropic and quadrupolar modes contribute to the overall kinematics. The corresponding strain rate, $\sim$0.12~Myr$^{-1}$ (note that $1$~km\,s$^{-1}$\,pc$^{-1} \approx 1.02$~Myr$^{-1}$), implies a deformation timescale of $\sim$8~Myr, comparable to the age of NGC~869.

In addition, from the panel (c) of Fig.~\ref{fig:azimuthal_detail}, we can see that the curve of NGC~884 is different from that of NGC~869. It is mildly positive over most of the covered range and rises to a marginal maximum, $\nabla V_R\approx+0.1\sim+0.15$~km\,s$^{-1}$\,pc$^{-1}$, around $\theta \approx 10^{\circ}$--40$^{\circ}$ (\texttt{N}--\texttt{NE}). However, the narrow minimum near $\theta \approx 60^{\circ}$ is consistent with zero within the errors and is not considered significant. As shown in Table.~\ref{table:angle test}, the robustness test gives the extrema angles within $\sim24^{\circ}$--$30^{\circ}$ and $\sim54^{\circ}$--$78^{\circ}$. Nevertheless, the Bootstrap resampling analysis gives $\theta_\mathrm{max} = 73^{\circ}\pm54^{\circ}$ and $\theta_\mathrm{min} = 86.6^{\circ}\pm24^{\circ}$, with large uncertainties that are inconsistent with the range of robustness test. The permutation test in Fig.~\ref{fig:kinematic axes} reveals no statistically significant axes, with $p$ = 0.326 for the expansion axis and $p$ = 0.90 for the contraction axis. Together, these results suggest that the feature does not form a coherent two-axis kinematic structure. We thus assume that the pattern is a localized fast-expanding sector superimposed on global bulk motion, rather than a two-axis geometry. Further, to derive an objective statistical criterion for these kinematic models, we fit competing models including constant, dipole, quadrupolar, and higher-order angular components for both clusters, as listed in Table.~\ref{tab:rotation}. The results indicate that NGC~869 favors the quadrupolar description and provide statistical support for the quadrupole model. NGC~884 instead favors higher-order angular components. This preference most likely arises from overfitting, and such higher-order models are not physically appropriate for this cluster.

A complementary view covering the full $360^{\circ}$ is given by the sector radial profiles, as shown in panels (b) and (d) of Fig.~\ref{fig:azimuthal_detail}. The core sample is divided into eight compass sectors of $45^{\circ}$ width (\texttt{N}, \texttt{NE}, \texttt{E}, \texttt{SE}, \texttt{S}, \texttt{SW}, \texttt{W}, \texttt{NW}) and, within each sector, into six radial bins containing almost identical numbers of members. Points are plotted only for bins that contain at least three stars. Empty bins indicate azimuthal-radial cells with insufficient members, especially for the \texttt{SE} and \texttt{SW} sectors for NGC~884. The points show the median $V_R$ in each radial bin with SEMAD error bars, and the eight profiles are stacked with vertical offsets of $1$~km\,s$^{-1}$. For each profile, the horizontal dashed line marks its own zero level. Points above the line correspond to net outward (expanding) motion, points below it to net inward (contracting) motion, and a profile crossing its zero line indicates a sign reversal of the radial streaming at that radius. In both clusters, the sign and magnitude of the radial streaming vary from sector to sector and persist across the full radial range, indicating that the anisotropies seen in panels (a) and (c) of Fig.~\ref{fig:azimuthal_detail} are a global property rather than a localized substructure. For NGC~869, the \texttt{NE}--\texttt{SW} sectors show large fluctuations around the zero level, with a net contraction-dominated state, consistent with the panel (a) of Fig.~\ref{fig:azimuthal_detail}. In contrast, the \texttt{NW} sector exhibits an expansion trend, particularly at large radii. The profiles also reveal that the \texttt{W} sector of NGC~884 appears to show the largest expansion at inner radii and contraction at large radii. Since this direction lies outside the $0^{\circ}$--$180^{\circ}$ range of panel (c), the mostly positive slopes there characterize only the \texttt{N}--\texttt{E}--\texttt{S} hemisphere, highlighting the extra information provided by the full 8-sector decomposition.

Therefore, while both clusters show apparent azimuthal variations, NGC~869 and NGC~884 exhibit a smooth, large-scale quadrupole and a non-significant localized fluctuation, separately. The differing orientations and amplitudes indicate that the anisotropies may not be produced by a single external perturbation, but more likely reflect the individual dynamical evolution of each cluster.

\begin{figure}[htbp]
    \centering
    \includegraphics[angle=0,width=76mm]{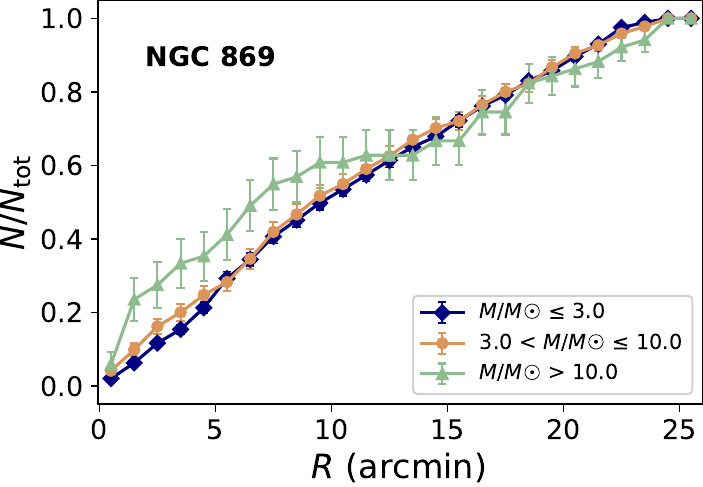}
    \includegraphics[angle=0,width=76mm]{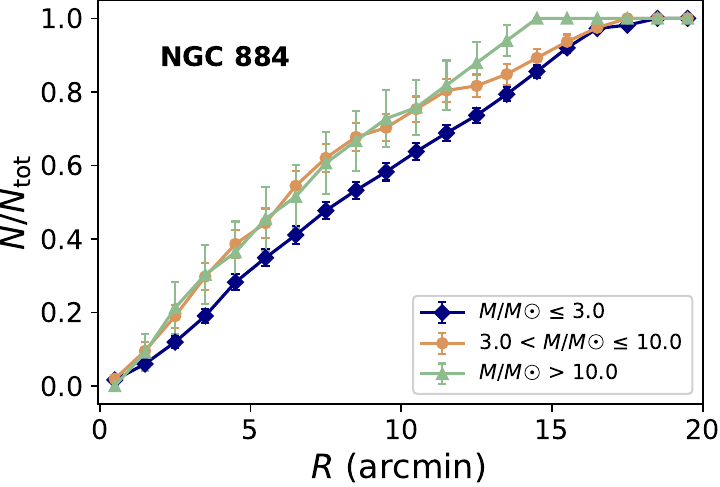}
    \caption{The normalized cumulative distributions for total members with different masses in NGC~869 (top) and NGC~884 (bottom).}
    \label{fig:mass_seg}
\end{figure}

\begin{figure}[htbp]
    \centering
    \includegraphics[angle=0,width=76mm]{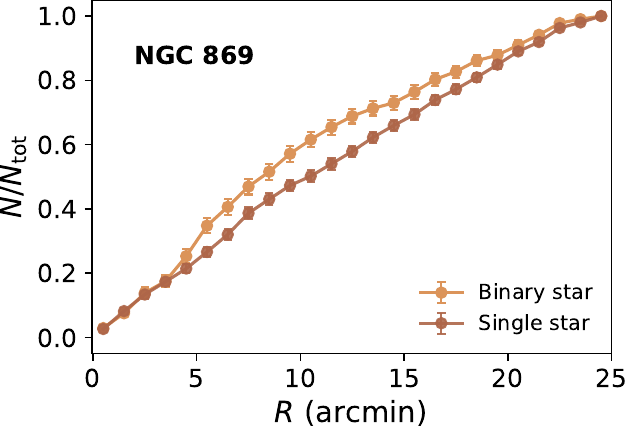}
    \includegraphics[angle=0,width=76mm]{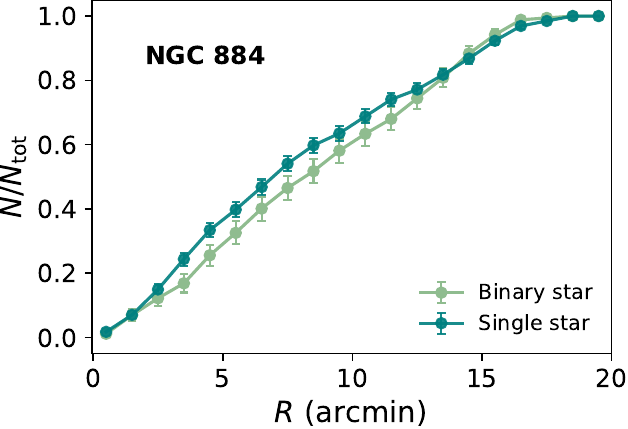}
    \caption{Normalized cumulative distributions of binary and single stars in NGC~869 (top) and NGC~884 (bottom). The binary stars are derived from \citet{Pang2023}; single stars are the remaining member stars.}
    \label{fig:mass_seg_binary}
\end{figure}

\begin{figure}[htbp]
    \centering
    \includegraphics[angle=0,width=76mm]{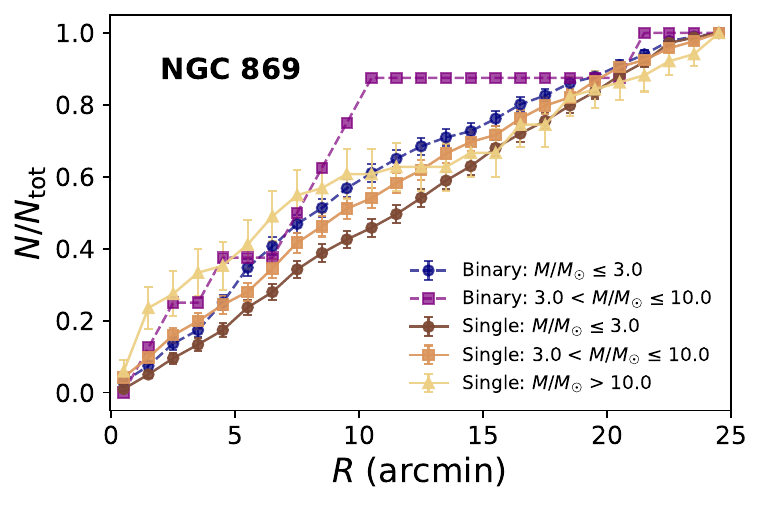}
    \includegraphics[angle=0,width=76mm]{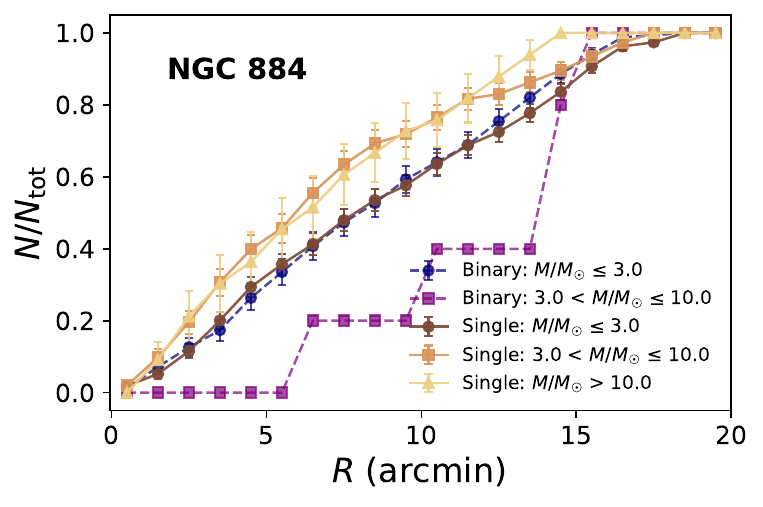}
    \caption{Normalized cumulative distributions of binary and single stars divided by stellar mass in NGC~869 (top) and NGC~884 (bottom).}
    \label{fig:mass_seg_all}
\end{figure}

\subsection{Mass segregation and binary star distributions}
\label{sec:segregation}

The kinematic anisotropy measured in both clusters may generate mutual gravitational perturbations and alter their long-term dynamical evolution. To comprehensively disentangle the factors regulating cluster relaxation, we further explored how binary fractions modify mass segregation, two-body relaxation \citep{Mamon+2019} and the subsequent evolutionary pathways of the two clusters.

Mass segregation \citep[e.g.,][]{Sagar1988, Vesperini2009, Dib2018, Zhang+2026} is the tendency for more massive stars to sink toward the cluster center while less massive stars populate the outskirts. It is a fundamental outcome of two-body relaxation and energy equipartition. Its strength and radial extent provide a direct observational constraint on the dynamical state and evolutionary age of a star cluster. To assess the degree of mass segregation in NGC~869 and NGC~884, we divided each cluster's observed member stars into three mass intervals ($M/M_{\odot} > 10$, $3 < M/M_{\odot} \leq 10$, and $M/M_{\odot} \leq 3$). All members considered here have $M>1M_{\odot}$ and we compared their cumulative radial distributions.

Figure~\ref{fig:mass_seg} presents the normalized cumulative radial distributions for three mass intervals in both clusters. Massive stars ($M/M_{\odot} > 10$) are the most centrally concentrated population in both NGC~869 and NGC~884, with approximately 40\% of such stars residing within $R \approx 5$~arcmin of the cluster center. 
To quantify the significance of mass segregation, we performed \texttt{Kolmogorov Smirnov} (KS) tests in different mass ranges. The two-sample KS test is a nonparametric method to compare whether two samples are drawn from the same cumulative distribution. For NGC~869, the KS tests give $p$ = 0.031 between massive stars and low-mass stars, $p$ = 0.176 between intermediate-mass stars and low-mass stars, and $p$ = 0.056 between massive stars and intermediate-mass stars. For NGC~884, the KS tests give $p$ = 0.123 between massive stars and low mass, $p$ = 0.034 between intermediate mass and low mass and $p$ = 0.453 for massive stars and intermediate mass. The results suggest that the signatures of mass segregation exist in both clusters, though from different mass ranges, consistent with the findings of \citet{Tasdemir2026}, but the degrees in each cluster are different.

Specifically, in NGC~869, the massive stellar population is distinct from the other groups out to $R \approx 10$~arcmin, while the intermediate and low-mass sequences largely overlap. This indicates that the segregation signature persists over a significant fraction of the cluster extent. In NGC~884, the cumulative distributions converge more rapidly, with the curves of intermediate-mass and the most massive stars becoming nearly indistinguishable within $R \approx 11$~arcmin, while low-mass stars still show a distinct radial profile from the two higher-mass bins. This suggests that mass segregation is less efficient or less advanced in NGC~884, consistent with its lower central density and longer relaxation timescale mentioned in Sec.~\ref{sec:structure}.

However, both clusters remain dynamically young and have not reached full energy equipartition. The most massive stars have not sunk all the way to the cluster centers; rather, they exhibit moderate central concentration without the evident radial compression expected in a fully relaxed system. This is consistent with the age of $\sim$13~Myr, which corresponds to only a few relaxation times in the central regions.

Given the abundant massive stars and primordial binaries in the young binary cluster, we further classified member stars into single and binary samples to explore how binary systems perform in mass segregation. We classified the member stars into single and binary samples using the CMD-based scheme of \citet{Pang2023}, as shown in Fig.~\ref{fig:Appendix-binary}. We defined the binary selection region in the CMD between the best-fitting single-star isochrone and the $q=0.4$ binary isochrone, with the latter serving as the boundary between single and binary stars. The original study limited the sample to (4 < $M_\mathrm{G}$ < 10) to eliminate contamination from rotating stars. Considering our sample characteristics dominated by bright stars, we adopted a revised magnitude cutoff of (1 < $M_\mathrm{G}$ < 5) in this work. The binary fractions is computed as the ratio of binary candidates to the total number of stars in the selected CMD region, with uncertainties estimated from \texttt{MCMC} iterations. 

The resulting binary fractions in our work are 63.72\% $\pm$ 1.32\% for NGC~869 and 51.52\% $\pm$ 1.97\% for NGC~884 using \texttt{Pang}'s method. An alternative method yields 58.55\% $\pm$ 1.17\% for NGC~869 and 44.04\% $\pm$ 1.61\% for NGC~884. The results are given in Table.~\ref{table:parameters} of Appendix~\ref{sec: supplyment}. To know how different factors influence the binary fraction, we tested extinction effect, stellar rotation, unresolved systems and the variation of $q$ threshold we use to determine the binary fraction quantitatively. Appendix~\ref{appendix: binary} shows that the robustness tests and the binary fractions are stable under different conditions. The systematically higher binary fraction in NGC~869 compared to NGC~884 is robust across both methods and may reflect the different dynamical environments.

This dynamical dichotomy further manifests in the radial spatial distributions of binaries and single stars. Figure~\ref{fig:mass_seg_binary} shows the normalized cumulative distributions for binary and single stars. As expected, in NGC~869, binary stars are more centrally concentrated than single stars. Approximately 60\% of binaries lie within $R\approx10$~arcmin, compared to only $\sim$50\% of single stars at the same radius. This segregation of binaries toward the cluster core is expected from their higher average mass and the energy equipartition argument. For NGC~884, binaries and single stars nearly overlap across the entire cluster radius, with only marginal deviations observed at intermediate radii, suggesting no binary segregation. To probe mass segregation among binary stars, we performed KS tests. The result also suggests that binary stars are more concentrated in the center ($p$ = 6.14$\times10^{-4}$) for NGC~869 but not for NGC~884 ($p$ = 0.73).

We further subdivided the binary and single populations by their masses, as displayed in Fig.~\ref{fig:mass_seg_all}. The segregation pattern is most evident among the most massive stars ($M/M_{\odot} > 10$), where single massive stars are the most centrally concentrated subgroup in both clusters. Among lower-mass stars ($M/M_{\odot} \leq 3$), NGC~869 shows distinct dynamical differences between binary and single stars, but still weaker than massive stars, while the separation is less distinct for NGC~884. This result is consistent with the reduced efficiency of dynamical segregation at lower masses, where the mass ratio between binaries and singles is smaller.

The mass segregation observed at the high-mass end raises the question of whether it has measurably altered the global mass distribution of the clusters. The mass functions are well fitted by a \citet{Kroupa2001} IMF with power-law indices $\alpha = 1.78\pm0.28$ ($R^2 = 0.936$) for NGC~869 and $\alpha = 1.95\pm0.29$ ($R^2 = 0.929$) for NGC~884, both lower than the canonical \texttt{Kroupa} value of $\rm \alpha = 2.3$ for $M > 0.5\,M_{\odot}$, as shown in Fig.~\ref{fig:Appendix-IMF} in Appendix~\ref{sec: supplyment}. This deviation suggests either an excess of massive stars in the cluster, which may reflect a top-heavy initial mass function, or a relative depletion of low-mass stars through dynamical escape \citep{Sagar1988}.

Overall, the mass segregation and binary distribution patterns reinforce the picture of two dynamically young clusters at different stages of internal evolution. NGC~869 exhibits greater mass segregation and a higher binary fraction, consistent with its denser core and more advanced relaxation. NGC~884 shows weaker but detectable mass segregation, compatible with its more regular structure and longer relaxation timescale. Neither cluster has reached full energy equipartition, in agreement with their $\sim$13~Myr age.

\section{Discussion}
\label{sec:discussion}

\subsection{The nature of the 333 common member stars}
\label{sec:common}

The physical origin of these 333 shared members remains an open question. Because this population lies at the overlapping interface, its  formation likely involves three three channels: \textit{(i)} dynamical exchange through encounters near the Lagrange points of the binary system, qualitatively consistent with binary cluster simulations \citep{Bekki2004}; \textit{(ii)} primordial formation in the gas filament connecting the two protocluster cores, which would preserve a kinematic fossil of the parent GMC structure \citep{Elmegreen2008, Pillsworth2024}; and \textit{(iii)} tidal interactions between the two clusters, possibly leading to mass exchange or capture. These channels are not mutually exclusive and all three likely contribute \citep{delaFuente2009}.

\subsection{Divergent dynamical evolution after birth}
\label{sec:divergent}

The 333 shared members suggest that $h$ and $\chi$~Persei are overlapping binary clusters with a common origin. Yet a shared origin does not preclude divergent fates. In $\sim$13~Myr, the two clusters have developed fundamentally different kinematic features that cannot be attributed to different ages, metallicities, or Galactic environments. Both clusters are subject to tidal perturbations, and their contrasting signatures likely originate from differing initial density structures.

\subsubsection{Speculative kinematic scenarios}

The kinematic signals reported in Sect.~\ref{sec:coresample} are consistent with zero and comparable to the null hypothesis. While no signal is detected, we explore plausible physical interpretations below, with the caveat that these remain speculative.

For NGC~869, the slowly rising radial velocity profile and the sign of $\beta$ with radius may reflect a mildly expanding core embedded in a tangentially anisotropic outer envelope, with a possible transition from radial to tangential anisotropy around $R\approx$12~pc. The tangential velocities remain positive across nearly all radial bins, which might hint at a weak, coherent counterclockwise motion, though no statistically significant rotation is found in Fig.~\ref{fig:NGC869_exp_detail}.

For NGC~884, the more variable radial velocity profile could reflect a non-monotonic kinematic structure, possibly a small central expansion. Regarding the larger tangential gradient, given the positive values within $\sim$3-5~pc and the negative values at larger radii, these features might be tentatively interpreted as a change in the rotation pattern across different radii.

If these features were real, NGC~884 would be the less evolved of the two clusters, and NGC~869 the more evolved. The former's larger tangential gradient and outer tangential anisotropy could reflect a less relaxed system; the latter's more centrally concentrated core might instead be expected to show earlier relaxation, consistent with its radial anisotropy at intermediate radii and its weaker rotation signal. The negative $\beta$ in the outer regions of NGC~869 might be a signature of preferential loss of radial-orbit stars or of modest tidal influence, rather than a primordial feature. We note that this picture is speculative and not established by the current data.

\subsubsection{Tidal perturbations or structure}

The structural dichotomy between these two coeval clusters motivates us whether mutual tidal interactions can reproduce the observed morphology. NGC~869 is more massive and centrally concentrated than NGC~884, with a denser core but an unexpectedly extended diffuse outer halo, while NGC~884 has a larger core radius and a relatively well-defined outer boundary.

To quantitatively assess the mutual tidal interaction and address whether it can produce the observed dichotomy, we estimate the ratio between the tidal acceleration induced by the companion cluster and self-gravitational acceleration. Following the tidal field description based on the spatial gradient of external gravitational field \citep{Renaud2011}, we adopted a point-mass approximation for companion cluster. In the limit where the distance of member stars from the cluster center ($R$) is much smaller than the 3D separation between the two cluster centers ($a$) that can be found in Table~\ref{table:parameters}, the radial tidal acceleration can be approximated as
\begin{equation}
    a_\mathrm{tide} \simeq \frac{2GM_\mathrm{comp}R}{a^3},
    \label{eq:a_tide}
\end{equation}
where $M_\mathrm{comp}$ is the mass of the companion cluster. The self-gravitational acceleration at the same radius is given by
\begin{equation}
    a_\mathrm{self} \simeq \frac{2GM_\mathrm{inner}}{R^2},
    \label{eq:a_self}
\end{equation}
where $M_\mathrm{inner}$ is the mass within radius ($R$). We therefore define a dimensionless parameter to characterize the relative tidal influence,
\begin{equation}
    \eta(R) = \frac{a_\mathrm{tide}}{a_\mathrm{self}} = 2\frac{M_\mathrm{comp}}{M_\mathrm{inner}} \left(\frac{R}{a}\right)^3,
    \label{eq:eta_R}
\end{equation}

To estimate $M_\mathrm{inner}$, we first calculated the projected distance of each member from the cluster center using its equatorial coordinates and the adopted cluster distance. The cumulative mass function within a given projected radius was then calculated by summing the stellar masses of all members and normalizing by the total mass of the member sample. The inner mass was subsequently estimated by multiplying this fraction by adopted total cluster mass ($M_1$, $M_2$). We note that the resulting $\eta$ values are only approximate indicators of relative tidal influence, not exact three-dimensional acceleration ratios, as the inner mass relies on projected stellar positions. Consequently, formal error bars of $\eta$ are omitted, and we focus on the systematic trend.

Figure~\ref{fig:Appendix-eta} shows the comparison $\eta$ for NGC~869 and NGC~884 at the same projected radius. At the projected radius of 9.46~pc, the estimated $\eta$ values are 4.044\% for NGC~869 and 8.041\% for NGC~884, indicating that the relative tidal strength in NGC~884 is $\approx$2 times that in NGC~869. The median ratio $\eta_\mathrm{869}/\eta_\mathrm{884}$ = 2.2 suggests a consistently stronger relative tidal influence on NGC~884, making its outermost weakly bound stars comparatively more susceptible to stripping.

According to \citet{delaFuente2010}, the two clusters will decouple and evolve as independent systems. Using the systemic proper motion, radial velocities and distances of both clusters, we compute their space velocities in the Galactocentric Cartesian frame with \texttt{Astropy} \citep{Astropy+2013, Astropy+2018}. The total 3D velocity is $V_\mathrm{3D} =[(\Delta v_x)^2+(\Delta v_y)^2+(\Delta v_z)^2]^{1/2} = 1.81\pm1.16$~km~s$^{-1}$, where $\rm \Delta v_\mathrm{i}$ are the Galactocentric velocity differences between the two clusters and the uncertainty is propagated from measurement errors. Under the assumption of a bound binary, we compute the orbital period $P_\mathrm{orb} = 201.4\pm69.9$~Myr from \texttt{Kepler}'s third law, $P_\mathrm{orb} = 2\pi ({a^3}/{[G(M_1+M_2)]})^{1/2}$. The corresponding circular orbital velocity is $V_\mathrm{orb} = 1.049\pm0.121$~km~s$^{-1}$, computed via $V_\mathrm{orb} = 2\pi a/ P_\mathrm{orb}$. At this separation, the ideal two-body escape speed is $V_\mathrm{esc}$ = $\sqrt{2}V_\mathrm{orb}\approx1.48\pm0.17$~km~s$^{-1}$, neglecting the Galactic tidal field; a relative velocity $V_\mathrm{3D}$ exceeding $V_\mathrm{esc}$ would imply unbound motion for an isolated two-body system. Given the current uncertainties, the central value of $V_\mathrm{3D}$ exceeds $V_\mathrm{esc}$, although the two values remain comparable within the large uncertainty of $V_\mathrm{3D}$. Together with previous studies of this pair, this points toward a highly likely unbound configuration. We calculate the Roche radius ($R_\mathrm{R}$) and Galactic tidal radius ($R_\mathrm{t}$) using the following equations:
\begin{align}
    R_\mathrm{R} &= a(0.38+0.2\log \frac{M_1}{M_2})^{\frac{1}{2}} \\
    R_\mathrm{t} &= (\frac{M_\mathrm{c}}{2M_\mathrm{Gal}})^{\frac{1}{3}}\times R_\mathrm{G} \\
    M_\mathrm{Gal} &= 2 \times 10^8 M_{\odot}(\frac{R_\mathrm{G}}{30\mathrm{pc}})^{1.2}
    \label{eq:discussion}
\end{align}
where $a$ is also the 3D separation between the clusters, $M_1$ and $M_2$ are their respective cluster masses, $R_\mathrm{G}$ is the Galactocentric radius of the cluster, and $M_\mathrm{Gal}$ is the enclosed Galactic mass. 

The derived Galactic tidal radii are $R_\mathrm{t}\approx$~23.1~pc and 19.8~pc for NGC~869 and NGC~884, respectively, which is comparable to the mutual Roche radius $R_\mathrm{R}$ = 22.33$\pm$5.17~pc, indicating that both Galactic and mutual tidal fields influence the distribution of loosely bound outer stars. Collectively, these estimates support a scenario where tidal perturbations preferentially remove stars from diffuse outer region while leaving dense cores largely intact. \citet{Zhong2019} reported debris-like stellar groups around the binary system, consistent with tidal stripping and dynamical ejection as a plausible channel.

Nevertheless, this tidal analysis leads to an apparent discrepancy with observations, as we predict larger relative tidal influence and hence more efficient stripping for NGC~884, yet NGC~869 instead exhibits a compact core together with surprisingly diffuse outer regions. This mismatch suggests that external tidal effects alone cannot fully account for the observed morphological dichotomy, motivating us to consider intrinsic differences in initial structure and early dynamical evolution between the two coeval clusters.

\subsubsection{Initial density and relaxation: a tentative link}

The discrepancy above naturally points to a scenario where initial structural differences, rather than external tides or age, govern how these binary clusters respond to subsequent perturbations. A simple physical origin is provided by the relationship between core density and relaxation, as denser cores have shorter two-body relaxation times and therefore relax more rapidly \citep{Zhou2025}.

Given that NGC~869 is several times denser than NGC~884 ($r_\mathrm{c} \approx$ 0.83~pc and 4.43~pc), NGC~869 is expected to have experienced more efficient early relaxation. This rapid relaxation would redistribute its initial angular momentum into random motions. This aligns with our earlier scenario, with the primordial features in NGC~884 reflecting a less relaxed system and the anisotropy in NGC~869 indicating more complete relaxation. Its outer negative $\beta$, as noted previously, may instead stem from tidal effects.

Furthermore, the higher binary fraction in NGC~869, despite observational uncertainties, likely reflects its initial conditions. Although dynamical processing disrupts soft binaries, a larger initial population increases the stellar interaction frequency, which can accelerate mass segregation. Combined with its denser core, this process may drive massive stars inward and leave the outer regions deficient in massive stars. As a result, the outer regions naturally exhibit a more extended and less dense spatial distribution. Such an initial population, combined with primordial mass segregation or early dynamical processes, provides a plausible internal mechanism for the observed morphology of NGC~869.

\section{Summary and conclusions}\label{sec:conclusions}

This work presents the iconic double cluster $h$ and $\chi$~Persei, demonstrating that the two overlapping clusters with a shared origin but divergent evolutionary behavior. By applying the \texttt{HDBSCAN} clustering algorithm to \textit{Gaia}~DR3 astrometry without imposing spatial boundaries between the two components, we have obtained improved membership catalog with an estimated contamination fraction of $\le10\%$ and a recovery fraction of $\sim$60\%--85\% of previously established members for $G\le16$, and identified a substantial population of member stars shared between the two clusters. Combined with kinematic diagnostics using \textit{LAMOST} and \textit{APOGEE} radial velocities, our analysis reveals divergent dynamical evolution for this near-coeval pair formed from the same parent molecular cloud. This divergent is possibly shaped by their internal density structure and tidal perturbations. The principal conclusions are as follows:

\begin{enumerate}

\item We identified 333 common members in the overlap region between NGC~869 and NGC~884. These stars are kinematically indistinguishable from the members of both clusters, indicating a projected spatially overlapping stellar population between the two systems. This finding motivates a more careful treatment of member assignment in binary cluster systems and further studies of mass and angular momentum distributions.

\item Both clusters are coeval within uncertainties (ages of $14\pm1$ and $12\pm1$~Myr) and share approximately solar metallicity ([Fe/H] $\approx -0.07$), supporting formation within the same giant molecular cloud complex. Despite this shared origin, their structural and kinematic properties have diverged significantly.

\item The more massive and centrally concentrated cluster, NGC~869, is the best described by a two-component density model, with a tidal radius that is poorly constrained ($r_\mathrm{t} \approx 18.85^{+7.60}_{-7.24}$~pc). In contrast, NGC~884 is well fitted by a single-\texttt{King} model and yields a tightly constrained tidal boundary ($r_\mathrm{t} \approx 9.47\pm1.63$~pc). The structural dichotomy indicates that NGC~869 possesses a more extended and diffuse outer region, leading to a poorly defined tidal boundary, whereas the more compact structure of NGC~884 maintains a sharper outer edge.

\item The two clusters exhibit contrasting kinematic patterns. NGC~869 shows a marginal tangential velocity gradient ($k_T = -0.018\pm0.006$~km~s$^{-1}$~pc$^{-1}$), a smooth quadrupolar azimuthal anisotropy, no radial velocity gradient but a radially dominated anisotropy in the outer radial range. NGC~884, conversely, shows a tangential velocity gradient ($k_T = -0.032\pm0.015$~km~s$^{-1}$~pc$^{-1}$), negligible radial expansion, and outer tangential anisotropy. Statistically, none of these individual gradients are significant ($p$ > 0.05), and NGC~884 shows no azimuthal structure, only the quadrupolar anisotropy for NGC~869 is significant with $p$ < 0.001.

\item Both clusters exhibit moderate mass segregation and similar binary fractions, consistent with their young dynamical age ($\sim$13~Myr). Neither cluster has reached full energy equipartition, suggesting that the observed kinematic divergence likely arises from the interplay of initial conditions rather than by different evolutionary stages.

\end{enumerate}

Looking ahead, higher-precision astrometry from \textit{Gaia}~DR4 and deeper spectroscopic follow-up will enable more detailed 3D kinematic mapping of both clusters. Dedicated \texttt{N-body} simulations that incorporate the mutual tidal interaction between the two clusters will be essential to constrain the initial orbital configuration and predict the long-term fate of this prototypical binary cluster system.

\section{Data availability}

The member lists of our object are available at the CDS via \url{http://cdsarc.cds.unistra.fr/viz-bin/cat/J/AA/000/A000}.

\begin{acknowledgements}
      We would like to thank an anonymous referee who provided the important advice to help us to improve significantly the quality of this paper. This work is supported by the National Natural Science Foundation of China (NSFC) under grant 12303037, the Natural Science Foundation of Sichuan Province (No.2025ZNSFSC0879), and the Fundamental Research Funds of China West Normal University (CWNU, No.23KE024). We would like to thank Charles Jose Bonatto for providing us with the \texttt{fitCMD} code. Yangping Luo acknowledges the support from the National Natural Science Foundation of China (NSFC) under grant 12573035. This work presents results from the European Space Agency (ESA) space mission \textit{Gaia}. \textit{Gaia} data are being processed by the \textit{Gaia} Data Processing and Analysis Consortium (\texttt{DPAC}). Funding for the \texttt{DPAC} is provided by national institutions, in particular the institutions participating in the \textit{Gaia} MultiLateral Agreement (\texttt{MLA}). The \textit{Gaia} mission website is \url{https://www.cosmos.esa.int/gaia}. The \textit{Gaia} archive website is \url{https://archives.esac.esa.int/gaia}. Funding for the Sloan Digital Sky Survey IV has been provided by the Alfred P. Sloan Foundation, the U.S. Department of Energy Office of Science, and the Participating Institutions. \textit{SDSS}-IV acknowledges support and resources from the Center for High Performance Computing at the University of Utah. The \textit{SDSS} website is \url{www.sdss.org}. This work made use of the data from \textit{LAMOST} (Large Sky Area Multi-Object Fiber Spectroscopic Telescope, also known as the Guoshoujing Telescope) (\url{https://cstr.cn/31118.02.LAMOST}). \textit{LAMOST} is a Chinese national mega-science facility, operated by National Astronomical Observatories, Chinese Academy of Sciences. This work also makes use of data products from the Wide-field Infrared Survey Explorer, which is a joint project of the University of California, Los Angeles, and the Jet Propulsion Laboratory/California Institute of Technology, and \textit{NEOWISE}, which is a project of the Jet Propulsion Laboratory/California Institute of Technology. \textit{WISE} and \textit{NEOWISE} are funded by the National Aeronautics and Space Administration. The preparation of this work has made extensive use of \texttt{Topcat} \citep{Taylor+2005}, of \texttt{Astropy.Skycoord} package \citep{Astropy+2013, Astropy+2018}, of the \texttt{Simbad} and \texttt{VizieR} databases at \texttt{CDS}, Strasbourg, France, and of \texttt{NASA}'s Astrophysics Data System Bibliographic Services.
\end{acknowledgements}

\bibliographystyle{aa}
\bibliography{references}

\appendix

\section{Supplementary Materials}\label{sec: supplyment}

\begin{figure}[htbp]
    \centering
    \includegraphics[angle=0,width=86mm]{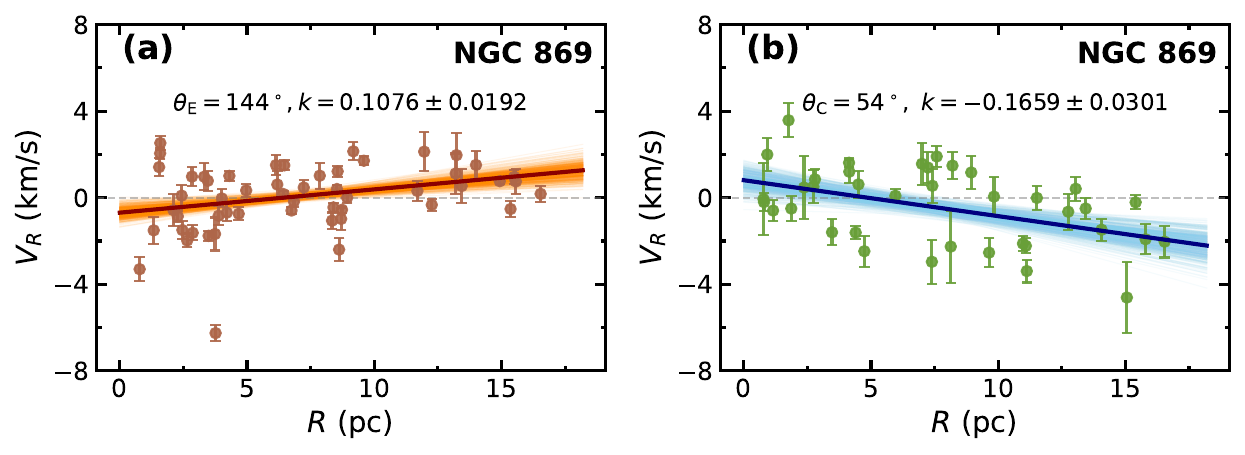}
    \includegraphics[angle=0,width=86mm]{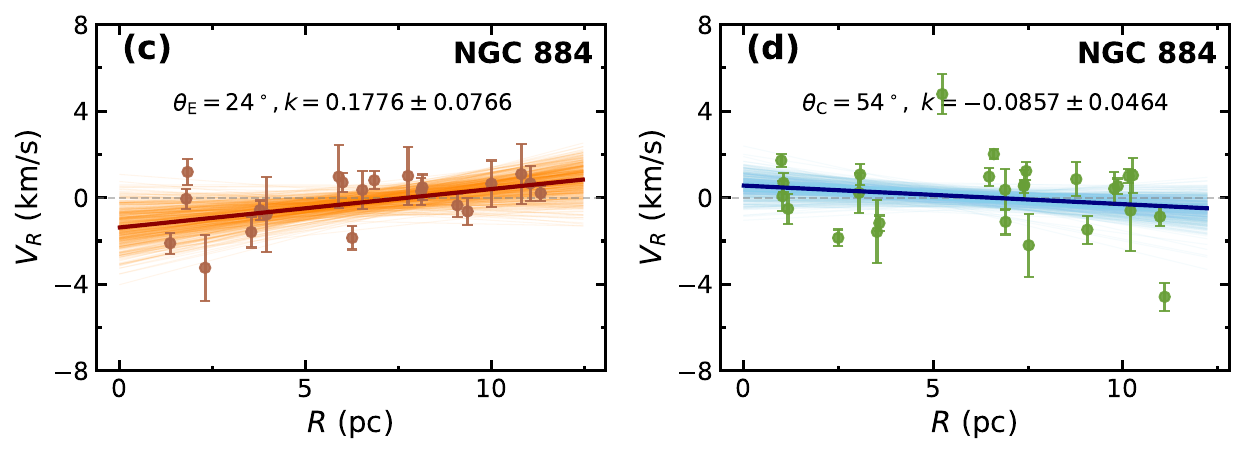}
    \caption{Radial velocity as a function of radius for the maximum expansion (left) and contraction (right) direction of NGC~869 and NGC~884. The brown and green dots with error bars represent the median $V_R$ in each bin, with uncertainties estimated as the MAD. The thin orange and blue lines show the results of 500 times \texttt{MCMC} linear fits with the thick red and dark blue lines corresponding to those fits with median slopes.}
    \label{fig:Appendix-lslope}
\end{figure}

\begin{figure}[htbp]
    \centering
    \includegraphics[angle=0,width=44mm]{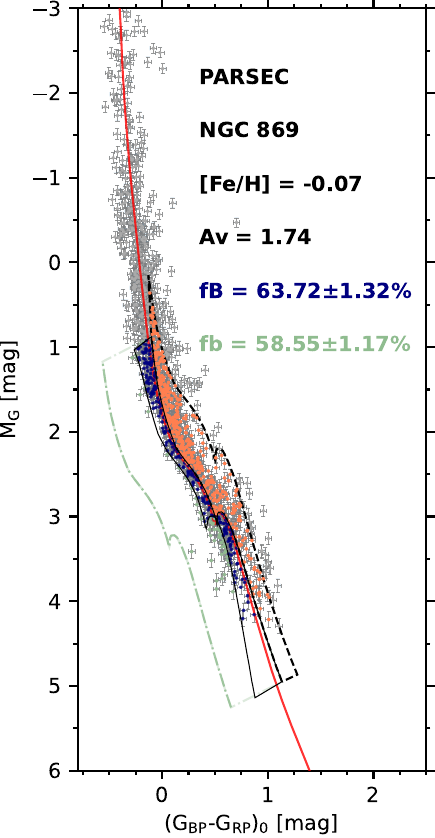}
    \includegraphics[angle=0,width=44mm]{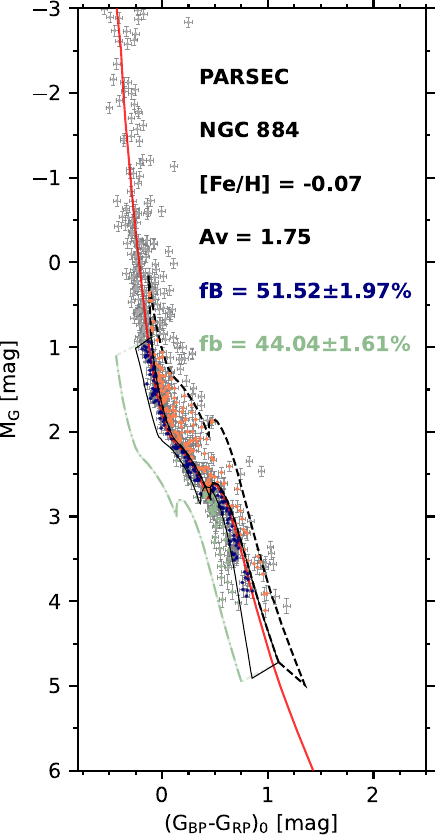}
    \caption{CMDs of NGC~869 and NGC~884 constrained with \texttt{PARSEC} isochrones for binary fraction measurement. Binary fraction are calculated using the approach of \citet{Pang2023}, with modified parameter ranges applied here. The red solid lines represent the best-fitting isochrones. Black dashed and solid regions indicate the selection boundaries for binary and single stars, respectively. Coral and blue points correspond to binary and single stars classified by the \texttt{Pang} method, and green dashed regions together with green points display the modified single-star area and single star sample.}
    \label{fig:Appendix-binary}
\end{figure}

\begin{figure}[htbp]
    \centering
    \includegraphics[angle=0,width=60mm]{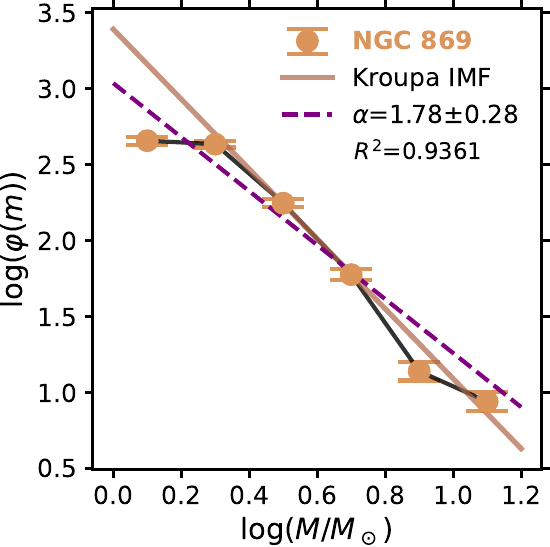}
    \includegraphics[angle=0,width=60mm]{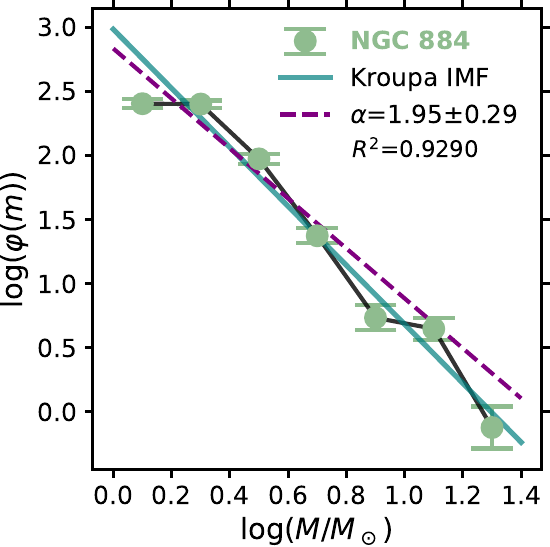}
    \caption{The mass function diagrams of NGC~869 (top) and NGC~884 (bottom). Orange and green dots with error bars show the observed mass distribution in each bin with solid lines corresponding to the standard \texttt{Kroupa} IMF. Purple dashed lines are the fitted power-law MF slopes, with fitting parameters labeled inside each panel.}
    \label{fig:Appendix-IMF}
\end{figure}

\begin{figure}[htbp]
    \centering
    \includegraphics[angle=0,width=80mm]{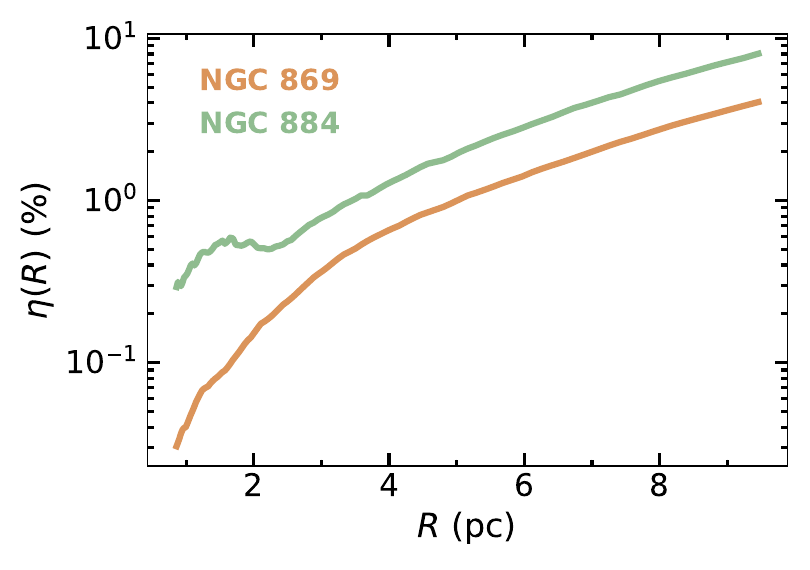}
    \caption{Radial profiles of the tidal influence parameter $\eta$ for NGC~869 and NGC~884. The brown and green lines denote the $\eta$ values of NGC~869 and NGC~884, respectively.}
    \label{fig:Appendix-eta}
\end{figure}

\begin{table*}[ht!]
\centering
\caption{Overall parameters of NGC~869 and NGC~884 OCs.}\label{table:literature}
    \begin{tabular}{lccccccc}
\toprule
Cluster & Age & logAge & $E\mathrm{(B-V)}$ & $A_\mathrm{v}$ & [Fe/H] & Z & Reference\\
  & (Myr) & (yr) & (mag) & (mag) & (dex) & (dex) & - \\
\midrule
NGC~869 & $12.59^{+3.26}_{-2.59}$ &$7.1\pm 0.1$ & $0.54\pm 0.02$ & - & -&  & (1)\\
 & $12.8\pm 1.0$ & $7.107^{+0.033}_{-0.035}$ &  $0.56\pm0.01$ & - & - & - & (2)\\
 & $13.5\pm 1.5$ & $7.13^{+0.046}_{-0.051}$ & $0.55 \pm 0.10$ & - & -& - & (3)\\
 & 12& 7.079 & -&-& $-0.3$ &-&(4)\\
 & 19.05 & 7.28 & 0.521 & -& $-0.3$ & -& (5)\\
 & 13.8 & 7.14& - & $1.49^{+0.15}_{-0.14}$ &-& - & (6)\\
 & 11.72 & 7.069 & 0.575 & -& $-0.254\pm0.182$ & -& (7)\\
 & 15.14 &7.18 & -& 1.69 & -& -& (8)\\
 &$12.88^{+1.28}_{-1.15}$ &$7.11\pm0.041$ & -& $1.749 \pm 0.037$ & $-0.10\pm0.076$ &-& (9) \\
 & -& -&- & -&$-0.074\pm0.090$ & -&(11)-ANN\\
 & -& -& -& -& $-0.040\pm0.082$ & -&(11)-MCMC\\
 &$18.2^{+10.70}_{-5.58}$ &$7.26^{+0.201}_{-0.159}$ & -& $1.577^{+0.183}_{-0.171}$ & -&-&(12)\\
 & $15.14^{+1.84}_{-1.65}$ & $7.18^{+0.05}_{-0.05}$ & -& $1.77^{+0.05}_{-0.04}$ & $0.08^{+0.14}_{-0.14}$ &-&(13)\\
 & $16.633^{+0.114}_{-0.113}$ & $7.221^{+0.003}_{-0.003}$ & -& $1.676^{+0.002}_{-0.002}$ & $0.0515^{+0.003}_{-0.003}$ & -& (14)\\
 & 18.2 & 7.26 & -& -&$-0.14\pm0.06$ & -& (15)\\
 &$20.42^{+9.78}_{-10.65}$ &$7.31^{+0.17}_{-0.32}$ & $0.516^{+0.17}_{-0.24}$ & - & $-0.24\pm0.12$ &$0.0089^{+0.0029}_{-0.0128}$& (16)-MCMC\\
 &$19.95^{+4.60}_{-3.73}$ &$7.30\pm 0.09$ & $0.484\pm0.032$ & $1.50\pm0.10$ & $-0.25\pm0.03$ & $0.0088\pm0.0009$ & (16)-SED\\
 & $14\pm1$ &$7.146^{+0.030}_{-0.032}$& $0.56^{+0.03}_{-0.02}$ & $1.74^{+0.10}_{-0.06}$ & $-0.07^{+0.07}_{-0.02}$ &$0.013^{+0.0020}_{-0.0005}$& This work \\
 \midrule
NGC~884  &$12.59^{+3.26}_{-2.59}$& $7.1\pm 0.1$ & $0.54\pm 0.02$ & - & -&- & (1)\\
 & $12.9\pm1.0$ &$7.111^{+0.035}_{-0.032}$ & $0.56\pm0.01$ & - & -&- & (2)\\
 & $14 \pm 1$ & $7.146^{+0.030}_{-0.032}$ &  $0.52\pm0.10$ & - &- & - & (3)\\
 & 13 & 7.114 & -& -& $-0.3$ & -& (4)\\
 & 15.85 & 7.2 & 0.56 & -& $-0.3$ & -& (5)\\
 & 13.8 & 7.14 & - & $1.60^{+0.18}_{-0.11}$ &-& - & (6)\\
 & 15.85 & 7.20 & 0.56 & -& $-0.187\pm0.069$ & -& (7)\\
 & 17.78 & 7.25 & -& 1.72 & -& -& (8)\\
 &$15.38^{+1.88}_{-1.67}$ & $7.187\pm0.05$& -& $1.709\pm0.019$ & $-0.079\pm0.092$ &-&(9)\\
 & -& -& -& -&$-0.238\pm0.127$& -&(10)\\
 & -& -& -& -&$-0.169\pm0.062$& -&(11)-ANN\\
 & -& -& -& -&$-0.146\pm0.063$ & -&(11)-MCMC\\
 &$18.08^{+10.64}_{-5.92}$ &$7.257^{+0.201}_{-0.173}$ &-&$1.579^{+0.210}_{-0.154}$ & -&-&(12)\\
 &$15.49^{+1.89}_{-2.00}$ &$7.19^{+0.05}_{-0.06}$ & -& $1.61^{+0.05}_{-0.05}$ & $0.15^{+0.11}_{-0.16}$ & -&(13)\\
 &$19.95^{+6.96}_{-9.72}$ & $7.30^{+0.13}_{-0.29}$ & $0.516^{+0.22}_{-0.33}$ & - & $-0.25\pm0.12$ & $0.0088^{+0.0031}_{-0.0111}$ & (16)-MCMC \\
 &$19.95^{+4.60}_{-3.73}$ & $7.30\pm0.09$ & $0.481\pm0.032$ & $1.49\pm 0.10$ & $-0.25\pm0.03$ & $0.0088\pm0.0009$ & (16)-SED\\
 & $12\pm 1$ &$7.079^{+0.035}_{-0.038}$ & $0.56^{+0.07}_{-0.02}$ & $1.75^{+0.20}_{-0.06}$ & $-0.07^{+0.03}_{-0.03}$ & $0.013^{+0.0010}_{-0.0010}$ & This work\\
\bottomrule
    \end{tabular}
    \tablefoot{
    (1) \citet{Keller2001}; (2) \citet{Slesnick2002}; (3) \citet{Currie2010}; (4) \citet{Gozha2012}; (5) \citet{Kharchenko+2013}; (6) \citet{Li2019}; (7) \citet{Zhong2020}; (8) \citet{Cantat2020}; (9) \citet{Dias2021}; (10) \citet{Fu2022}; (11) \citet{Zhang2024}; (12) \citet{Hunt2024}; (13) \citet{Cavallo2024}; (14) \citet{Li2025}; (15) \citet{Yang2025}; (16) \citet{Tasdemir2026}. Where necessary, literature values have been converted between $\log t$ and Myr. 
    }
    
\end{table*}

\begin{table*}[ht!]
    \centering
    \caption{Parameters of NGC~869 and NGC~884 of this work.}
    \label{table:parameters}
    \begin{tabular}{lcccc}
    \toprule
    Parameters & Units & Description & NGC 869 & NGC 884 \\
    \midrule
    $\alpha_{0}$ & degree & Right ascension & $34.75\pm 0.17$ & $35.56 \pm 0.12$ \\
    $\delta_{0}$ & degree & Declination & $57.14 \pm 0.08$ & $57.16 \pm 0.07$ \\
    $l_{0}$ & degree & Galactic longitude & $134.64\pm0.10$ & $135.04\pm0.07$ \\
    $b_{0}$ & degree & Galactic latitude & $-3.73\pm0.08$ & $-3.56\pm0.08$ \\
    $d$ & pc & The reciprocal of the median parallax & $2372\pm5.8$ & $2400\pm7.9$ \\
    $\mu_{\alpha*, 0}$ & mas yr$^{-1}$ & Proper motion in right ascension & $-0.67 \pm 0.07$ & $-0.57 \pm 0.07$ \\
    $\mu_{\delta, 0}$ & mas yr$^{-1}$ & Proper motion in declination & $-1.16 \pm 0.06$ & $-1.12 \pm 0.07$\\ 
    $\varpi_{0}$ & mas & Parallax & $0.4216 \pm 0.0010$ & $0.4166 \pm 0.0014$ \\
    $\rm RV_0$ & km s$^{-1}$ & Radial velocity & $-41.04^{+0.81}_{-0.79}$ & $-42.69^{+1.54}_{-1.58}$ \\
    $R_{50}$ & pc & half-number radius & 6.87 & 5.42 \\
    $r_\mathrm{c}$ & pc & core radius derived from \texttt{King} model fitting &$0.83^{+0.31}_{-0.22}$ & $ 4.43\pm1.25$ \\
    $r_\mathrm{t}$ & pc & tidal radius derived from \texttt{King} model fitting & $18.85^{+7.60}_{-7.24}$ & $9.47\pm1.63$ \\
    $f_\mathrm{B}$ & - & binary fraction derived from \texttt{Pang} method & 63.72\% $\pm$ 1.32\% & 51.52\% $\pm$ 1.97\% \\
    $f_\mathrm{b}$ & - & alternative binary fraction & 58.55\% $\pm$ 1.17\% & 44.04\% $\pm$ 1.61\% \\
    $M_{1,2}$ & $\rm M_{\odot}$ & total mass of each cluster & 5420.7$\pm$18.4 & 3377.7$\pm$15.3 \\ 
    $a $ & pc & 3D physical separation between the clusters & \multicolumn{2}{c}{34.39$\pm$7.96} \\
    \bottomrule
    \end{tabular}
    \tablefoot{Unless stated otherwise, the astrometric parameters ($\alpha_{0}$, $\delta_{0}$, $l_{0}$, $b_{0}$, $\mu_{\alpha*,0}$, $\mu_{\delta,0}$, $\varpi_{0}$) are the medians of the corresponding member-star distributions, with the median absolute deviation (MAD) quoted as the uncertainty. The cluster distance $\rm d$ was derived through 1000 \texttt{Monte~Carlo} iterations, in each of which the parallax of every member star was drawn from a \texttt{Gaussian} distribution centered on its measured value with a dispersion equal to its measurement uncertainty; inverting the median of the resulting parallax distribution yielded one distance estimate. The tabulated $d$ and its uncertainty are the median and MAD, respectively, of these 1000 estimates, meaning that $d$ is defined as the reciprocal of the median sampled parallax rather than the median of the individual reciprocal parallaxes. Individual stellar masses were derived by linearly interpolating each star's best-fit absolute G-band magnitude onto \texttt{PARSEC} isochrones, with no formal uncertainties assigned. The total stellar mass ($M_{1,2}$) was estimated by extrapolating the mass function, summing the contamination-corrected mass contribution from observed members with that from missing low-mass stars ($<1.0\, M_{\odot}$), whose population was extrapolated down to $0.08\,M_{\odot}$ using the fitted high-mass MF slope. The uncertainty in $M_{1,2}$ was estimated using a \texttt{Monte~Carlo} approach with the MF slope held fixed, so that the quoted error reflects the uncertainty in the lower mass limit. The 3D separation between NGC~869 and NGC~884 was calculated by transforming their equatorial coordinates (\texttt{R.A.}, \texttt{Dec.}) and heliocentric distances into \texttt{Cartesian} $\rm X$, $\rm Y$, and $\rm Z$ positions and then evaluating the \texttt{Euclidean} distance, with uncertainties propagated through \texttt{Monte Carlo} sampling of the distance errors.}
\end{table*}

\clearpage

\section{Field-star contamination}
\label{sec:contamination_estimate}

We perform a heuristic, order-of-magnitude estimate of field-star contamination, intended to provide a conservative upper-limit estimate rather than a formal probabilistic measurement. We first construct a rectangular selection window in astrometric space using the medians and standard deviations of the parallax ($\rm \varpi$) and proper-motion ($\mu_\alpha^{*}$ and $\mu_\delta$) distributions of the candidate members:
\begin{align}
    |\varpi-\varpi_{\mathrm{med}}|
        &< n_{\sigma}\,\sigma_{\varpi},\\
    |\mu_{\alpha}^{*}-\mu_{\alpha,\mathrm{med}}^{*}|
        &< n_{\sigma}\,\sigma_{\mu_{\alpha}^{*}},\\
    |\mu_{\delta}-\mu_{\delta,\mathrm{med}}|
        &< n_{\sigma}\,\sigma_{\mu_{\delta}}.
\end{align}
A source must satisfy all three inequalities to pass the astrometric selection, with $n_{\sigma}=3$ adopted for our fiducial calculation.

Using the full \textit{Gaia} source catalog covering the cluster fields, we separate sources according to their projected distance $r$ from the cluster center into an inner region ($r<30~\mathrm{pc}$) and a background annulus ($r_{\mathrm{field,min}}<r<r_{\mathrm{field,max}}$). Within this annulus, we count the sources satisfying the astrometric window, $N_{\mathrm{outer,win}}$, and derive their surface density as
\begin{equation}
    \Sigma_{\mathrm{win}}
        = \frac{N_{\mathrm{outer,win}}}{\Omega_{\mathrm{outer}}},
\end{equation}
where $\Omega_{\mathrm{outer}}$ is the solid angle subtended by the background annulus.

The expected number of field stars within the inner region that pass the same astrometric selection is then
\begin{equation}
    N_{\mathrm{field,exp}}
        = \Sigma_{\mathrm{win}}\,\Omega_{\mathrm{inner}},
\end{equation}
where $\Omega_{\mathrm{inner}}$ is the solid angle subtended by the inner region. We define the corresponding contamination fraction as
\begin{equation}
    f_{\mathrm{c}}
        = \frac{N_{\mathrm{field,exp}}}{N_{\mathrm{inner,win}}},
\end{equation}
where $N_{\mathrm{inner,win}}$ is the total number of sources within $r<30\,\mathrm{pc}$ that satisfy the astrometric window.

For the fiducial calculation, we adopt $n_{\sigma}=3.0$, an inner region with $r<30\,\mathrm{pc}$, and a background annulus with $100<r<130\,\mathrm{pc}$, obtaining contamination estimates of $10.03\%$ for NGC~869 and $9.00\%$ for NGC~884. Because this
calculation applies only the astrometric selection, omitting both the
CMD cut and the membership-probability requirement ($p_\mathrm{mem}\geq0.8$) used
to construct the final catalog, we interpret these values as conservative upper-limit estimates; the additional selections are expected to suppress interlopers further.

Varying the inner boundary of the background annulus over $r_{\mathrm{field,min}}=50$, $75$, and $100\,\mathrm{pc}$ yields contamination upper-limit estimates of approximately $9\%$--$13\%$ for both clusters, as shown in Table~\ref{tab:contam_sens}, indicating a moderate sensitivity to the adopted background region.

Two main limitations affect this estimate. First, we assume that the field-star surface density measured in the outer annulus is representative of the background within the inner cluster region, such that spatial variations in the Galactic field density introduce a systematic uncertainty. Second, the astrometric window is derived from
the candidate member sample itself, which may contain a small fraction of field-star interlopers.

\begin{table}[h]
\centering
\caption{Estimated field-star contamination fractions for different
inner radii of the background annulus, calculated with
$n_{\sigma}=3.0$.}
\label{tab:contam_sens}
\begin{tabular}{lcc}
\hline
$r_{\mathrm{field,min}}$ (pc) & NGC~869 (\%) & NGC~884 (\%) \\
\hline
50              & 12.90 & 11.83 \\
75              & 11.42 &  9.90 \\
100 (fiducial)  & 10.03 &  9.00 \\
\hline
\end{tabular}
\end{table}

\clearpage
\section{Robustness Tests}
\label{appendix: robustness}

\subsection{Recovery fraction validation}\label{appendix: Recovery fraction}

\begin{figure}[ht]
    \centering
    \includegraphics[angle=0, width=86mm]{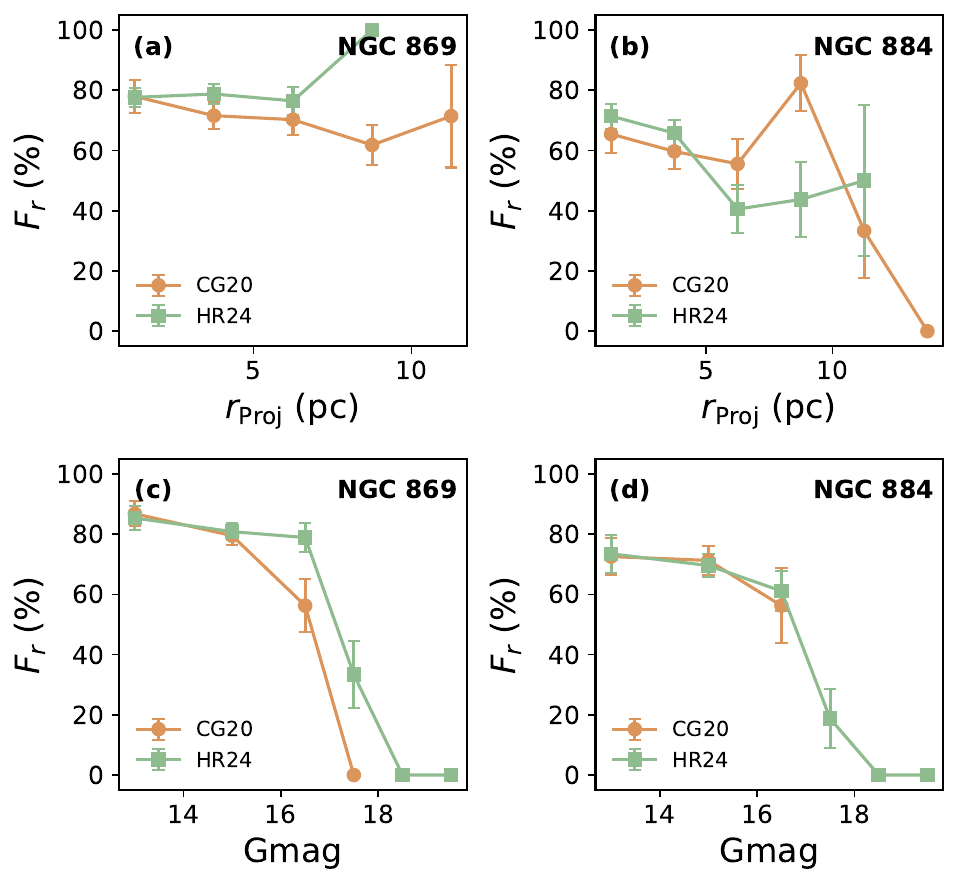}
    \caption{Recovery fraction of the CG20 (orange dots) and HR24 (green squares) member catalogs as a function of projected radius (top row) and \textit{Gaia} $G$ magnitude (bottom row), for NGC~869 (left column) and NGC~884 (right column).}
    \label{fig:recovery rate}
\end{figure}

To assess the completeness and reliability of our member catalog, we cross-matched our selected members with CG20 and HR24 via \texttt{source\_id}. We computed the projected radius of each literature star from its angular separation to the cluster center. These literature stars cross-matched with large area \textit{Gaia} data to obtain their corresponding $G$ mag. We binned these stars by radius (0-15~pc) and $G$ magnitude (12-20~mag). In each bin, the recovery fraction ($F_{r}$) is defined as the ratio of the matched stars to the total number of literature stars, as shown in Fig.~\ref{fig:recovery rate}, with its error bars corresponding to binomial standard errors.

\subsection{Null-Hypothesis test on common stars}\label{appendix: common stars}

To assess the physical nature of the common population, we performed a \texttt{Monte Carlo} (2000 iterations) resampling under the null hypothesis that no stars are physically associated with both clusters.

Our data pipeline strictly excluded these 333 common members of both cluster fields to ensure a clean field star sample. We then reproduced our pipeline in the Sect.~\ref{sec:data}, running \texttt{HDBSCAN} and calculating membership independently for each cluster field over 2000 iterations. A star is counted as a common candidate only if it reaches $p_\mathrm{mem}\ge0.8$ in both fields.

\begin{figure}[ht]
    \centering
    \includegraphics[angle=0, width=76mm]{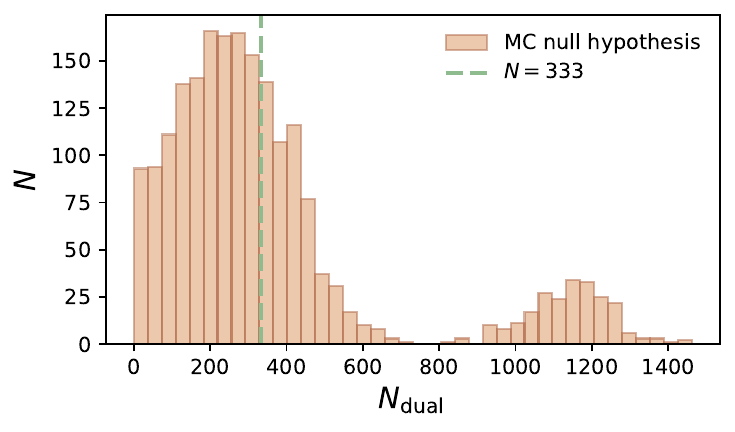}
    \caption{Distribution of spurious common candidates from 2000 MC null-hypothesis iterations. Green dash vertical line marks the observed value. The histogram shows the count of \texttt{MCMC} iterations.}
    \label{fig: null_hist}
\end{figure}

The test yielded a mean $N_\mathrm{dual}$ = 357.4 with a 95\% interval of [0.0, 1225.05], as displayed in Fig.~\ref{fig: null_hist}. Since the observed 333 stars fell well within the null distribution, there is no statistically significant excess to prove a physically shared stellar envelope.

\subsection{Single King model and two component model}\label{appendix: TC and SK}

We here detail the model assumptions and the treatment of common members used in Sect.~\ref{sec:structure}. 

SK and TC denote the four-parameter single-King model and the seven-parameter two-component model, respectively, both of which are fitted for each cluster in every case. 

All tests are demonstrated in Table~\ref{table:tidal_radius}. Origin adopts the weighting scheme $(p_{\mathrm{mem}},p_{\mathrm{spa}})=(0.7,0.3)$. Cases A--C test different strategies for handling common members, where Case A excludes them, while Case B assigns them using weighted probabilities, and Case C assigns them according to their spatial locations. Cases D1 and D2 instead examine alternative weighting schemes, adopting $(p_{\mathrm{mem}},p_{\mathrm{spa}})=(0.5,0.5)$ and $(0.3,0.7)$, respectively. The non-integer values in Case B reflect probability-weighted stellar contributions.

AIC and BIC denote the information criteria, with lower values indicating a better balance between goodness of fit and model complexity. For each cluster and case, the information-criterion differences are defined as $\Delta\mathrm{AIC}=\mathrm{AIC}_{\mathrm{TC}} -\mathrm{AIC}_{\mathrm{SK}}$ and $\Delta\mathrm{BIC}=\mathrm{BIC}_{\mathrm{TC}} -\mathrm{BIC}_{\mathrm{SK}}$; negative values therefore favor TC, whereas positive values favor SK. As an approximate guide, $|\Delta\mathrm{AIC}|\lesssim2$ suggests that the two models are broadly comparable, while differences $\gtrsim4$ and $\gtrsim10$ provide moderate and strong evidence, respectively, in favor of the model with the lower AIC. 

\begin{table*}[ht!]
\centering
\caption{Robustness of radial‑profile fit parameters against input assumptions.}\label{table:tidal_radius}
\begin{tabular}{l c c c c c c c c c c c}
\toprule
case & cluster & model & $r_\mathrm{{max}}$ & bins & $N_\mathrm{{star}}$ & $r_\mathrm{c}$ & $r_\mathrm{t}$ & AIC & $\Delta \mathrm{AIC}$ & BIC & $\Delta \mathrm{BIC}$\\ 
\midrule
Origin & NGC~869 & SK & 93\% & 22 & 1166 & $2.69\pm0.53$ & $29.99\pm29.21$ & 22.98 & \multirow{2}{*}{$-14.52$} & 27.16 & \multirow{2}{*}{$-11.39$} \\
Origin & NGC~869 & TC & 93\% & 22 & 1166 & $0.83^{+0.31}_{-0.22}$ & $18.85^{+7.60}_{-7.24}$ & 8.46 &  & 15.77 & \\
Origin & NGC~884 & SK & 93\% & 22 & 627 & $4.43\pm1.25$ & $9.47\pm1.63$ & 17.31 & \multirow{2}{*}{+5.42} & 21.49 & \multirow{2}{*}{+8.55}\\
Origin & NGC~884 & TC & 93\% & 22 & 627 & $3.02^{+0.32}_{-0.41}$ & $17.24^{+7.96}_{-5.79}$ & 22.72 & & 30.04 & \\
Case\_A & NGC~869 & SK & 93\% & 22 & 995 & $4.02\pm0.57$ & $13.39\pm1.62$ & 16.77 & \multirow{2}{*}{+6.71} & 20.95 & \multirow{2}{*}{+9.85} \\
Case\_A & NGC~869 & TC & 93\% & 22 & 995 & $3.20^{+0.22}_{-0.30}$ & $18.65^{+6.03}_{-3.30}$ & 23.48 & & 30.79 & \\
Case\_A & NGC~884 & SK & 93\% & 22 & 465 & $15.00\pm33.99$ & $6.71\pm0.82$ & 25.33 & \multirow{2}{*}{$-7.29$} & 29.51 & \multirow{2}{*}{$-4.15$}\\
Case\_A & NGC~884 & TC & 93\% & 22 & 465 & $2.91^{+0.42}_{-0.87}$ & $19.24^{+7.04}_{-6.74}$ & 18.05 & & 25.36 & \\
Case\_B & NGC~869 & SK & 93\% & 22 & 1301 & $3.72\pm0.55$ & $13.37\pm1.77$ & 15.56 & \multirow{2}{*}{+4.95} & 19.73 & \multirow{2}{*}{+8.08}\\
Case\_B & NGC~869 & TC & 93\% & 22 & 1301 & $3.10^{+0.28}_{-0.46}$ & $15.86^{+5.60}_{-2.85}$ & 20.51 & & 27.82 & \\
Case\_B & NGC~884 & SK & 93\% & 22 & 768 & $6.67\pm2.95$ & $22.43\pm31.80$ & 10.39 & \multirow{2}{*}{+30.93} & 14.56 & \multirow{2}{*}{+34.07} \\
Case\_B & NGC~884 & TC & 93\% & 22 & 768 & $3.45^{+0.04}_{-0.08}$ & $27.72^{+1.65}_{-2.88}$ & 41.32 &  & 48.63 &  \\
Case\_C & NGC~869 & SK & 93\% & 22 & 1072 & $2.92\pm0.58$ & $30.00\pm31.68$ & 16.39 & \multirow{2}{*}{-3.00} & 20.57 & \multirow{2}{*}{+0.13}\\
Case\_C & NGC~869 & TC & 93\% & 22 & 1072 & $2.72^{+0.57}_{-1.44}$ & $21.67^{+5.68}_{-6.66}$ & 13.39 & & 20.70 & \\
Case\_C & NGC~884 & SK & 93\% & 22 & 721 & $3.19\pm0.89$ & $13.56\pm7.23$ & 15.99 & \multirow{2}{*}{+3.65} & 20.16 & \multirow{2}{*}{+6.79} \\
Case\_C & NGC~884 & TC & 93\% & 22 & 721 & $2.85^{+0.41}_{-0.49}$ & $19.24^{+7.23}_{-6.15}$ & 19.64 &  & 26.95 &  \\
Case\_D1 & NGC~869 & SK & 93\% & 22 & 1160 & $2.80\pm0.57$ & $30\pm30.31$ & 26.57 & \multirow{2}{*}{$-19.10$} & 30.75 & \multirow{2}{*}{$-15.97$}\\
Case\_D1 & NGC~869 & TC & 93\% & 22 & 1160 & $0.85^{+0.26}_{-0.22}$ & $19.22^{+7.33}_{-7.84}$ & 7.47 &  & 14.78 & \\
Case\_D1 & NGC~884 & SK & 93\% & 22 & 633 & $4.06\pm1.04$ & $10.62\pm2.28$ & 16.05 & \multirow{2}{*}{+5.46} & 20.23 & \multirow{2}{*}{+8.59}\\
Case\_D1 & NGC~884 & TC & 93\% & 22 & 633 & $3.07^{+0.30}_{-0.39}$ & $18.80^{+7.64}_{-5.83}$ & 21.51 &  & 28.82 & \\
Case\_D2 & NGC~869 & SK & 93\% & 22 & 1150 & $2.77\pm0.54$ & $30\pm28.95$ & 16.84 & \multirow{2}{*}{$-12.89$} & 21.02 & \multirow{2}{*}{$-9.75$}\\
Case\_D2 & NGC~869 & TC & 93\% & 22 & 1150 & $0.96^{+0.56}_{-0.31}$ & $19.24^{+7.22}_{-7.74}$ & 3.95 &  & 11.26 & \\
Case\_D2 & NGC~884 & SK & 93\% & 22 & 643 & $4.38\pm1.14$ & $10.75\pm2.26$ & 16.71 & \multirow{2}{*}{+5.52} & 20.89 & \multirow{2}{*}{+8.66}\\
Case\_D2 & NGC~884 & TC & 93\% & 22 & 643 & $3.17^{+0.24}_{-0.35}$ & $20.18^{+6.72}_{-6.11}$ & 22.24 & & 29.55 & \\
\bottomrule
\end{tabular}   
\tablefoot{$N_{\mathrm{star}}$ is the number of stars used in each fit; $r_{\mathrm{c}}$ and $r_{\mathrm{t}}$ denote the fitted core and tidal radii, respectively.}
\end{table*}

\subsection{Kinematics radial and tangential gradients}\label{appendix: kinematics gradient}

As described in Sect.~\ref{sec:coresample}, we test the robustness of the velocity gradients via a permutation test, which randomly shuffles stellar velocities to construct a null velocity field, and a \texttt{Gaussian} synthetic test, which draws velocities from a \texttt{Gaussian} distribution with the same dispersion as the observed sample. These tests are conducted with a fixed core sample $\sigma_{\mathrm{clip}}$ = 1.0 MAD in Table~\ref{table:slope_bin} and a fixed bin number in Table~\ref{table:slope_clip}.

\begin{table*}
\centering
\caption{Robustness of the fitted kinematic gradients against the choice of bin number. }\label{table:slope_bin}
\begin{tabular}{l c c c c c c c c c c c}
\toprule
cluster & $N_\mathrm{core}$ & $n_\mathrm{bins}$ & $n_\mathrm{stars}$ & $k_R$ & $e_{k_R}$ & $p_{k_R}\mathrm{(syn)}$ & $p_{k_T}\mathrm{(perm)}$ & $k_T$ & $e_{k_T}$ & $p_{k_R}\mathrm{(syn)}$ & $p_{k_T}\mathrm{(perm)}$ \\
\midrule
\multirow{5}{*}{NGC~869} & 583 & 7 & 83 & 0.0114 & 0.0112 & 0.479 & 0.430 & $-0.0160$ & 0.0047 & 0.332 & 0.180\\
 & 583 & 9 & 64 & 0.0023 & 0.0095 & 0.888 & 0.870 & $-0.0134$ & 0.0046 & 0.385 & 0.252\\
 & 583 & 11 & 53 & 0.0075 & 0.0083 & 0.618 & 0.614 & $-0.0179$ & 0.0067 & 0.274 & 0.113\\
 & 583 & 13 & 44 & 0.0061 & 0.0092 & 0.691 & 0.675 & $-0.0182$ & 0.0087 & 0.238 & 0.119\\
 & 583 & 15 & 38 & 0.0107 & 0.0078 & 0.510 & 0.451 & $-0.0145$ & 0.0077 & 0.358 & 0.213\\
\multirow{5}{*}{NGC~884} & 316 & 4 & 78 & 0.0061 & 0.0234 & 0.841 & 0.798 & $-0.0387$ & 0.0099 & 0.181 & 0.140\\ 
 & 314 & 5 & 62 & 0.0081 & 0.0105 & 0.766 & 0.719 & $-0.0453$ & 0.0213 & 0.122 & 0.091\\
 & 314 & 6 & 52 & $-0.0086$ & 0.0136 & 0.769 & 0.696 & $-0.0330$ & 0.0155 & 0.266 & 0.214\\
 & 314 & 7 & 44 & 0.0046 & 0.0090 & 0.878 & 0.831 & $-0.0364$ & 0.0153 & 0.231 & 0.184\\
 & 314 & 8 & 39 & 0.0013 & 0.0114 & 0.641 & 0.579 & $-0.0361$ & 0.0259 & 0.221 & 0.185\\
\bottomrule
\end{tabular}
\tablefoot{$N_\mathrm{core}$ is the number of the core numbers, with $n_\mathrm{bins}$ being the number of bins and  $n_\mathrm{star}$ being the number of stars per bin. $k_R$, $k_T$, $e_{k_R}$, $e_{k_T}$ are radial gradient, tangential gradient and their 1$\sigma$ bootstrap uncertainties (500 realizations), respectively, while $p_{k_R}\mathrm{(syn)}, p_{k_T}\mathrm{(syn)}, p_{k_R}\mathrm{(perm)}, p_{k_T}\mathrm{(perm)}$ are their synthetic and permutation $p$-value of the radial and tangential gradients (1000 realizations), respectively.}
\end{table*}

\begin{table*}[ht!]
\centering
\caption{Robustness of the fitted kinematic gradients against the parallax cut defining the core sample.}\label{table:slope_clip}
\begin{tabular}{l c c c c c c c c c c c}
\toprule
cluster & $\sigma_\mathrm{clip}$ & $N_\mathrm{core}$ & $n_\mathrm{bins}$ & $k_R$ & $e_{k_R}$ & $p_{k_R}\mathrm{(syn)}$ & $p_{k_R}\mathrm{(perm)}$& $k_T$ & $e_{k_T}$ & $p_{k_T}\mathrm{(syn)}$ & $p_{k_T}\mathrm{(perm)}$\\
\midrule
\multirow{5}{*}{NGC~869} & 0.6 & 355 & 11 & 0.0129 & 0.0100 & 0.545 & 0.475 & $-0.0103$ & 0.0076 & 0.630 & 0.506\\
 & 0.8 & 477 & 11 & 0.0023 & 0.0116 & 0.898 & 0.881 & $-0.0137$ & 0.0098 & 0.486 & 0.340\\
 & 1.0 & 583 & 11 & 0.0075 & 0.0083 & 0.618 & 0.614 & $-0.0179$ & 0.0067 & 0.274 & 0.113\\
 & 1.2 & 667 & 11 & 0.0006 & 0.0095 & 0.972 & 0.968 & $-0.0178$ & 0.0051 & 0.241 & 0.120\\
 & 1.4 & 747 & 11 & 0.0086 & 0.0095 & 0.544 & 0.472 & $-0.0151$ & 0.0055 & 0.314 & 0.183\\
\multirow{5}{*}{NGC~884} & 0.6 & 187 & 6 & $-0.0094$ & 0.0235 & 0.796 & 0.738 & $-0.0494$ & 0.0231 & 0.214 & 0.177 \\
 & 0.8 & 262 & 6 & $-0.0020$ & 0.0218 & 0.944 & 0.948 & $-0.0524$ & 0.0231 & 0.107 & 0.096 \\
 & 1.0 & 314 & 6 & $-0.0086$ & 0.0136 & 0.769 & 0.696 & $-0.0330$ & 0.0155 & 0.266 & 0.214\\
 & 1.2 & 365 & 6 & $-0.0042$ & 0.0115 & 0.874 & 0.850 & $-0.0252$ & 0.0120 & 0.334 & 0.315\\ 
 & 1.4 & 413 & 6 & 0.0018 & 0.0176 & 0.954 & 0.933 & $-0.0226$ & 0.0139 & 0.388 & 0.361\\
\bottomrule
\end{tabular}
\tablefoot{Same as Table~\ref{table:slope_bin}, $\sigma_{\mathrm{clip}}$ is the core-sample definition, expressed in units of the MAD of the parallax distribution.}
\end{table*}

\subsection{Rotation pattern}\label{appendix: rotation}
In this subsection, we detail the robustness test and model fitting comparison in Sect.~\ref{sec:anisotropy}. For robustness test, we apply window width of 20$^\circ$, 30$^\circ$, 40$^\circ$ and 50$^\circ$ along with four step lengths of 6$^\circ$, 4$^\circ$, 3$^\circ$ and 2$^\circ$. The results are shown in Table~\ref{table:angle test}. For different rotation models, we test constant, dipole, quadrupole, hexapole and octupole model. As represented in Table~\ref{tab:rotation}, AIC and BIC are used to evaluate the goodness of fit while penalizing model complexity. Lower AIC and BIC values indicate a preferred model.

\begin{table*}
\centering
\caption{Robustness of the expansion and contraction angle against the bin number and bin width.}\label{table:angle test}
\begin{tabular}{l c c c c c c c c c c c}
\toprule
cluster & bin\_width & $n_\mathrm{angles}$ & step & $\theta_\mathrm{max}$ & $\theta_\mathrm{min}$ & cluster & bin\_width & $\rm n_{angles}$ & step & $\theta_\mathrm{max}$ & $\theta_\mathrm{min}$\\
\midrule
\multirow{16}{*}{NGC~869} & \multirow{4}{*}{20$^{\circ}$} & 31 & 6$^{\circ}$ & 132$^{\circ}$ & 60$^{\circ}$ & \multirow{16}{*}{NGC~884} & \multirow{4}{*}{20$^{\circ}$} & 31 & 6$^{\circ}$ & 30$^{\circ}$ & 60$^{\circ}$ \\
 &  & 46 & 4$^{\circ}$ & 132$^{\circ}$ & 60$^{\circ}$ &  & & 46 & 4$^{\circ}$ & 30$^{\circ}$ & 60$^{\circ}$\\
 &  & 61 & 3$^{\circ}$ & 132$^{\circ}$ & 60$^{\circ}$ &  & & 61 & 3$^{\circ}$ & 30$^{\circ}$ & 60$^{\circ}$ \\
 &  & 91 & 2$^{\circ}$ & 132$^{\circ}$ & 60$^{\circ}$ &  & & 91 & 2$^{\circ}$ & 30$^{\circ}$ & 60$^{\circ}$\\
 & \multirow{4}{*}{30$^{\circ}$} & 31 & 6$^{\circ}$ & 144$^{\circ}$ & 54$^{\circ}$ &  & \multirow{4}{*}{30$^{\circ}$} & 31 & 6$^{\circ}$ & 24$^{\circ}$ & 54$^{\circ}$ \\
 &  & 46 & 4$^{\circ}$ & 144$^{\circ}$ & 54$^{\circ}$ &  & & 46 & 4$^{\circ}$ & 24$^{\circ}$ & 54$^{\circ}$ \\
 &  & 61 & 3$^{\circ}$ & 144$^{\circ}$ & 54$^{\circ}$ &  & & 61 & 3$^{\circ}$ & 24$^{\circ}$ & 54$^{\circ}$ \\
 &  & 91 & 2$^{\circ}$ & 144$^{\circ}$ & 54$^{\circ}$ &  & & 91 & 2$^{\circ}$ & 24$^{\circ}$ & 54$^{\circ}$ \\
 & \multirow{4}{*}{40$^{\circ}$} & 31 & 6$^{\circ}$ & 144$^{\circ}$ & 48$^{\circ}$ &  & \multirow{4}{*}{40$^{\circ}$} & 31 & 6$^{\circ}$ & 30$^{\circ}$ & 60$^{\circ}$ \\
 &  & 46 & 4$^{\circ}$ & 144$^{\circ}$ & 48$^{\circ}$ &  & & 46 & 4$^{\circ}$ & 30$^{\circ}$ & 60$^{\circ}$ \\
 &  & 61 & 3$^{\circ}$ & 144$^{\circ}$ & 48$^{\circ}$ &  & & 61 & 3$^{\circ}$ & 30$^{\circ}$ & 60$^{\circ}$ \\
 &  & 91 & 2$^{\circ}$ & 144$^{\circ}$ & 48$^{\circ}$ &  & & 91 & 2$^{\circ}$ & 30$^{\circ}$ & 60$^{\circ}$ \\
 & \multirow{4}{*}{50$^{\circ}$} & 31 & 6$^{\circ}$ & 138$^{\circ}$ & 36$^{\circ}$ & & \multirow{4}{*}{50$^{\circ}$} & 31 & 6$^{\circ}$ & 24$^{\circ}$ & 78$^{\circ}$ \\
 &  & 46 & 4$^{\circ}$ & 138$^{\circ}$ & 36$^{\circ}$ &  & & 46 & 4$^{\circ}$ & 24$^{\circ}$ & 78$^{\circ}$ \\
 &  & 61 & 3$^{\circ}$ & 138$^{\circ}$ & 36$^{\circ}$ &  & & 61 & 3$^{\circ}$ & 24$^{\circ}$ & 78$^{\circ}$\\
 &  & 91 & 2$^{\circ}$ & 138$^{\circ}$ & 36$^{\circ}$ &  & & 91 & 2$^{\circ}$ & 24$^{\circ}$ & 78$^{\circ}$\\
\bottomrule
\end{tabular}
\tablefoot{The bin\_width is the window width and step is the moving step length; $n_\mathrm{angle}$ is the bin number; $\rm \theta_{max}$ is the expansion axis; $\theta_\mathrm{min}$ is the contraction axis;}
\end{table*}

\begin{figure}[ht]
    \centering
    \includegraphics[angle = 0, width =86mm]{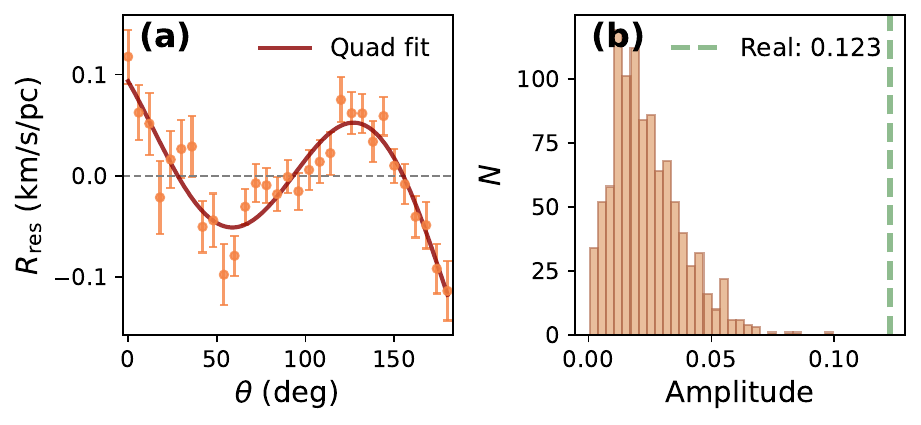}
    \caption{Quadrupolar model fits for NGC~869. (a) Joint constant + dipole + quadrupolar fitted curve; (b) residual quadrupole significant test after dipole subtraction. Orange dots and red solid line denote data and fitted curve, respectively. Green dashed line marks the quadrupole amplitude.}
    \label{fig:quadrupolar}
\end{figure}

\subsection{Null-hypothesis test for velocity gradients along $\theta_\mathrm{E}$ and $\theta_\mathrm{C}$}\label{appendix: velocity gradient}

\begin{figure}[ht]
    \centering
    \includegraphics[angle=0, width=44mm]{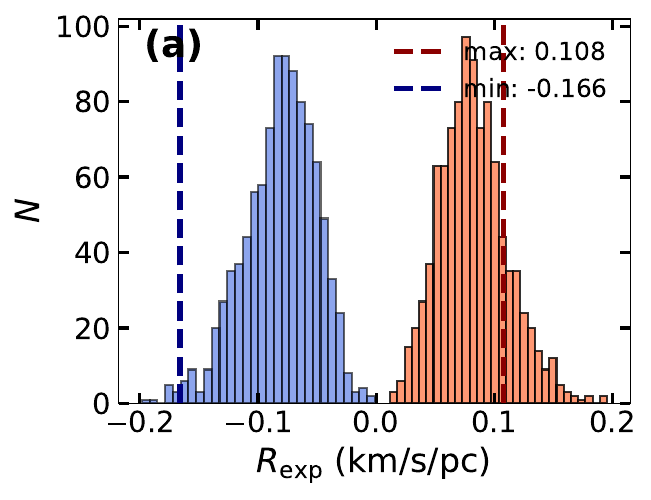}
    \includegraphics[angle=0, width=44mm]{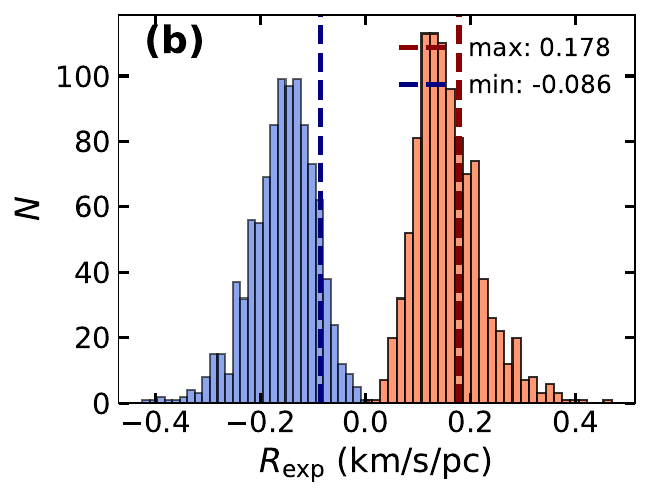}
    \caption{Significant tests of the expansion (coral) and contraction (blue) angles for NGC~869 and NGC~884. The blue and red dash lines are the real values of the corresponding axes.}
    \label{fig:kinematic axes}
\end{figure}

To verify whether the observed expansion or contraction gradients are driven by random noise, we performed a permutation test (1000 iterations). We randomly shuffled the radial velocities while keeping stellar positions fixed, recalculating the gradients to build the null distribution. In Fig.~\ref{fig:kinematic axes}, the histograms represent the null distributions of random gradients, while vertical dashed lines indicate the observed \texttt{MCMC}-fitted gradients along the $\theta_\mathrm{E}$ and $\theta_\mathrm{C}$ axes. Only the $\theta_\mathrm{C}$ of NGC~869 is significant.

\subsection{Dipole-subtracted quadrupole test}\label{appendix: quadrupolar test}

To verify that the quadrupolar expansion is intrinsic, we subtracted the best-fit dipole from the expansion rate profile and evaluated the residual quadrupole amplitude in Fig.~\ref{fig:quadrupolar}, panel (b). It shows a significant quadrupolar expansion. In panel (a), a simultaneous global fit of constant, dipole and quadrupole components was conducted to solve the quadrupolar rotation function. The fit indicates that quadrupolar model dominates the rotation pattern.

\begin{table*}
\centering
\caption{Fitting results with different rotation models of NGC~869 and NGC~884.}\label{tab:rotation}
\begin{tabular}{l c c c c c c c c c c c}
\toprule
cluster & model & $\chi^2$ & k & BIC & AIC & cluster & model & $\chi^2$ & k & BIC & AIC\\
\midrule
\multirow{5}{*}{NGC~869} & constant & 337.47 & 1 & 340.90 & 339.47 & \multirow{5}{*}{NGC~884} & constant & 61.22 & 1 & 64.66 & 63.22 \\
 & dipole & 150.17 & 3 & 160.47 & 156.17 &  & dipole & 57.78 & 3 & 68.08 & 63.78\\
 & quadrupole & 26.79 & 5 & 43.96 & 36.79 &  & quadrupole & 52.23 & 5 & 69.40 & 62.23 \\
 & hexapole & 25.48 & 7 & 49.51 & 39.48 & & hexapole & 32.72 & 7 & 56.76 & 46.72 \\
 & octupole & 23.52 & 9 & 54.42 & 41.52 & & octupole & 19.75 & 9 & 50.66 & 37.75\\
\bottomrule
\end{tabular}
\tablefoot{k is the number of free parameters in each model.}
\end{table*}

\begin{table*}
\centering
\caption{Robustness test of the variation of binary fraction under different conditions.}\label{tab:binary fraction}
\begin{tabular}{l c c c c c c}
\toprule
source of uncertainty & ratio & test & $f_\mathrm{B}$ in $h$ &$\Delta f_\mathrm{B}$ in $h$ & $f_\mathrm{B}$ in $\chi$ &$\Delta f_\mathrm{B}$ in $\chi$ \\
\midrule
photometric uncertainties &- & same as Table.~\ref{table:parameters} & 63.72\% & - & 51.52\% & -\\
residual extinction &-& $\Delta\mathrm{(BP-RP)}$ = 0.01, $M_\mathrm{G}$ = 0.02 & 64.93\% & +1.21\% & 52.74\% & +1.23\%\\
stellar rotation & 20\% & $\Delta\mathrm{(BP-RP)}$ = 0.01, $M_\mathrm{G}$ = 0.01 & 64.25\% & +0.53\% & 51.99\% & +0.47\% \\
stellar rotation & 30\% & $\Delta\mathrm{(BP-RP)}$ = 0.03, $M_\mathrm{G}$ = 0.02 & 64.92\% & +1.20\% & 52.51\% & +0.99\% \\
stellar rotation & 40\% & $\Delta\mathrm{(BP-RP)}$ = 0.05, $M_\mathrm{G}$ = 0.03 & 67.43\% & +3.71\% & 58.75\% & +7.24\% \\
unresolved multiples & 10\% & $\Delta\mathrm{(BP-RP)}$ = 0.01, $M_\mathrm{G}$ = $-0.03$ & 65.21\% & +1.49\% & 53.50\% & +1.98\% \\
unresolved multiples & 15\% & $\Delta\mathrm{(BP-RP)}$ = 0.02, $M_\mathrm{G}$ = $-0.05$ & 64.75\% & +1.03\% & 53.31\% & +1.80\% \\
unresolved multiples & 20\% & $\Delta\mathrm{(BP-RP)}$ = 0.03, $M_\mathrm{G}$ = $-0.08$ & 66.36\% & +2.64\% & 55.19\% & +3.68\% \\
mass-ratio threshold &-& $q$ = 0.3 & 64.22\% & +0.50\% & 53.22\% & +1.70\% \\
mass-ratio threshold &-& $q$ = 0.5 & 62.68\% & $-1.04$\% & 49.37\% & $-2.15$\% \\
\bottomrule
\end{tabular}
\end{table*}

\subsection{Variation of binary fraction}\label{appendix: binary}

The derived binary fraction can be sensitive to the adopted CMD-based methods. To quantify this sensitivity, we simulate various non-systematic physical effects by injecting \texttt{Gaussian} perturbations, $N(\mu, \sigma)$, into the magnitudes and colors of a randomly selected subset of stars. Specifically, to test the impacts of residual stellar rotation and unresolved multiples, we perturb different fractions of the member stars for each effect, testing 20\%, 30\% and 40\% for rotation, and 10\%, 15\% and 20\% for unresolved multiples. For each case, corresponding mean shift ($\mu$) and dispersions ($\sigma$) are applied. All specific perturbation parameters and the resulting variations in binary fraction are summarized in Table~\ref{tab:binary fraction}. Furthermore, the mass-ratio thresholds ($q$ = 0.3 and 0.5) are tested against our baseline $q = 0.4$. The photometric uncertainties are handled via \texttt{MCMC} iterations.

\end{document}